\documentclass[11pt]{article}

\usepackage[margin=1.0in]{geometry}
\usepackage{amsmath, amssymb, amsfonts}
\usepackage{graphicx}
\usepackage{booktabs}
\usepackage{tabularx}
\usepackage{array}
\usepackage{xcolor}
\usepackage{hyperref}
\usepackage[numbers,sort&compress]{natbib}
\usepackage{titlesec}
\usepackage{caption}
\usepackage{setspace}
\usepackage{lineno}

\definecolor{jmpsblue}{RGB}{0, 62, 116}
\hypersetup{colorlinks=true, linkcolor=jmpsblue, citecolor=jmpsblue, urlcolor=jmpsblue}

\titleformat{\section}{\large\bfseries\color{jmpsblue}}{\thesection.}{0.6em}{}
\titleformat{\subsection}{\normalsize\bfseries}{\thesubsection.}{0.5em}{}
\newcommand{\R}{\mathcal{R}}
\newcommand{\Ak}{\mathcal{A}_i^{\kappa}}
\newcommand{\Df}{D_f}
\newcommand{\Dfo}{D_{f,0}}
\newcommand{\Dperc}{D_{\mathrm{perc}}}

\begin{document}
\begin{center}
{\Large\bfseries\color{jmpsblue} Morphometric Plasticity of Coupled Porous Continua: From Additive Dissipation to Non-Extensive Localization\par}
\vspace{0.9em}
{\large\bfseries Manolis Veveakis\textsuperscript{a,*} \par}
\vspace{0.35em}
{\small\itshape \textsuperscript{a}Department of Civil and Environmental Engineering, Pratt School of Engineering, Duke University, Durham, NC 27708, USA\par}
{\small \textsuperscript{*}Corresponding author.\par}
\end{center}
\vspace{0.8em}

\noindent\rule{\textwidth}{0.6pt}
\vspace{0.4em}

\noindent\textbf{\color{jmpsblue} Abstract.}
{\small
Predicting when porous geomaterials transition from stable, linear deformation to catastrophic localization under coupled thermo-hydro-mechanical-chemical (THMC) loading remains a fundamental challenge across continuum mechanics, Earth sciences, and subsurface engineering. While classical Extended Irreversible Thermodynamics (EIT) assumes additive entropy production, strongly correlated damage cascades---spanning micro-cracking, dissolution, grain comminution, and pore-throat percolation---violate additivity. Generalized statistical mechanics (Tsallis and Kaniadakis entropies) can capture such non-extensive runaway, but existing continuum applications treat their non-extensivity indices ($q$ or $\kappa$) as empirically fitted material constants, forcing non-extensive behavior even near equilibrium. Here, we render the linear-to-non-extensive transition parameter-free by constructing a dimensionless topological coupling invariant $\Phi$ from the geometric mean of normalized dissipations across the four three-dimensional Minkowski functionals ($M_0$--$M_3$). Near equilibrium ($\Phi \to 0$), the formulation recovers linear EIT identically, establishing universal departure thresholds that map onto the classical grain-crushing and collapse stresses ($P^*$/$C^*$ and $C^{**}$) of porous rocks. Far from equilibrium, the odd symmetry of the Kaniadakis potential yields exact analytical percolation and finite-time blow-up boundaries-, distinguishing cumulative brittle creep from fast resonant instabilities, and governs a reversible convex-to-concave curvature flip. Embedding this potential into continuum thermo-elasto-viscoplasticity via the Coleman--Noll procedure shows that viscous collapse, flow-rule non-associativity, and the transition from post-peak softening to compaction hardening emerge endogenously without empirical hardening moduli, while true structural healing requires coordinated sealing across all four Minkowski modes to avoid self-braking.
}
\vspace{0.5em}

\noindent{\small\textbf{Keywords:} non-extensive thermodynamics; Kaniadakis entropy; Minkowski functionals; porous media; THMC coupling; fractal damage; strain localization\par}
\vspace{0.4em}
\noindent\rule{\textwidth}{0.6pt}
\vspace{1.0em}

\section{Introduction}
Predicting when porous geomaterials transition from stable, homogeneous deformation to catastrophic strain localization under coupled thermo-hydro-mechanical-chemical (THMC) loading remains a central challenge across continuum mechanics, Earth sciences, and subsurface engineering. In systems ranging from geological $\mathrm{CO_2}$ sequestration and enhanced geothermal reservoirs to seismic fault zones and catastrophic landslides~\cite{rice2006heating,veveakis2007thermo,regenauer2001thermomechanical}, mechanical compaction and pore collapse \cite{zhu2010}, fluid pressurization, frictional heating \cite{rice2006heating}, grain crushing and reactive mineral dissolution or precipitation \cite{ZHANG201889} operate concurrently across disparate spatial and temporal scales. In classical continuum mechanics, the onset of localization into shear or compaction bands is framed as a constitutive bifurcation, a loss of ellipticity of the governing equations driven by strain softening or non-associative plastic flow~\cite{rudnicki1975conditions,vardoulakis1995bifurcation,BARDET1990163}. Yet a fundamental question remains unresolved: how to predict, from first principles and without empirical curve-fitting, when coupled multiphysics remains safely within the predictable regime of classical linear thermodynamics, and when it bifurcates into far-from-equilibrium runaway localization.

Classical Extended Irreversible Thermodynamics (EIT) \cite{jou2010extended} and coupled continuum frameworks, including Biot poromechanics, continuum damage mechanics, and breakage mechanics~\cite{biot1941general,coussy2004poromechanics,einav2007breakage,jou2010extended}, rest on the Boltzmann--Gibbs assumption of statistical independence, which yields strictly additive entropy production. From a multiscale homogenization perspective, such linear additive descriptions hold whenever competing dissipative processes operate on widely separated length and time scales, allowing microscopic minimum entropy production (MinEP) and macroscopic maximum entropy production (MaxEP) bounds to converge onto an equivalent representative elementary volume (REV)~\cite{veveakis2015review}. Under extreme THMC loading, however, overlapping timescales can drive micro-cracking, surface etching, grain comminution, and pore-throat percolation into a strongly correlated cascade~\cite{guevel2020viscous,guevel2022morphometric,RATTEZ201854,RATTEZ20181}. Once long-range spatial correlations span the REV, scale separation breaks down, damaged subdomains are no longer statistically independent, and entropy production becomes non-extensive \cite{Balasis2008,PhysRevE.95.062123,nelson2025coupledentropygoldilocksgeneralization}.

Generalized statistical mechanics---most notably the Tsallis $q$-entropy~\cite{tsallis1988possible} and the Kaniadakis $\kappa$-entropy~\cite{kaniadakis2001non,kaniadakis2002statistical}---provides a rigorous mathematical structure for non-additive phase spaces and long-range interactions, including the emergence of entropy convexity anomalies (``convex intruders'') associated with spinodal instability and phase separation~\cite{campa2009statistical}. While non-extensive statistics have been widely applied to rock fracture, fragmentation, and earthquake mechanics~\cite{sotolongo2004fragment}, transferring these potentials into continuum mechanics has stalled on a fundamental physical contradiction: the non-extensivity indices ($q$ and $\kappa$) are almost universally treated as fixed, empirically fitted material constants. In a deforming porous rock, non-extensivity is not a static material property; it is an emergent consequence of evolving pore-space topology. Assigning a fixed $q \neq 1$ or $\kappa \neq 0$ forces the medium to exhibit non-extensive amplification even under gentle, uncoupled loading near equilibrium, while failing to adapt as damage localizes or as mineral precipitation heals fractures.

\begin{figure}[t]
\centering
\includegraphics[width=\textwidth]{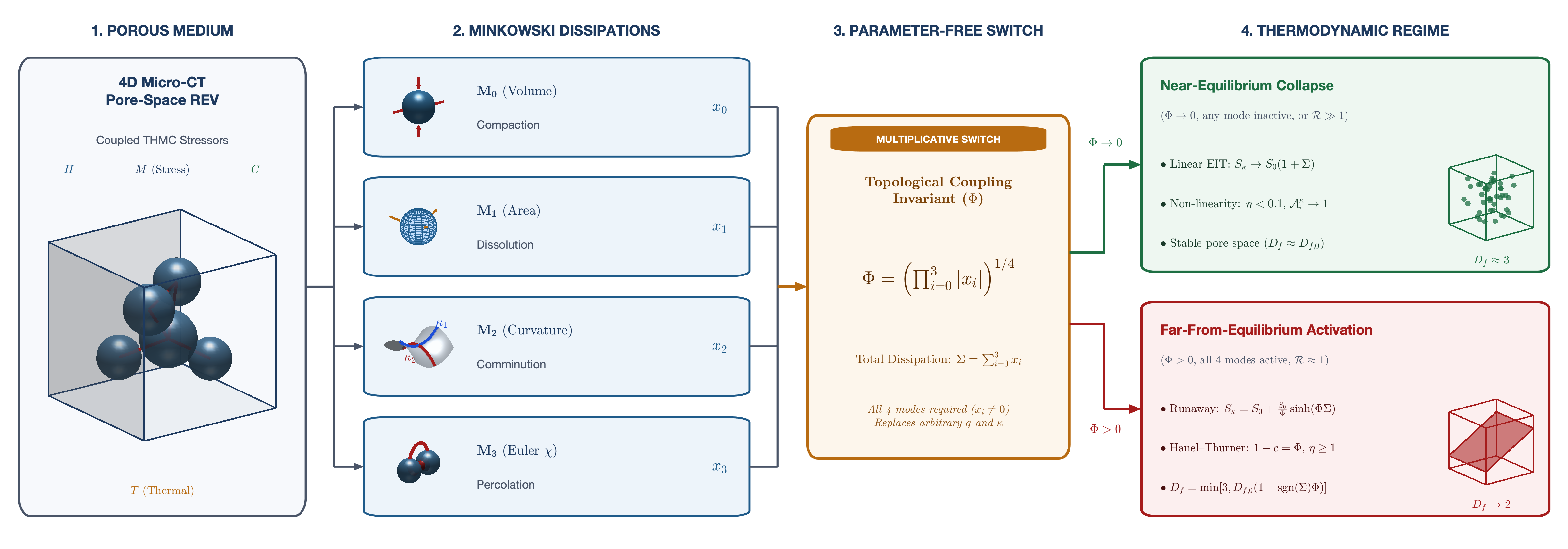}
\caption{\textbf{Conceptual architecture of the parameter-free coupled THMC framework.}
(\textbf{1}) Coupled thermo-hydro-mechanical-chemical (THMC) stressors acting on a 4D micro-CT representative elementary volume (REV) drive irreversible microstructural evolution.
(\textbf{2}) Morphological dissipation is partitioned across the four Minkowski functionals---pore volume ($M_0$, compaction), surface area ($M_1$, dissolution), integral mean curvature ($M_2$, comminution, illustrated with principal curvature arcs $\kappa_1, \kappa_2$), and Euler characteristic ($M_3$, topological connectivity/percolation)---yielding normalized morphometric dissipations $x_i = \Delta s_i / S_0$ ($i \in \{0,1,2,3\}$).
(\textbf{3}) Their geometric mean defines the dimensionless topological coupling invariant $\Phi = \bigl(\prod_{i=0}^{3} |x_i|\bigr)^{1/4}$, which acts as a multiplicative switch alongside total cumulative dissipation $\Sigma = \sum_{i=0}^{3} x_i$, replacing empirically fitted non-extensivity constants ($q$ and $\kappa$) without free parameters.
(\textbf{4}) When any geometric mode is inactive or competing timescales are widely separated ($\Phi \to 0$, $\mathcal{R} \gg 1$), the system collapses identically to classical additive Extended Irreversible Thermodynamics (EIT; $\eta < 0.1$, $\mathcal{A}_i^\kappa \to 1$, preserving a space-filling pore network $D_f \approx D_{f,0}$). Conversely, concurrent activation across all four morphometers ($\Phi > 0$, $\mathcal{R} \approx 1$) drives the medium into the Hanel--Thurner $c < 1$ super-extensive universality class ($1 - c = \Phi$), where symmetric Kaniadakis amplification ($\mathcal{A}_i^\kappa \ge 1$, $\eta \ge 1$) evolves pore-space fractality $D_f(t)$ toward catastrophic planar percolation ($D_{\mathrm{perc}} = 2.0$, inset) under destructive damage ($\Sigma > 0$) or upward toward the 3D Euclidean ceiling ($D_f = 3$) under constructive healing ($\Sigma < 0$).}
\label{fig:conceptual_bridge}
\end{figure}

Here, we resolve this arbitrary-index bottleneck by grounding non-extensive thermodynamics directly in integral geometry. By Hadwiger's characterization theorem~\cite{hadwiger1957vorlesungen,mecke2000additivity}, any additive, motion-invariant morphological property of a three-dimensional porous medium is completely spanned by the four Minkowski functionals: pore volume ($M_0$), surface area ($M_1$), integral mean curvature ($M_2$), and Euler characteristic ($M_3$). Over the past decade, digital rock physics and 4D X-ray micro-CT studies have established Minkowski functionals and their tensorial generalizations as complete geometric state descriptors for multiphase flow and porous-media characterization~\cite{schroder2011minkowski,mcclure2018geometric,armstrong2019porous}. Recent microstructural phase-field and machine-learning studies have further demonstrated that this four-functional basis is both necessary and sufficient for mechanical and reactive response across real 3D porous media: omitting even a single morphometer increases strength-prediction errors by $43\%$ in Mt.\ Simon sandstone and up to $46.2\%$ in trabecular bone~\cite{guevel2022morphometric}, while neural networks trained across 654 3D micro-CT sub-volumes predict full elasto-plastic stress--strain curves using only $M_0$--$M_3$ ($R^2 = 0.939$) nearly identically to models using 35 geometric and anisotropy features ($R^2 = 0.943$)~\cite{lindqwister2025predicting}. Partitioning irreversible dissipation across these four geometric modes yields normalized morphometric dissipations $x_i$ ($i \in \{0,1,2,3\}$) and total cumulative dissipation $\Sigma = \sum_{i=0}^{3} x_i$. Because far-from-equilibrium runaway requires simultaneous activation across all four topological degrees of freedom, we replace the arbitrary constants $(1 - q)$ and $\kappa$ with their geometric mean---the dimensionless \textit{topological coupling invariant} $\Phi = (\prod_{i=0}^{3} |x_i|)^{1/4}$ (Fig.~\ref{fig:conceptual_bridge}).

This multiplicative closure establishes an automatic physical switch that introduces zero additional fitting parameters in the transition from linear to non-extensive thermodynamics. Whenever any geometric mode remains inactive or competing physical timescales are widely separated ($\Phi \to 0$), both generalized potentials collapse identically to classical additive EIT. Conversely, concurrent activation across all four morphometers ($\Phi > 0$) drives the medium into the Hanel--Thurner $c < 1$ super-extensive universality class ($1 - c = \Phi$)~\cite{hanel2011comprehensive}, providing a closed-form constitutive bridge to evolving pore-space fractality $\Df(t)$ that unifies intact Euclidean matrices ($\Dfo = 3$) and naturally fractured geomaterials ($\Dfo < 3$). Embedding this dissipative switch within Thermodynamics with Internal Variables (TIV)~\cite{coleman1963thermodynamics} and Generalized Standard Materials (GSM)~\cite{halphen1975materiaux,perzyna1966fundamental} resolves two longstanding empirical assumptions of classical continuum plasticity: an entropy convexity flip supplies endogenous softening and hardening without empirical hardening moduli ($H \equiv 0$), while asymmetric morphometric amplification rotates an associative flow rule into emergent, state-dependent non-associativity.

In the sections that follow, we first derive the continuum-scale Tsallis and Kaniadakis potentials from microcanonical statistics, introduce the $\Phi$ closure, and establish the generalized Clausius--Duhem inequality and open-system entropy balance (Section~2). We then map $\Phi$ to the Hanel--Thurner universality class, derive the unified fractal evolution law, and define two objective diagnostics: the timescale separation ratio $\R$ and the non-linearity index $\eta$ (Section~3). In Section~4, we map the linear-to-non-extensive transition across the three fundamental mathematical topologies of multiphysics coupling---co-directional acidized compression, competing damage--healing cycles, and threshold-gated frictional dehydration---deriving symmetry-reduced evolution equations, exact analytical stability boundaries, and unified $(\R, \Dfo)$ phase diagrams for each path. In Section~5, we embed the non-extensive dissipative switch into continuum thermo-elasto-viscoplasticity via the De Donder--Coleman--Noll procedure, demonstrating topologically driven viscosity collapse, Modified Cam-Clay flow rotation, kinetic softening/hardening, dynamic fracture--heal--refracture switching, and three closure strategies for morphometric evolution in 3D THMC solvers. Finally, we discuss emergent thermodynamic mechanisms, experimental falsifiability via 4D micro-CT, and engineering implications in Sections~6--7.

\section{Theoretical Framework: Parameter-Free Morphometric Entropy}
Consider a Representative Elementary Volume ($V_{\mathrm{REV}}$) of a porous geomaterial containing a pore-space subdomain $\Omega_p \subset V_{\mathrm{REV}}$ with smooth solid--fluid boundary $\partial\Omega_p$ and local principal curvatures $\kappa_1, \kappa_2$. By Hadwiger's characterization theorem~\cite{hadwiger1957vorlesungen,mecke2000additivity}, any additive, motion-invariant morphological valuation of $\Omega_p$ in $d$ dimensions is mathematically completely characterized by $d+1$ Minkowski functionals. For a three dimensional porous volume $\Omega_p$, the four Minkowski functionals that completely describe it geometrically are(Fig.~\ref{fig:conceptual_bridge}):
\begin{equation}
M_0 = \int_{\Omega_p} dV, \qquad
M_1 = \int_{\partial\Omega_p} dA, \qquad
M_2 = \frac{1}{2}\int_{\partial\Omega_p} (\kappa_1 + \kappa_2)\,dA, \qquad
M_3 = \int_{\partial\Omega_p} \kappa_1 \kappa_2\,dA = 4\pi\,\chi(\Omega_p),
\label{eq:minkowski_def}
\end{equation}
where $\chi(\Omega_p)$ is the topological Euler characteristic (via the Gauss--Bonnet theorem). Physically, these four geometric invariants are commonly attributed to correspond to the fundamental porous-media descriptors of pore volume ($M_0$, dimension $L^3$, yielding porosity $m_0 = M_0/V_{\mathrm{REV}}$), internal solid--fluid surface area ($M_1$, $L^2$), integral mean curvature ($M_2$, $L$, which scales with characteristic pore/grain size and roughness), and pore-network connectivity ($M_3$, $L^0$).

\subsection{Multi-Mechanism Morphometric Dissipation}
Motivated by Hadwiger's theorem, we posit that because $M_0$--$M_3$ form a necessary and sufficient basis for the isotropic geometry of a 3D porous medium, their associated dissipations provide a complete basis for its irreversible \textit{morphological} evolution (superposed on any iso-morphometric background dissipation, such as intragranular creep or steady-state friction, as formalized in Section~5.2). Consequently, as discussed in the Introduction and further elaborated in the next sections, the breakdown of thermodynamic additivity and the onset of macroscopic localization are assumed to be accompanied by the concurrent activation of all four morphometric dissipation processes. Under extreme thermo-hydro-mechanical-chemical (THMC) loading, each morphometer $M_i$ evolves in response to four coupled dissipative mechanisms, indexed by $\alpha \in \{\mathrm{T, H, M, C}\}$ (thermal, hydraulic, mechanical, and chemical).

Following Extended Irreversible Thermodynamics (EIT)~\cite{jou2010extended}, irreversible structural evolution is fundamentally a path-dependent rate process. We start by defining the instantaneous morphometric dissipation rate $\dot{s}_i$ (in $\mathrm{W\,K^{-1}}$), acting to alter each of the morphometers, as an Onsager-type bilinear sum over the active mechanisms:
\begin{equation}
\dot{s}_i(t) = \sum_{\alpha \in \{\mathrm{T,H,M,C}\}} F_i^{(\alpha)}(t)\,\dot{M}_i^{(\alpha)}(t),
\label{eq:s_rate}
\end{equation}
where $\dot{M}_i^{(\alpha)}$ is the rate of geometric change of morphometer $i$ driven by mechanism $\alpha$, and $F_i^{(\alpha)}$ is its thermodynamic conjugate force (e.g., effective mechanical stress for $\mathrm{M}$, pore-fluid pressure or seepage gradient for $\mathrm{H}$, chemical affinity for $\mathrm{C}$, and thermal stress for $\mathrm{T}$, each scaled by temperature so that $F_i^{(\alpha)}\dot{M}_i^{(\alpha)}$ carries units of entropy production rate). The choice of the Onsager-type bilinear sum of Eq. \ref{eq:s_rate} is seen here as a fundamental deduction of the assumption that the four morphometers mathematically capture the geometry of the porous medium and their associated dissipations provide a complete basis for its irreversible \textit{morphological} evolution. The validity and limitation of this assumption, and the linear Onsager approach, will be discussed in section 5 when the formulaiton will be cast in the continuum framework of thermodynamics with internal variables.  

Since the macroscopic entropy potential could depend on the accumulated state of structural disorder, ratehr than its rate (see in Eq.~\ref{eq:s_rate}), we also define the cumulative (path-integrated) morphometric dissipation $\Delta s_i(t)$ (in $\mathrm{J\,K^{-1}}$) from the intact reference state at $t = 0$:
\begin{equation}
\Delta s_i(t) = \int_0^t \dot{s}_i(\tau)\,d\tau = \int_0^t \sum_{\alpha} F_i^{(\alpha)}(\tau)\,\dot{M}_i^{(\alpha)}(\tau)\,d\tau.
\label{eq:s_cum}
\end{equation}
Retaining both the rate form~\eqref{eq:s_rate} and the cumulative form~\eqref{eq:s_cum} is essential for the framework that follows: $\Delta s_i$ enters the state-dependent entropy potential and quantifies accumulated path memory, whereas $\dot{s}_i$ governs the Clausius--Duhem dissipation inequality and distinguishes active multiphysics resonance from sequential loading. We will be carrying both measures along and juxtaposing them when needed, to highlight different aspects of the framework.

The final step is to cast the theory in dimensionless form without introducing arbitrary fitting constants. To this end, we normalize each cumulative morphometric dissipation by the equilibrium reference entropy of the intact medium, $S_0$ (in $\mathrm{J\,K^{-1}}$):
\begin{equation}
x_i(t) = \frac{\Delta s_i(t)}{S_0}, \qquad \Sigma(t) = \sum_{i=0}^{3} x_i(t),
\label{eq:xi_def}
\end{equation}
where $x_i$ is the dimensionless cumulative dissipation of morphometer $i$, and $\Sigma$ is the total normalized cumulative dissipation across the pore space. At this point we recall the well established, additive, near-equilibrium linear-EIT form of the total entropy:
\begin{equation}
S_{EIT} = S_{lin} = S_0 + \Delta S_{lin} = S_0(1 + \Sigma)
\label{eq:s_lin_EIT}
\end{equation}
Through this definition, we identify $S_0$ as an equilibrium reference entropy at a reference intact pore architecture ($M_{i,0}$), strictly determined \textit{a priori} as an initial configuration step. 

\begin{figure}[t]
\centering
\includegraphics[width=\textwidth]{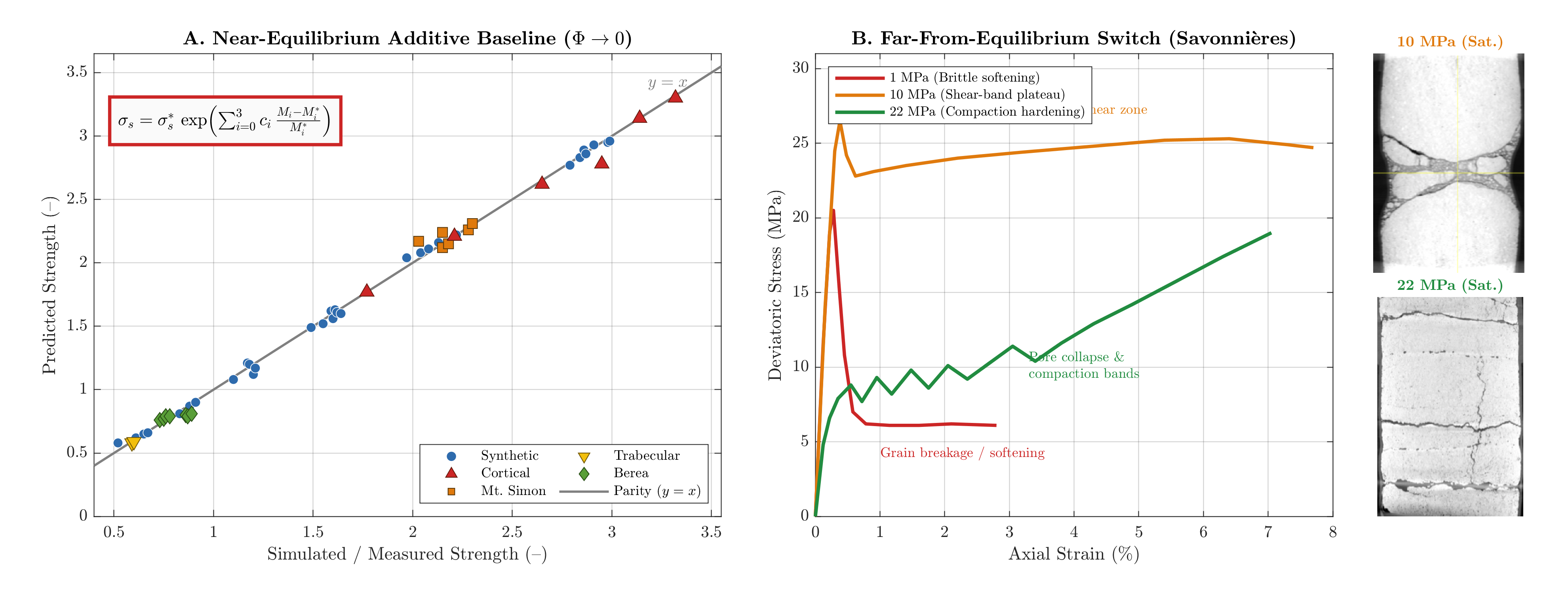}
\caption{\textbf{From near-equilibrium additive scaling to far-from-equilibrium microstructural switching.}
\textbf{(A)} Empirical validation of the near-equilibrium additive exponential scaling (Eq.~\eqref{eq:omega_scaling}), for simple uncoupled uniaxial compression, across synthetic porous media, natural sandstones (Mt.\ Simon, Berea), and bone (adapted from~\cite{guevel2022morphometric}), where collapse onto the $y = x$ parity line confirms Boltzmann--Gibbs additivity ($\Phi \to 0$).
\textbf{(B)} Motivating far-from-equilibrium evolution in water-saturated Savonni\`eres limestone under drained triaxial compression (adapted from~\cite{sari2022brittle}): increasing effective confinement drives a macroscopic switch from brittle post-peak softening ($1\ \mathrm{MPa}$) through a transitional shear-band plateau ($10\ \mathrm{MPa}$, top CT inset showing conjugate shear comminution) to continuous serrated hardening ($22\ \mathrm{MPa}$, bottom CT inset showing discrete sub-horizontal compaction bands). Reproducing this transition from grain-breakage softening to pore-collapse hardening without empirical hardening moduli motivates the multiplicative non-extensive switch $\Phi$ developed in Sections~2--5.}
\label{fig:exp_scaling_baseline}
\end{figure}

\subsection{Non-Extensive Entropy Potentials}
In classical Boltzmann--Gibbs statistical mechanics, the number of accessible microstates $W$ of a weakly correlated medium scales exponentially with the normalized cumulative dissipation $\Sigma$ relative to its intact reference multiplicity $W_0$ (with equilibrium entropy $S_0 = k_B \ln W_0$, where $k_B$ is Boltzmann's constant). Defining the relative phase-space expansion $\Omega \equiv W / W_0$, classical additive Extended Irreversible Thermodynamics (EIT) satisfy Eq.~(\ref{eq:s_lin_EIT}), i.e. $\Delta S_{\mathrm{lin}} = S_{\mathrm{lin}} - S_0 = k_B \ln \Omega = S_0 \Sigma$, which yields:
\begin{equation}
\Omega = \frac{W}{W_0} = \exp\!\left(\frac{S_0}{k_B}\Sigma\right).
\label{eq:omega_scaling}
\end{equation}
Consistent with this exponential phase-space scaling, microstructural phase-field simulations across synthetic media, sandstones, and bone have shown that macroscopic flow strength, a dissipative material property, scales as an exponential of the additive sum of normalized Minkowski functionals~\cite{guevel2022morphometric} (Fig.~\ref{fig:exp_scaling_baseline}A), and physics-informed inverse deep learning has confirmed that this law forms an invertible latent manifold~\cite{tian2025learning}. Crucially, surface chemical reaction network simulations of non-mixing solid--fluid interfaces demonstrate that interfacial chemical energetics, characteristic reaction timescales, and peak reaction rates obey the exact same additive exponential scaling~\cite{lindqwister2025chemical}. Under extreme coupled loading, however, this near-equilibrium baseline breaks down. Experimentally, in drained triaxial tests on water-saturated Savonni\`eres limestone~\cite{sari2022brittle} (Fig.~\ref{fig:exp_scaling_baseline}B), increasing confinement drives a sharp microstructural switch from grain-breakage shear bands (post-peak softening) to pore-collapse and interface-chemistry-driven compaction bands (continuous hardening). Likewise, coupled chemo-mechanical microstructural simulations~\cite{guevel2020viscous} and percolation theory show that extreme loading drives micro-cracking, dissolution, grain comminution, and pore-throat percolation into a strongly correlated cascade. Whenever such long-range spatial correlations emerge, damaged subdomains are no longer statistically independent and scale separation breaks down, invalidating the additive Boltzmann--Gibbs limit of Eq.~\eqref{eq:s_lin_EIT} and deforming the exponential morphometric scaling into a non-extensive potential governed by $\Phi > 0$.

To account for tightly coupled scales and non-additive phase spaces in the microcanonical ensemble, generalized statistical mechanics replaces the standard logarithm $\ln \Omega$ with deformed logarithms---most notably the Tsallis $q_0$-logarithm~\cite{tsallis1988possible} and the Kaniadakis $\kappa_0$-logarithm~\cite{kaniadakis2001non,kaniadakis2002statistical}:
\begin{align}
\text{(Tsallis)  }\Delta S_q &= k_B \ln_{q_0}(\Omega) = k_B \frac{\Omega^{1 - q_0} - 1}{1 - q_0} = \frac{k_B}{1 - q_0}\left[\exp\!\left((1 - q_0)\frac{S_0}{k_B}\Sigma\right) - 1\right], \\
\text{(Kaniadakis)   }\Delta S_\kappa &= k_B \ln_{\kappa_0}(\Omega) = k_B \frac{\Omega^{\kappa_0} - \Omega^{-\kappa_0}}{2\kappa_0} = \frac{k_B}{\kappa_0}\sinh\!\left(\kappa_0 \frac{S_0}{k_B}\Sigma\right),
\end{align}
where $q_0 \in \mathbb{R}$ and $\kappa_0 \in \mathbb{R}$ are the microscopic entropic indices. Because $S_0 / k_B$ scales with the extensive number of microscopic degrees of freedom within $V_{\mathrm{REV}}$, a finite continuum-scale non-extensivity requires rescaling the microscopic indices into macroscopic dimensionless indices:
\begin{equation}
1 - q \equiv (1 - q_0)\frac{S_0}{k_B}, \qquad \kappa \equiv \kappa_0\frac{S_0}{k_B}.
\label{eq:macro_rescaling}
\end{equation}
Substituting Eq.~\eqref{eq:macro_rescaling} into $S = S_0 + \Delta S$ yields the exact continuum-scale Tsallis and Kaniadakis entropy potentials:
\begin{align}
S_q(\Sigma) &= S_0 + \frac{S_0}{1 - q}\Bigl[\exp\bigl((1 - q)\Sigma\bigr) - 1\Bigr] \qquad \text{(Tsallis)}, \label{eq:tsallis_std} \\
S_\kappa(\Sigma) &= S_0 + \frac{S_0}{\kappa}\sinh(\kappa \Sigma) \qquad\qquad\qquad\qquad\;\; \text{(Kaniadakis)}. \label{eq:kaniadakis_std}
\end{align}
Both potentials smoothly recover the classical additive EIT Eq.~(\ref{eq:s_lin_EIT}) in the limits $q \to 1$ and $\kappa \to 0$ ($S_q = S_\kappa \to S_0(1 + \Sigma)$), and both capture identical exponential super-extensive runaway ($\sinh(\kappa \Sigma) = \frac{e^{\kappa\Sigma}-e^{-\kappa\Sigma}}{2} \approx \frac{1}{2}e^{\kappa\Sigma}$) for large positive arguments.

In standard continuum applications, however, $q$ and $\kappa$ are treated as fixed, empirically fitted material constants. This creates a fundamental physical contradiction for porous geomaterials: non-extensivity is not a static material property, but an emergent consequence of evolving pore topology. A fixed $q \neq 1$ or $\kappa \neq 0$ forces the medium to behave non-extensively even under gentle, uncoupled loading near equilibrium, while failing to adapt as damage localizes or heals.

\subsection{Parameter-Free Closure via the Topological Coupling Invariant ($\Phi$)}
To eliminate the arbitrary fitting constants $q$ and $\kappa$ in Eqs.~\eqref{eq:tsallis_std}--\eqref{eq:kaniadakis_std}, we replace $(1 - q)$ and $\kappa$ with a state-dependent, dimensionless \textit{topological coupling invariant} $\Phi \ge 0$ constructed directly from the four Minkowski dissipations. The most natural first choice would be an additive invariant, such as the arithmetic mean $\frac{1}{4}\sum_{i=0}^{3} |x_i|$ (proportional to the total dissipation $\Sigma = \sum_{i=0}^{3} x_i$ when all $x_i \ge 0$). However, an additive closure measures total dissipation regardless of which geometric modes are active: it is dominated by whichever single morphometer dissipates the most, effectively assuming scale separation akin to classical asymptotic expansions, which is the standard basis of most coupled theories (poromechanics, damage mechanics, breakage mechanics) \cite{coussy2004poromechanics,einav2007breakage,ZHANG201889}. Crucially, an additive $\Phi$ would activate non-extensivity even for a single uncoupled process, violating the near-equilibrium linear-EIT limit.

In this work, we draw motivation from microstructural observations (Fig.~\ref{fig:exp_scaling_baseline}, \cite{wong1997transition,wong2012brittle,BRANTUT201317,ZHANG201889}) and non-additive statistical mechanics \cite{tsallis1988possible,kaniadakis2001non} to develop a framework that does not assume scale separation, treating far-from-equilibrium runaway as a tightly coupled process requiring \textit{simultaneous} activation across all four topological degrees of freedom. The simplest symmetric, dimensionless, degree-one homogeneous invariant that enforces this condition is the geometric mean of the morphometric dissipations. Depending on whether topological coupling is governed by accumulated structural history or instantaneous multiphysics overlap, $\Phi$ takes two physical forms:
\begin{equation}
\Phi_{\mathrm{cum}}(t) = \left( \prod_{i=0}^{3} |x_i(t)| \right)^{1/4}, \qquad
\Phi_{\mathrm{rate}}(t) = \left( \prod_{i=0}^{3} \left| \frac{\dot{s}_i(t)}{\dot{S}_0} \right| \right)^{1/4},
\label{eq:phi_def}
\end{equation}
where $\dot{S}_0 = S_0 / \tau_0$ is the characteristic reference dissipation power (with $\tau_0$ denoting the characteristic relaxation timescale of the fastest active process), so that $\dot{s}_i / \dot{S}_0 = \tau_0 \dot{x}_i$ is the dimensionless dissipation rate of morphometer $i$. Taking absolute values $|x_i|$ and $|\dot{s}_i|$ ensures that $\Phi$ remains real-valued and non-negative even when constructive mechanisms (e.g., mineral healing or cementation) reverse the sign of individual morphometric fluxes. Since $S_0$ and $\tau_0$ are the only reference scales of the model, fixed from the linear-EIT baseline in Eq.~\eqref{eq:s_lin_EIT} as a configurational step, the term ``parameter-free'' used throughout this work refers specifically to the transition from linear to non-extensive thermodynamics: replacing the arbitrary entropic constants $(1 - q)$ and $\kappa$ with a morphometer-based topological coupling introduces zero additional fitting parameters.

Thermodynamically, $\Phi_{\mathrm{cum}}(x_i)$ and $\Phi_{\mathrm{rate}}(\dot{s}_i)$ represent the two asymptotic limits of a fading-memory internal-state variable with structural relaxation time $\tau_{\mathrm{mem}}$:
\begin{enumerate}
    \item \textit{Permanent Path Memory ($\tau_{\mathrm{mem}} \to \infty$, $\Phi = \Phi_{\mathrm{cum}}$):} $\Phi_{\mathrm{cum}}(x_i)$ is an exact internal state variable entering the continuum potential $S_\kappa(\Phi,\Sigma)$ and its full material time derivative (Section~2.4), retaining the complete history of prior microstructural damage. Physically, this limit describes brittle, low-temperature geomaterials---such as crystalline granite, cemented sandstone, or concrete---where micro-cracks, grain comminution, and etched pore networks remain permanently locked into the solid skeleton without healing or recrystallization.
    \item \textit{Zero-Memory Kinetic Limit ($\tau_{\mathrm{mem}} \to 0$, $\Phi = \Phi_{\mathrm{rate}}$):} Past structural history relaxes instantaneously, so $\Phi$ tracks only the concurrent dissipation power across $M_0$--$M_3$. In this kinetic resonance limit, $\Phi_{\mathrm{rate}}$ acts as an instantaneous coupling parameter rather than a state variable, so the state-memory derivative $\partial S_\kappa / \partial \Phi$ is identically absent from the conjugate driving force (Section~2.4), isolating instantaneous multiphysics overlap from sequential loading in our numerical benchmarks (Section~4). Physically, this limit applies to rapidly relaxing or dynamically annealing porous media---such as rock salt (halite), high-temperature ductile carbonates, or thixotropic clay gouges---where rapid recrystallization, pressure-solution healing, or particle rearrangement erases prior structural history, leaving non-extensivity governed strictly by concurrent dissipation power.
\end{enumerate}

Substituting $(1 - q) \to \Phi$ and $\kappa \to \Phi$ into Eqs.~\eqref{eq:tsallis_std}--\eqref{eq:kaniadakis_std} yields two parameter-free generalized entropy potentials:
\begin{align}
S_q(\Phi, \Sigma) &= S_0 + \frac{S_0}{\Phi}\bigl[\exp(\Phi \Sigma) - 1\bigr] \qquad \text{(Tsallis)}, \label{eq:tsallis} \\
S_\kappa(\Phi, \Sigma) &= S_0 + \frac{S_0}{\Phi}\sinh(\Phi \Sigma) \qquad\qquad\;\; \text{(Kaniadakis)}. \label{eq:kaniadakis}
\end{align}
The choice of the multiplicative closure for $\Phi$ (Eq.~\ref{eq:phi_def}) enforces an automatic physical switch without free parameters. If even a single Minkowski functional remains static ($x_i = 0$ or $\dot{s}_i = 0$), we obtain 
\textbf{near-equilibrium collapse}, since the product vanishes identically ($\Phi = 0$), forcing both potentials back to classical additive EIT (Eq.~\ref{eq:s_lin_EIT}), $S_q = S_{\kappa} \to S_0(1 + \Sigma)$. Otherwise,
\textbf{far-From-Equilibrium activation ($\Phi > 0$)} is achieved \textit{only} when THMC stressors couple all four morphometers concurrently and non-extensivity gets activated.

Notably, while Eqs.~\eqref{eq:tsallis} and~\eqref{eq:kaniadakis} share identical near-equilibrium and positive runaway limits, they exhibit opposite symmetries under sign reversal of the morphometric entropy ($\Sigma < 0$) during energy-absorbing processes like over-healing or cementation: the Tsallis potential flattens asymmetrically toward $S_0(1 - 1/\Phi)$ and can turn negative as $\Sigma \to -\infty$, whereas the Kaniadakis excess entropy is strictly odd in $\Sigma$, ensuring that its thermodynamic derivative ($\cosh(\Phi\Sigma) \ge 1$) remains strictly positive and symmetric across sign reversals.

\subsection{Continuum Evolution Equations and the Clausius--Duhem Inequality}
To derive the far-from-equilibrium continuum driving forces, we evaluate the material time derivative of the generalized morphometric entropy potential of the pore-space REV ($\dot{S}={\dot S_{q,\kappa}}$),
\begin{equation}
\dot{S} = \frac{\partial S}{\partial \Sigma}\dot{\Sigma} + \frac{\partial S}{\partial \Phi}\dot{\Phi} = \sum_{i=0}^{3} \frac{\partial S}{\partial x_i}\dot{x}_i.
\label{eq:clausius_start}
\end{equation}
For a purely dissipative system (no constructive mass or chemical-energy import), $\dot{S}$ coincides directly with the irreversible entropy production rate, $\dot{S}_{\mathrm{irr}} = \dot{S} \ge 0$. In an open chemically reactive REV undergoing constructive mineral precipitation or healing (see Path~2 in Section~4), the standard open-system entropy balance (De Donder decomposition) reads $\dot{S} = \dot{S}_{\mathrm{irr}} + \dot{S}_{\mathrm{ext}}$, where $\dot{S}_{\mathrm{ext}}$ is the external entropy exchanged with the supersaturated pore-fluid reservoir. Local structural ordering of the solid skeleton ($\dot{x}_i < 0$, $\dot{S} < 0$) is therefore fully consistent with the Second Law ($\dot{S}_{\mathrm{irr}} \ge 0$) because the reduction in configurational pore-space disorder is thermodynamically compensated by chemical free-energy dissipation and entropy export ($-\dot{S}_{\mathrm{ext}} > |\dot{S}|$) to the surrounding fluid phase. These concepts also hold true in an open thermo-mechanical system with elastic stored energy, as formalized via the Coleman--Noll procedure in Section~\ref{sec:constitutive}.

For the Kaniadakis potential~\eqref{eq:kaniadakis}, the partial derivatives with respect to $\Sigma$ and $\Phi$ are
\begin{align}
\frac{\partial S_\kappa}{\partial \Sigma} &= S_0 \cosh(\Phi\Sigma), \\
\frac{\partial S_\kappa}{\partial \Phi} &= \frac{S_0}{\Phi^2}\bigl[\Phi\Sigma\cosh(\Phi\Sigma) - \sinh(\Phi\Sigma)\bigr],
\end{align}
while for the Tsallis potential~\eqref{eq:tsallis}, they are
\begin{align}
\frac{\partial S_q}{\partial \Sigma} &= S_0 e^{\Phi\Sigma}, \\
\frac{\partial S_q}{\partial \Phi} &= \frac{S_0}{\Phi^2}(\Phi\Sigma e^{\Phi\Sigma} - e^{\Phi\Sigma} + 1).
\end{align}

Recall from Section~2.1 that the rate of total normalized dissipation is $\dot{\Sigma} = \sum_{i=0}^{3} \dot{x}_i = \sum_{i=0}^{3} \frac{\dot{s}_i}{S_0}$. For the cumulative internal state variable $\Phi = \Phi_{\mathrm{cum}} = (\prod_{i=0}^{3} |x_i|)^{1/4}$, logarithmic differentiation of $|x_i|$ yields (for $x_i \neq 0$):
\begin{equation}
\dot{\Phi}_{\mathrm{cum}} = \frac{\Phi_{\mathrm{cum}}}{4}\sum_{i=0}^{3} \frac{\dot{x}_i}{x_i} = \frac{\Phi_{\mathrm{cum}}}{4}\sum_{i=0}^{3} \frac{\dot{s}_i}{\Delta s_i}.
\label{eq:phi_dot}
\end{equation}
Defining the dimensionless, state-dependent thermodynamic amplification factor $\mathcal{A}_i \equiv S_0^{-1}\bigl(\partial S / \partial x_i\bigr)$, substituting $\dot{x}_i = \frac{1}{S_0}\sum_\alpha F_i^{(\alpha)}\dot{M}_i^{(\alpha)}$ from Eqs.~\eqref{eq:s_rate} and~\eqref{eq:xi_def} into Eq.~\eqref{eq:clausius_start}, and factoring out $\dot{M}_i^{(\alpha)}$ yields the generalized Clausius--Duhem dissipation inequality:
\begin{equation}
\dot{S}_{\mathrm{irr}} = \sum_{i=0}^{3}\sum_{\alpha \in \{T,H,M,C\}} \bigl(\mathcal{A}_i F_i^{(\alpha)}\bigr)\dot{M}_i^{(\alpha)} \ge 0.
\label{eq:clausius_duhem}
\end{equation}
Each morphometric flux $\dot{M}_i^{(\alpha)}$ is thus driven by an effective thermodynamic force, $F_{\mathrm{eff},i}^{(\alpha)} = \mathcal{A}_i F_i^{(\alpha)}$, scaled by the dimensionless amplification factor:
\begin{align}
\mathcal{A}_i^q(\Phi,\Sigma) &= e^{\Phi\Sigma} + \frac{\Phi\Sigma e^{\Phi\Sigma} - e^{\Phi\Sigma} + 1}{4\Phi x_i} \qquad\qquad\qquad \text{(Tsallis)}, \label{eq:Aq_sec2} \\
\Ak(\Phi,\Sigma) &= \cosh(\Phi\Sigma) + \frac{\Phi\Sigma\cosh(\Phi\Sigma) - \sinh(\Phi\Sigma)}{4\Phi x_i} \qquad \text{(Kaniadakis)}. \label{eq:Ak_sec2}
\end{align}
Physically, the amplification factors $\mathcal{A}_i^q(\Phi,\Sigma)$ and $\Ak(\Phi, \Sigma)$ act as dimensionless thermodynamic gain factors that scale the entropy production of each geometric mode relative to classical linear EIT (where $\mathcal{A}_i^{q,\kappa} \to 1$ as $\Phi \to 0$). The second term in Eqs.~\eqref{eq:Aq_sec2}--\eqref{eq:Ak_sec2} captures path-dependent memory and automatically arbitrates competing timescales through its $1/x_i$ dependence: We refer to this $1/(4\Phi x_i)$ feedback as \textit{bottleneck-lifting}: whenever all four modes evolve co-directionally ($x_i\Sigma > 0$), the path-memory term channels the largest thermodynamic gain to the slowest, rate-limiting morphometer (smallest $|x_i|$), accelerating it toward synchronization with the faster modes and preventing any single sluggish process from arresting cooperative runaway.  Conversely, when a mode opposes the net global trend ($x_i \Sigma < 0$), this memory term turns negative and drives $\Ak \to 0^+$, imposing an endogenous thermodynamic brake. Despite the $1/x_i$ factor, the expression remains free of singularities near equilibrium: as $\Phi \to 0$, the Kaniadakis memory term vanishes smoothly as $\mathcal{O}(\Phi^2)$ (Appendix~\ref{app:taylor}), while in the zero-memory kinetic limit ($\Phi = \Phi_{\mathrm{rate}}$), omitting $\frac{\partial S_\kappa}{\partial \Phi}\dot{\Phi}$ reduces Eq.~\eqref{eq:Ak_sec2} directly to $\Ak = \cosh(\Phi_{\mathrm{rate}}\Sigma)$.

Finally, a mathematically convenient and physically acceptable way of closing the morphometric fluxes is with the linear Onsager kinetics of Eq.~(\ref{eq:s_rate}) driven by the effective Kaniadakis/Tsallis forces (we will test and revisit this assumption in section \ref{sec:plasticity_implications}), $\dot{M}_i^{(\alpha)} = L_i^{(\alpha)} \Ak F_i^{(\alpha)}$ (with non-negative kinetic mobilities $L_i^{(\alpha)} \ge 0$), guaranteeing non-negative entropy production:
\begin{equation}
\dot{S}_{\mathrm{irr}} = \sum_{i=0}^{3}\sum_{\alpha \in \{T,H,M,C\}} L_i^{(\alpha)} \bigl(\Ak F_i^{(\alpha)}\bigr)^2 \ge 0.
\label{eq:onsager_pos}
\end{equation}
Physically, the non-negative Onsager kinetic mobilities $L_i^{(\alpha)} \ge 0$ are material-specific rate or transport coefficients (such as inverse viscosity, hydraulic conductivity, or chemical reaction-rate constants) that govern the baseline near-equilibrium responsiveness of morphometer $M_i$ to each THMC driving force $F_i^{(\alpha)}$ while ensuring strict compliance with the Second Law ($\dot{S}_{\mathrm{irr}} \ge 0$). We note that non-dissipative (antisymmetric, gyroscopic) cross-couplings, such as mass-conserving solute transport in chemo-mechanical phase-field formulations~\cite{guevel2020viscous}, can be superposed onto the Onsager flux closure without altering the non-negativity of $\dot{S}_{\mathrm{irr}}$ in Eq.~\eqref{eq:onsager_pos}. In continuum thermo-elasto-viscoplasticity, this state-dependent amplification $\Ak$ maps directly onto an effective viscosity collapse and emergent flow-rule non-associativity, as derived in Section~\ref{sec:constitutive}.

Most importantly, Eq.~\eqref{eq:onsager_pos} reveals why the Kaniadakis potential is thermodynamically preferred when constructive healing competes with destructive damage. Because $\cosh(\Phi\Sigma) \ge 1$ is strictly even and positive, the primary amplification never decays below unity when $\Sigma < 0$, and because $z\cosh z - \sinh z$ is an odd function of $z = \Phi\Sigma$, the memory term remains smooth and non-negative whenever $x_i$ and $\Sigma$ share the same sign across zero crossings. By contrast, the asymmetric Tsallis exponential $e^{\Phi\Sigma}$ decays toward zero for $\Sigma < 0$, artificially stalling healing kinetics and risking sign inversions in $\mathcal{A}_i^q$ across zero crossings. In the sections that follow, we evaluate both formulations side by side to map their shared regimes, contrast their response under sign reversal, and establish the practical limits of the Tsallis potential.

As a final note on the theory, it needs to be pointed that differentiating $S_\kappa(\Phi,\Sigma)$ twice with respect to total cumulative dissipation $\Sigma$ at fixed $\Phi$ yields
\begin{equation}
\frac{\partial^2 S_\kappa}{\partial \Sigma^2} = S_0 \Phi \sinh(\Phi \Sigma).
\label{eq:convexity_flip}
\end{equation}
While classical equilibrium thermodynamics requires a concave entropy ($\partial^2 S / \partial \Sigma^2 \le 0$) to guarantee homogeneous stability, non-extensive statistical mechanics opens the door to a convex entropy regime. In statistical physics, the loss of concavity (usually called a \textit{convex intruder} or a \textit{convex dip} \cite{gross2001microcanonical}) is associated with ensemble inequivalence, spinodal instability, and spatial phase separation, along with effects like negative heat capacity of the system. When applied to the mechanical response of porous materials, this convex intruder will be explored for its connections to classical material bifurcations like strain localization into shear or compaction bands, in accordance with the early works of Hill \cite{HILL1958236,Hill1962AccelerationWI} and subsequent studies since \cite{osti_7343664,rudnicki1975conditions,vardoulakis1979bifurcation,NICOT201589,VEVEAKIS2015231}. 

\section{Hanel--Thurner Mapping to Evolving Pore-Space Fractality}
Having established the parameter-free Kaniadakis entropy potential $S_\kappa(\Phi, \Sigma)$ in Section~2, we need to assess its performance against standard metrics and diagnostics. To this end, we will first classify the new entropy measure according to the Hanel-Thurner $(c, d)$ universality class mapping~\cite{hanel2011comprehensive}, validating it as a non-extensive generalized measure, before developing metrics to link its non-extensive scaling directly to the evolving geometry of the pore network and establish objective diagnostics for the onset of runaway. 

In statistical physics, a \textit{universality class} groups distinct physical systems that share the same asymptotic scaling of accessible microstates $W(N)$ with system size $N$, and therefore obey the same macroscopic entropy functional, regardless of their microscopic details. By mapping our topological coupling invariant $\Phi$ onto the Hanel--Thurner universality classification~\cite{hanel2011comprehensive}, Section~3.1 translates entropic non-extensivity into a closed-form evolution law for the pore-space fractal dimension $\Df(t)$, while Section~3.2 introduces two dimensionless diagnostics, the timescale separation ratio $\R$ and the non-linearity index $\eta$, to objectively arbitrate linear versus runaway regimes.

\subsection{Asymptotic Universality Class and Closed-Form Fractal Evolution}
In the Hanel--Thurner $(c, d)$ classification of generalized entropies~\cite{hanel2011comprehensive}, the asymptotic universality class of a strongly correlated system is determined by how its phase-space multiplicity $W(N_{\mathrm{eff}})$ scales with effective system size $N_{\mathrm{eff}}$ as $N_{\mathrm{eff}} \to \infty$. In a porous medium subjected to multiphysics loading, the geometric measure governing microstate scaling shifts with the dominant stressor (porosity $M_0$ in compaction, surface area $M_1$ in dissolution, curvature $M_2$ in comminution, and connectivity $M_3$ in percolation). Defining the intrinsic morphometric densities $m_i = M_i / V_{\mathrm{REV}}$ (dimension $L^{-i}$) and their dimensionless ratios relative to the intact reference state, $\tilde{m}_i = m_i / m_{i,0}$, the effective system size $N_{\mathrm{eff}}$ scales directly with the active dimensionless morphometric ratios $\tilde{m}_i$ within $V_{\mathrm{REV}}$.

Within the Hanel--Thurner framework, classical Boltzmann--Gibbs statistics corresponds to $(c, d) = (1, 1)$, whereas power-law non-extensive entropies scaling asymptotically as $S(W) \sim W^{1-c}$ occupy the $c < 1$ universality class. For the Tsallis potential~\eqref{eq:tsallis}, the super-extensive exponent maps directly to $1 - c = 1 - q = \Phi$. Because the Kaniadakis potential~\eqref{eq:kaniadakis} satisfies $\sinh(\Phi\Sigma) \approx \frac{1}{2}\exp(\Phi\Sigma)$ in the runaway limit ($\Phi\Sigma \gg 1$), both formulations belong to the exact same asymptotic universality class:
\begin{equation}
1 - c = \Phi \qquad (c = 1 - \Phi).
\label{eq:ht_class}
\end{equation}
It is obvious that for $\Phi\to 0$ we indeed  retrieve linear additivity and the classical Boltzmann--Gibbs statistics. Thus, the topological coupling invariant $\Phi$ serves as the physical realization of the Hanel--Thurner scaling exponent $1 - c$, while the Kaniadakis formulation preserves even--odd symmetry and thermodynamic stability near $\Sigma = 0$. To connect this entropic scaling exponent to measurable pore-space geometry without introducing empirical fitting constants, we will introduce the fractal dimension of the porous medium, $D_f$. Here, the pore-space fractal dimension $\Df \in [2, 3]$ quantifies how densely the active microstructure fills three-dimensional Euclidean space across length scales: an intact, statistically homogeneous matrix is space-filling ($\Df = 3$), whereas a fractured or localized medium concentrates its active void network onto lower-dimensional, scale-invariant pathways ($\Df < 3$), approaching $\Df = 2$ as damage collapses onto a through-going planar fracture (localization bands like shear or compaction bands). 

Consider a porous REV of size $L$ whose undamaged microstructure scales with its initial fractal dimension $\Dfo$ as $N_0 \sim L^{\Dfo}$. During damage ($\Sigma > 0$), deformation localizes onto a lower-dimensional fracture network of dimension $\Df(t) \le \Dfo$, reducing the active degrees of freedom to $N_{\mathrm{act}} \sim L^{\Df} = N_0^{\Df/\Dfo}$. As a minimal \textit{constitutive hypothesis}, we equate this geometric ratio $\Df/\Dfo$ directly with the Hanel--Thurner scaling exponent $c = 1 - \Phi$. Physically, this ties the loss of accessible thermodynamic states ($1 - c$) directly to the fractal reduction of the pore network, while providing a tractable closure that avoids nonlinear PDEs and isolates the framework's behavior at the material-point level. From Eq.~\eqref{eq:ht_class}, this yields a relative fractal deficit $\delta_f \equiv (\Dfo - \Df)/\Dfo = \Phi$ during damage. Extending the relation symmetrically to constructive healing ($\Sigma < 0$) via $\delta_f \equiv \operatorname{sgn}(\Sigma)\,\Phi$ and capping $\Df$ at the physical three-dimensional ceiling ($\Df \le 3$) unifies intact ($\Dfo = 3$) and pre-fractured ($\Dfo < 3$) geomaterials in a single evolution law:
\begin{equation}
\Df(t) = \min\!\Bigl[3,\; \Dfo\bigl(1 - \operatorname{sgn}(\Sigma)\,\Phi(t)\bigr)\Bigr],
\label{eq:Df_unified}
\end{equation}
where $\Dfo \in (2, 3]$ is the undamaged baseline fractal dimension of the pore network. Because Eq.~\eqref{eq:Df_unified} is a zero-parameter leading-order closure, it will break down whenever thermodynamic correlations decouple from monofractal geometry (in which case $\Df/\Dfo \neq c$ and non-linear correlations will need to be explored). This can occur in three main regimes: under long-range non-geometric interactions (such as electrostatic clay swelling or jammed force chains that restrict $c < 1$ without collapsing $\Df$), in strongly multifractal microstructures where the link between $c$ and $\Df/\Dfo$ becomes nonlinear, or under rapid shock loading where states freeze kinetically faster than the pore network can reorganize. Crucially, because $\Df(t)$ (via box-counting) and $\Phi(t)$ (via $M_0$--$M_3$) can be measured independently in 4D micro-CT, this constitutive bridge is directly testable and can be extended wherever deviations appear.

For cumulative path-memory evolution ($\Phi = \Phi_{\mathrm{cum}}$) under destructive loading ($\Sigma > 0$), differentiating $D_f = D_{f,0}(1 - \Phi_{\mathrm{cum}})$ with respect to time and substituting $\dot{\Phi}_{\mathrm{cum}}$ from Eq.~\eqref{eq:phi_dot} together with the Onsager flux closure $\dot{M}_i^{(\alpha)} = L_i^{(\alpha)} \Ak F_i^{(\alpha)}$ from Section~2.4 transforms $D_f(t)$ from an empirically fitted input into a time-evolving continuum state variable that allows to track the evolution of the fractal dimension for a given thermodynamic loading and microstructural response:
\begin{equation}
\dot{D}_f = -\frac{D_{f,0} - D_f}{4} \sum_{i=0}^{3} \frac{\Ak(D_f, \Sigma)}{\Delta s_i} \sum_{\alpha \in \{T,H,M,C\}} L_i^{(\alpha)} \bigl(F_i^{(\alpha)}\bigr)^2.
\label{eq:Df_dot}
\end{equation}
Note that Eq.~\eqref{eq:Df_dot} applies specifically to the cumulative-memory closure $\Phi = \Phi_{\mathrm{cum}}$; under the zero-memory kinetic limit $\Phi = \Phi_{\mathrm{rate}}$, $D_f(t)$ is evaluated algebraically at each instant directly from Eq.~\eqref{eq:Df_unified}.

Localized (catastrophic) failure occurs when damage collapses the pore network to a critical percolation dimension $\Dperc \in [2, \Dfo)$; for instance, $\Dperc = 2.0$ for a through-going planar fracture, i.e. a 2D localization band cutting through 3D space. Setting $\Df = \Dperc$ in Eq.~\eqref{eq:Df_unified} immediately defines the maximum \textit{fractal headroom} available before thermodynamic runaway:
\begin{equation}
\Phi_{\mathrm{crit}} = 1 - \frac{\Dperc}{\Dfo}.
\label{eq:phi_crit}
\end{equation}
Consequently, a naturally fractured rock ($\Dfo < 3$) has strictly less damage headroom than an intact 3D matrix ($\Dfo = 3$), meaning it requires less coupled dissipation to fail; at the same time, it retains upward room to heal ($\Df \to 3$) under precipitation. For example, for failure along a 2D fracture plane ($\Dperc = 2$), an intact matrix ($\Dfo = 3$) has $\Phi_{\mathrm{crit}} = 1/3$, whereas a pre-fractured rock ($\Dfo = 2.5$) has only $\Phi_{\mathrm{crit}} = 1/5$, reducing its margin against localization by 40\%.

\subsection{Objective Diagnostics: Timescale Ratio ($\R$) and Non-Linearity Index ($\eta$)}
To test our central hypothesis, that morphometric dissipations with competing physical timescales objectively arbitrate between classical linear EIT and far-from-equilibrium non-extensive regimes (both destructive runaway and cooperative healing), we introduce two dimensionless diagnostics:

\paragraph{\textbf{Timescale Separation Ratio ($\R$):}} Consistent with the multi-mechanism dissipation decomposition in Eq.~\eqref{eq:s_rate}, assigning each active morphometric--physical channel $(i, \alpha)$ (morphometer $i \in \{0,1,2,3\}$ driven by THMC mechanism or sub-process $\alpha$) a characteristic relaxation timescale $\tau_i^{(\alpha)} > 0$, we define
\begin{equation}
\R = \frac{\max_{(i,\alpha)}\!\bigl(\tau_i^{(\alpha)}\bigr)}{\min_{(i,\alpha)}\!\bigl(\tau_i^{(\alpha)}\bigr)} \ge 1,
\label{eq:R_def}
\end{equation}
where $\R \approx 1$ denotes \textit{resonant coupling} (overlapping timescales) and $\R \gg 1$ denotes \textit{separated timescales}. When each morphometer is governed by a single dominant THMC mechanism ($\tau_i^{(\alpha)} = \tau_i = \tau_{\alpha(i)}$, as in Paths~1 and~3), Eq.~\eqref{eq:R_def} measures inter-modal separation across $M_0$--$M_3$; when opposing processes act concurrently on the same morphometers (as in Path~2), it measures the intra-modal separation between competing physical timescales (mechanical vs chemical processes for example).

\paragraph{\textbf{Non-Linearity Index ($\eta$):}} We quantify the exact fractional deviation of the Kaniadakis or Tsallis excess entropy $S_{\kappa,q} - S_0$ from the classical additive EIT baseline $S_{\mathrm{lin}} - S_0 = S_0 \Sigma$:
    \begin{equation}
    \eta(t) = \frac{S_{\kappa,q}(t) - S_{\mathrm{lin}}(t)}{S_{\mathrm{lin}}(t) - S_0} = \frac{\sinh(\Phi \Sigma)}{\Phi \Sigma} - 1 \ge 0.
    \label{eq:eta_def}
    \end{equation}

Near equilibrium ($\Phi\Sigma \to 0$), $\eta$ and the Kaniadakis memory term are evaluated via their exact small-argument Taylor expansions to eliminate $0/0$ cancellation (Appendix~\ref{app:taylor}). Because $\sinh(z)/z$ is an even function of $z = \Phi\Sigma$, the Kaniadakis non-linearity index remains strictly non-negative ($\eta \ge 0$) across sign reversals ($\Sigma < 0$), unlike its asymmetric Tsallis counterpart. Using the leading-order Taylor expansion $\eta \approx (\Phi\Sigma)^2 / 6$, 
\begin{equation}
 (\Phi\Sigma)_{\mathrm{lin}} = \sqrt{6 \eta}.
 \label{eq:critical_dissipation_lin}
\end{equation}
Setting an engineering threshold of $\eta = 0.1$ (a 10\% deviation from additivity) establishes a critical linearity boundary at $(\Phi\Sigma)^{(10\%)}_{\mathrm{lin}} = \sqrt{0.6} \approx 0.775$. Regimes with $\eta < 0.1$ are accurately captured by classical linear EIT, whereas $\eta \ge 1$ marks the onset of super-extensive Kaniadakis runaway. We adopt this 10\% limit as our standard benchmark throughout this work, while in Section~5 we also test how the macroscopic material response correlates with a stricter 1\% departure-from-linearity threshold ($\eta = 0.01$, corresponding to $(\Phi\Sigma)^{(1\%)}_{\mathrm{lin}} \approx 0.245$).

\section{Mapping the Linear-to-Non-Extensive Transition in THMC Systems}

The theoretical framework in Sections~2 and~3 sets in place two testable and falsifiable hypotheses: (i) the dimensionless timescale separation ratio $\R$ acts as an objective dynamical switch between classical linear EIT ($\eta < 0.1$) and super-extensive Kaniadakis runaway ($\eta \ge 1$), independent of total energy input; and (ii) pre-existing pore-space fractality ($\Dfo < 3$) systematically compresses safety margins by reducing fractal headroom $\Phi_{\mathrm{crit}}$, while sign reversals in dissipation ($\Sigma < 0$) invalidate asymmetric Tsallis kinetics and establish the symmetric Kaniadakis potential as thermodynamically necessary.

To bridge the continuum theory to dimensionless benchmark ODEs, we normalize time by the characteristic relaxation timescale of the fastest active process, $\tilde{t} = t / \tau_0$. Substituting the Onsager flux closure $\dot{M}_i^{(\alpha)} = L_i^{(\alpha)} \Ak F_i^{(\alpha)}$ from Section~2.4 into $\dot{x}_i = \frac{1}{S_0}\sum_\alpha F_i^{(\alpha)}\dot{M}_i^{(\alpha)}$ yields the master four-component evolution system:
\begin{equation}
\frac{dx_i}{d\tilde{t}} = \Ak(\Phi, \Sigma)\, f_i^2(\tilde{t}), \qquad f_i^2(\tilde{t}) \equiv \frac{\tau_0}{S_0}\sum_\alpha L_i^{(\alpha)}(F_i^{(\alpha)})^2, \qquad i \in \{0, 1, 2, 3\},
\label{eq:dimless_ode}
\end{equation}
where $f_i^2(\tilde{t})$ is the dimensionless external thermodynamic forcing acting on morphometer $i$.

In continuum mechanics, isolating the homogeneous REV (material-point) response via Eq.~\eqref{eq:dimless_ode} is a necessary first step before full-field spatial integration: it verifies the intrinsic thermodynamic stability, sign-reversal symmetry, and bifurcation thresholds of the constitutive kernel free from boundary-condition or discretization effects. Because regularized 3D PDE formulations are already established for all three loading classes---coupled THM triaxial localization~\cite{lin2020heuristic,sari2020viscoplastic}, pore-scale dissolution and cementation~\cite{guevel2020viscous,lesueur2020permeability,lesueur2022influence}, and 3D chemically active shear zones~\cite{poulet2017multiphysics}---the reduced ODE systems below isolate the exact local topological switch ($\Phi, \Ak$) governing material-point evolution at the Gauss points of those continuum solvers.

We evaluate three canonical benchmark paths spanning the fundamental mathematical topologies of multiphysics coupling:
\begin{enumerate}
    \item \textbf{Path 1 (Co-Directional Coupling):} All four morphometers degrade continuously ($\dot{x}_i > 0$), testing timescale separation at strictly equal input energy and contrasting active rate resonance ($\Phi_{\mathrm{rate}}$) against cumulative path memory ($\Phi_{\mathrm{cum}}$).
    \item \textbf{Path 2 (Competing / Sign-Reversing Coupling):} Opposing destructive and constructive fluxes reverse the sign of $\dot{x}_i$ and $\Sigma$, stress-testing Tsallis versus Kaniadakis stability under cumulative history ($\Phi_{\mathrm{cum}}$).
    \item \textbf{Path 3 (Threshold-Gated / Self-Excited Feedback):} Dormant chemical--hydraulic modes ignite only when frictional heating crosses a thermal threshold, testing delayed activation of $\Phi_{\mathrm{cum}}$ and post-ignition warning windows.
\end{enumerate}
Below, we derive the symmetry-reduced dynamics, exact analytical stability boundaries, and $(\R, \Dfo)$ phase diagrams for each path, reserving a comparative synthesis and broader engineering implications for Section~6. Small-argument regularizations and stiff solver settings are detailed in Appendix~\ref{app:taylor}, while general four-component IVPs, blow-up derivations, and the master reproducibility table are collected in Appendix~\ref{app:ivp} (with all scripts provided in the supplementary material).

\subsection{Path 1: Acidized Triaxial Compression (Co-Directional Coupling)}

\paragraph{Physical Setup and Symmetry-Reduced Dynamics.}
Under ramped deviatoric stress combined with reactive fluid flow, fast mechanical modes---pore compaction/cracking ($M_0$) and grain comminution ($M_2$)---operate on the mechanical timescale $\tau_M$, whereas slow chemo-hydraulic modes---fluid-assisted surface etching or grain-interface debonding ($M_1$) and pore-connectivity collapse or wormhole percolation ($M_3$)---operate on the chemical timescale $\tau_C$~\cite{lin2020heuristic,sari2020viscoplastic,sari2022brittle}. Normalizing time by $\tau_0 = \tau_M$ sets $\tilde{\tau}_0 = \tilde{\tau}_2 = 1$ and $\tilde{\tau}_1 = \tilde{\tau}_3 = \R \equiv \tau_C / \tau_M$. To isolate timescale separation from total energy input, we prescribe an equal-energy forcing pulse for each morphometer,
\begin{equation}
f_i^2(\tilde{t}) = \frac{E_0}{\tilde{\tau}_i}\exp\!\left(-\frac{\tilde{t}}{\tilde{\tau}_i}\right), \qquad \int_0^\infty f_i^2(\tilde{t})\,d\tilde{t} = E_0,
\label{eq:p1_forcing}
\end{equation}
where $E_0 > 0$ measures the total normalized linear-limit dissipation delivered to each morphometer in multiples of $S_0$ ($\Sigma_{\mathrm{lin}}(\infty) = 4E_0$).

Because of pairwise timescale symmetry ($\tilde{\tau}_0 = \tilde{\tau}_2 = 1$, $\tilde{\tau}_1 = \tilde{\tau}_3 = \R$), the four-component system~\eqref{eq:dimless_ode} reduces cleanly under both dynamical closures:
\begin{itemize}
    \item \textit{Active Rate Coupling ($\Phi = \Phi_{\mathrm{rate}}$) $\to$ Scalar 1-ODE:} Evaluating the geometric mean of Eq.~\eqref{eq:p1_forcing} analytically gives
    \begin{equation}
    \Phi_{\mathrm{rate}}(\tilde{t}) = \frac{E_0}{\sqrt{\R}}\exp\!\left[-\frac{1}{2}\left(1 + \frac{1}{\R}\right)\tilde{t}\right].
    \label{eq:phi_rate_path1}
    \end{equation}
    Because $\Phi_{\mathrm{rate}}(\tilde{t})$ depends explicitly on time alone, $\Ak = \cosh(\Phi_{\mathrm{rate}}\Sigma)$ is identical across all four modes, collapsing Eq.~\eqref{eq:dimless_ode} to a single scalar ODE for total dissipation $\Sigma(\tilde{t})$:
    \begin{equation}
    \frac{d\Sigma}{d\tilde{t}} = 2 E_0 \!\left(e^{-\tilde{t}} + \frac{1}{\R} e^{-\tilde{t}/\R}\right) \cosh\!\bigl(\Phi_{\mathrm{rate}}(\tilde{t})\,\Sigma\bigr).
    \label{eq:path1_reduced_rate}
    \end{equation}
    \item \textit{Cumulative Path Memory ($\Phi = \Phi_{\mathrm{cum}}$) $\to$ Coupled 2-ODE:} Pairwise symmetry enforces $x_0 = x_2 \equiv x_M(\tilde{t})$ and $x_1 = x_3 \equiv x_C(\tilde{t})$, yielding $\Sigma = 2(x_M + x_C)$, $\Phi_{\mathrm{cum}} = \sqrt{x_M x_C}$, and $z = 2\sqrt{x_M x_C}(x_M + x_C)$, reducing Eq.~\eqref{eq:dimless_ode} to two coupled ODEs:
    \begin{equation}
    \frac{dx_M}{d\tilde{t}} = \mathcal{A}_M^\kappa(x_M, x_C)\, E_0 e^{-\tilde{t}}, \qquad
    \frac{dx_C}{d\tilde{t}} = \mathcal{A}_C^\kappa(x_M, x_C)\, \frac{E_0}{\R} e^{-\tilde{t}/\R},
    \label{eq:path1_reduced_cum}
    \end{equation}
    where $\mathcal{A}_{M,C}^\kappa(x_M, x_C) = \cosh(z) + [z\cosh(z) - \sinh(z)]/(4\Phi_{\mathrm{cum}}x_{M,C})$.
\end{itemize}

\begin{figure}[t]
\centering
\includegraphics[width=\textwidth]{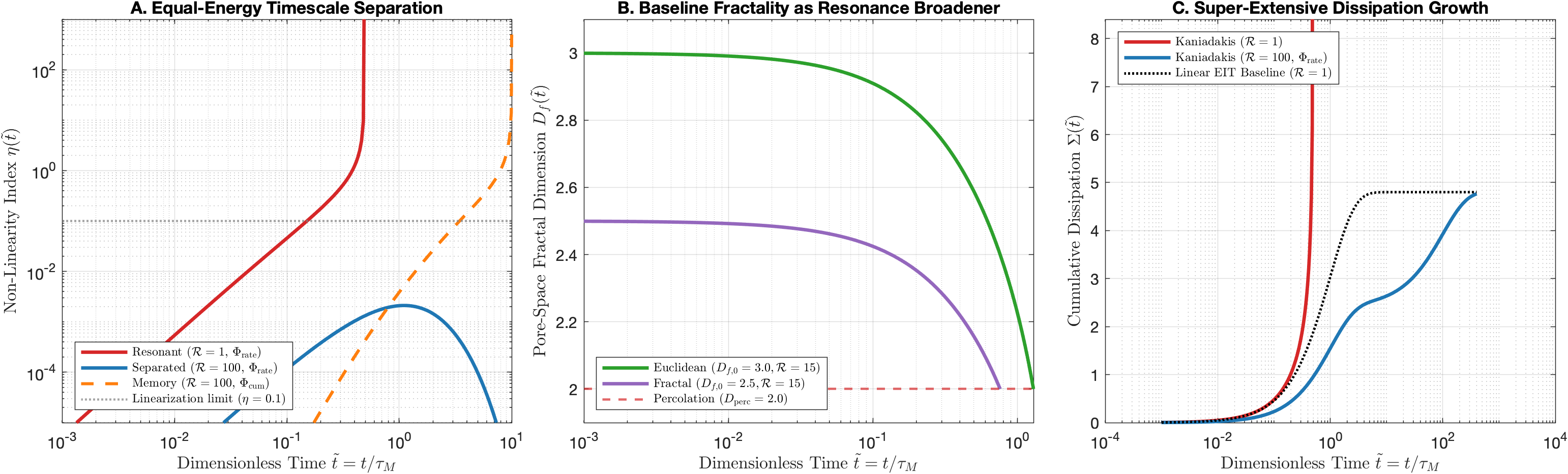}
\caption{\textbf{Path~1 (Acidized Triaxial Compression) equal-energy trajectories ($E_0 = 1.2$, $D_{\mathrm{perc}} = 2.0$) (Eqs.~\eqref{eq:p1_forcing}--\eqref{eq:path1_reduced_cum}).}
(\textbf{A}) Evolution of the dimensionless non-linearity index $\eta(\tilde{t})$ versus dimensionless time $\tilde{t} = t/\tau_M$ under strictly equal input energy per morphometer. When mechanical and chemical timescales overlap ($\mathcal{R} = 1$, red), active rate coupling ($\Phi_{\mathrm{rate}}$) drives $\eta$ past the $10\%$ linearization boundary ($\eta = 0.1$, gray dotted line) into finite-time super-extensive runaway ($\tilde{t}_{\mathrm{run}} \approx 0.49$). Separating the timescales by two orders of magnitude ($\mathcal{R} = 100$, blue) suppresses $\Phi_{\mathrm{rate}}$ and keeps $\eta \ll 0.1$ throughout, objectively restoring classical linear EIT without reducing total energy input. By contrast, under permanent cumulative path memory ($\Phi_{\mathrm{cum}}$ at $\mathcal{R} = 100$, orange dashed), early mechanical damage is retained and delays, rather than prevents, runaway until slow chemical modes catch up ($\tilde{t} \sim 10$).
(\textbf{B}) Monotonic evolution of pore-space fractal dimension $D_f(\tilde{t})$ under cumulative memory ($\Phi_{\mathrm{cum}}$) at moderate timescale separation ($\mathcal{R} = 15$). Lowering the initial baseline from an intact Euclidean matrix ($D_{f,0} = 3.0$, green) to a pre-existing fractal rock ($D_{f,0} = 2.5$, purple) compresses the available damage headroom ($\Phi_{\mathrm{crit}} = 0.200$ vs.\ $0.333$), cutting the time to catastrophic percolation ($D_{\mathrm{perc}} = 2.0$, red dashed) nearly in half.
(\textbf{C}) Total normalized cumulative dissipation $\Sigma(\tilde{t})$ comparing the Kaniadakis trajectories against the classical linear EIT baseline ($\mathcal{A}_i^\kappa \equiv 1$, black dotted). Whereas linear EIT saturates stably at $\Sigma = 4E_0 = 4.8$ and misses resonant blow-up entirely, the separated rate-coupled Kaniadakis trajectory ($\mathcal{R} = 100$, blue) exhibits a two-stage plateau---fast mechanical saturation followed by slow chemical relaxation---converging to within $<0.2\%$ of the linear EIT limit.}
\label{fig:path1_traj}
\end{figure}

\begin{figure}[t]
\centering
\includegraphics[width=0.72\textwidth]{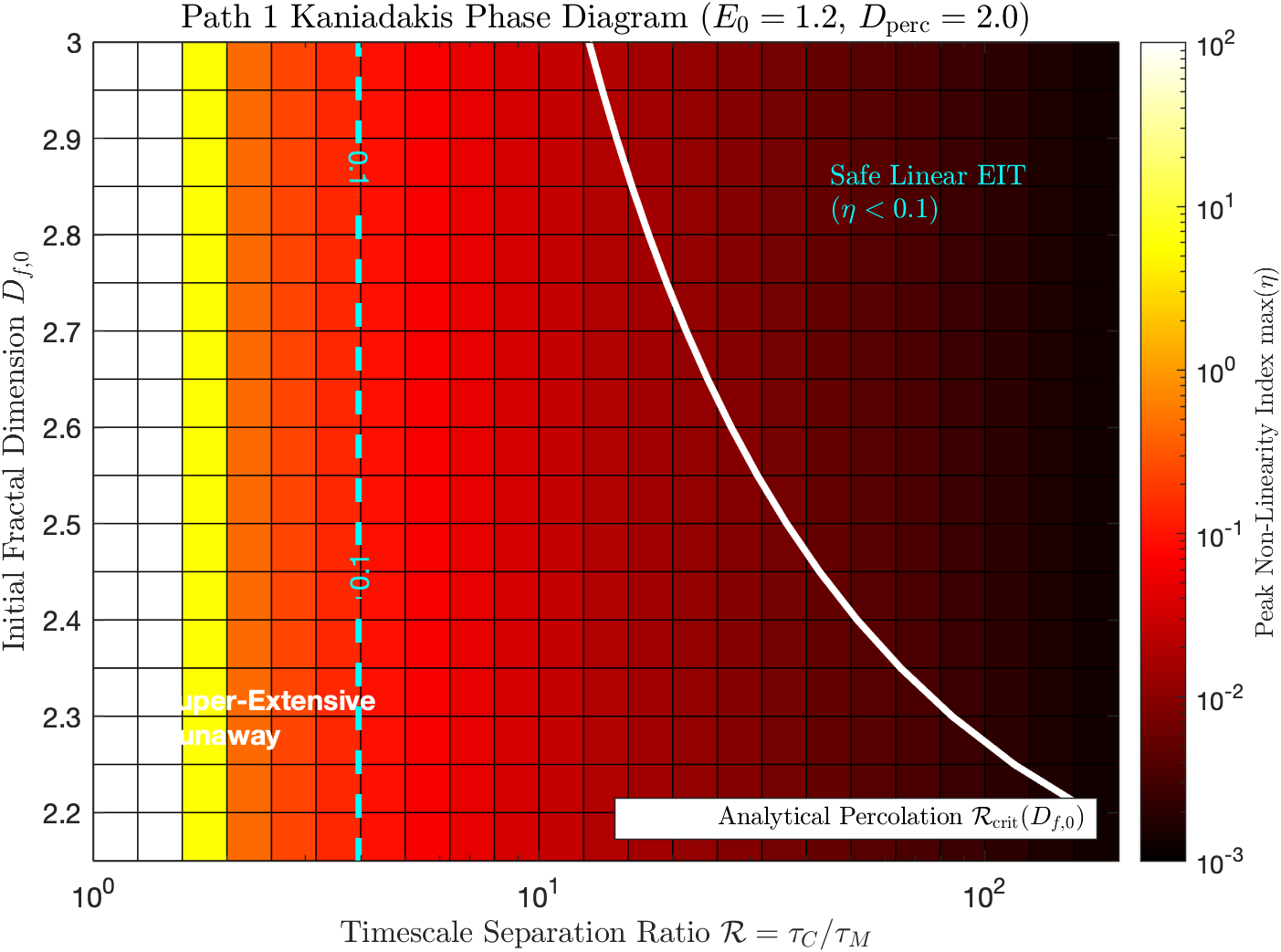}
\caption{\textbf{Path~1 Kaniadakis phase diagram in $(\mathcal{R}, D_{f,0})$ space ($E_0 = 1.2$, $D_{\mathrm{perc}} = 2.0$).}
Color shading maps the peak non-linearity index $\max(\eta)$ attained under active rate coupling ($\Phi_{\mathrm{rate}}$) across two orders of magnitude in the timescale separation ratio $\mathcal{R} = \tau_C / \tau_M$ and initial pore-space fractality $D_{f,0} \in [2.15, 3.0]$ (Eq.~\eqref{eq:path1_reduced_rate}). The vertical cyan dashed contour marks the universal linearization boundary ($\max(\eta) = 0.1$ at $\mathcal{R} \approx 4$), which is independent of $D_{f,0}$ because $\Phi_{\mathrm{rate}}$ and $\Sigma$ depend solely on the external forcing timescales; regimes to its left experience intense thermodynamic non-linearity and super-extensive runaway ($\eta \gg 1$), whereas regimes to its right remain thermodynamically linear ($\eta < 0.1$). The solid white curve plots the exact analytical percolation boundary (Eq.~\eqref{eq:R_crit}), which bends sharply rightward as $D_{f,0}$ decreases---expanding the critical separation required to avoid percolation from $\mathcal{R}_{\mathrm{crit}} = 13.0$ in an intact Euclidean matrix ($D_{f,0} = 3.0$) to $\mathcal{R}_{\mathrm{crit}} = 36.0$ at $D_{f,0} = 2.5$ and exceeding $\mathcal{R}_{\mathrm{crit}} > 150$ for heavily pre-fractured rock ($D_{f,0} \lesssim 2.2$). Together, the two boundaries partition the parameter space into three operational regimes: (i) \textit{Super-Extensive Runaway} (left of $\eta = 0.1$), (ii) a \textit{Transitional Coupled} zone (between $\eta = 0.1$ and $\mathcal{R}_{\mathrm{crit}}$) where dissipation stays near-linear yet pre-existing fractures still permit percolation failure, and (iii) \textit{Safe Linear EIT} (right of $\mathcal{R}_{\mathrm{crit}}$), where classical additive poromechanics holds unconditionally.}
\label{fig:path1_phase}
\end{figure}

\paragraph{Analytical Stability Boundaries.}
At resonance ($\R = 1$), both closures collapse to single-variable blow-up equations analyzed in Appendix~\ref{app:blowup}: finite-time super-extensive runaway (a self-reinforcing blow-up of irreversible dissipation driven by non-additive coupling across all four Minkowski modes) occurs whenever $E_0$ exceeds a sharp critical energy threshold:
\begin{equation}
E_{0,\mathrm{crit}}^{\mathrm{rate}} \approx 1.0628 \qquad (\Phi_{\mathrm{rate}}), \qquad
E_{0,\mathrm{crit}}^{\mathrm{cum}} = \int_0^\infty \frac{dx}{2\cosh(4x^2) - \dfrac{\sinh(4x^2)}{4x^2}} \approx 0.5326 \qquad (\Phi_{\mathrm{cum}}).
\label{eq:p1_E0_crit}
\end{equation}
Physically, cumulative memory requires only half as much input energy as rate coupling to ignite runaway because it retains early damage rather than letting it relax. We therefore select $E_0 = 1.2$ as a canonical high-intensity loading pulse sitting cleanly above both resonant blow-up thresholds. For general $\R \ge 1$ under active rate coupling, $\Phi_{\mathrm{rate}}(\tilde{t})$ attains its global maximum $\Phi_{\max} = E_0 / \sqrt{\R}$ at $\tilde{t} = 0$. Equating $\Phi_{\max}$ to the percolation headroom $\Phi_{\mathrm{crit}} = 1 - \Dperc/\Dfo$ yields the exact analytical percolation boundary:
\begin{equation}
\R_{\mathrm{crit}}(\Dfo) = \left(\frac{E_0}{1 - \Dperc/\Dfo}\right)^2.
\label{eq:R_crit}
\end{equation}

\paragraph{Numerical Verification and Phase Diagram.}
Figure~\ref{fig:path1_traj} demonstrates how timescale separation and baseline fractality control the equal-energy response ($E_0 = 1.2$, $\Dperc = 2.0$). In Fig.~\ref{fig:path1_traj}A, overlapping mechanical and chemical timescales ($\R = 1$, red) drive the non-linearity index $\eta$ rapidly past the $10\%$ linearization limit ($\eta = 0.1$) into finite-time runaway at $\tilde{t}_{\mathrm{run}} \approx 0.49$. Simply separating the timescales by two orders of magnitude ($\R = 100$, blue), without reducing total input energy, suppresses $\Phi_{\mathrm{rate}}$ and keeps $\eta \ll 0.1$ throughout, objectively restoring classical linear EIT. Under permanent path memory ($\Phi_{\mathrm{cum}}$ at $\R = 100$, orange dashed), however, early mechanical damage is stored rather than relaxed, so timescale separation delays rather than prevents runaway until slow chemical modes catch up at $\tilde{t} \sim 10$. Physically, the $\mathcal{R} = 100$ cumulative blow-up reproduces the three-stage signature of brittle creep driven by subcritical crack propagation~\cite{BRANTUT201317,mallet2015brittle}, a prolonged, quasi-steady incubation phase in the near-equilibrium regime ($|z| \ll 0.245$) followed by abrupt tertiary acceleration once accumulated microstructural damage triggers non-extensive amplification, whereas the resonant-rate blow-up corresponds to fast, synchronized THMC instabilities (such as coseismic thermal pressurization or high-rate dynamic rupture) \cite{rice2006heating,rubino2019full}.

Comparing total dissipation $\Sigma(\tilde{t})$ against classical linear EIT ($\Ak \equiv 1$) in Fig.~\ref{fig:path1_traj}C confirms both extremes: linear EIT saturates stably at $\Sigma = 4E_0 = 4.8$ and misses resonant blow-up entirely, whereas the separated rate-coupled trajectory ($\R = 100$, blue) follows a two-stage mechanical--chemical plateau that converges to within $<0.2\%$ of the linear limit. Meanwhile, Fig.~\ref{fig:path1_traj}B isolates the role of initial pore structure at $\R = 15$: lowering $\Dfo$ from an intact Euclidean matrix ($3.0$, green) to a pre-fractured rock ($2.5$, purple) cuts the available damage headroom by $40\%$ ($\Phi_{\mathrm{crit}} = 0.200$ vs.\ $0.333$) and reduces the time to planar percolation ($\Dperc = 2.0$) nearly in half.

Mapping these dynamics across $(\R, \Dfo)$ space in Fig.~\ref{fig:path1_phase} partitions the operational response into three distinct regimes. The vertical cyan contour ($\max(\eta) = 0.1$ at $\R \approx 4$) marks the universal thermodynamic linearization boundary, which is independent of $\Dfo$ because $\Phi_{\mathrm{rate}}$ and $\Sigma$ depend solely on the external forcing timescales. By contrast, the solid white analytical percolation boundary $\R_{\mathrm{crit}}(\Dfo)$ from Eq.~\eqref{eq:R_crit} bends sharply rightward as $\Dfo$ decreases---nearly tripling the critical separation required to avoid failure from $\R_{\mathrm{crit}} = 13.0$ in an intact matrix ($\Dfo = 3.0$) to $36.0$ at $\Dfo = 2.5$, and exceeding $150$ for heavily fractured rock ($\Dfo \lesssim 2.2$). Pre-existing fractality thus acts as a quantitative resonance broadener, opening a \textit{Transitional Coupled} zone (between $\eta = 0.1$ and $\R_{\mathrm{crit}}$) where dissipation remains near-linear yet pre-existing fractures still permit percolation failure.

\subsection{Path 2: Damage--Healing Cycle (Sign-Reversal Stability and Timescale Inversion)}

\paragraph{Physical Setup and Symmetry-Reduced Dynamics.}
To test competing destructive and constructive mechanisms---such as fast thermo-mechanical fracturing (timescale $\tau_{\mathrm{dmg}}$) followed by slow hydrothermal mineralization, $\mathrm{CO_2}$-induced carbonate crack sealing in wellbore cement~\cite{xing2022self}, or bidirectional dissolution and sheltered-pore precipitation during pressure-solution creep~\cite{guevel2020viscous}---we normalize time by $\tau_0 = \tau_{\mathrm{dmg}}$, define $\R \equiv \tau_{\mathrm{heal}} / \tau_{\mathrm{dmg}}$, and prescribe identical competing fluxes across all four morphometers under cumulative coupling ($\Phi = \Phi_{\mathrm{cum}}$):
\begin{equation}
f_i^2(\tilde{t}) = E_0 e^{-\tilde{t}} - \beta \frac{E_0}{\R} e^{-\tilde{t}/\R}, \qquad \int_0^\infty f_i^2(\tilde{t})\,d\tilde{t} = (1 - \beta)E_0,
\label{eq:p2_forcing}
\end{equation}
where $\beta > 0$ is the dimensionless healing-to-damage energy ratio ($\beta < 1$: partial healing; $\beta = 1$: balanced; $\beta > 1$: over-healing). Consistent with the open-system entropy balance of Section~2.4, the negative healing flux ($\dot{x}_i < 0$) reduces the configurational disorder of the solid skeleton ($\dot{S}_\kappa < 0$) at the expense of chemical free-energy consumption and entropy export to the supersaturated pore fluid, preserving non-negative total entropy production while $\Ak \ge 1$ maintains strictly positive kinetic mobility.

Because all four modes share identical net forcing $g(\tilde{t}) \equiv f_i^2(\tilde{t}) =  E_0 e^{-\tilde{t}} - (\beta E_0/\R)e^{-\tilde{t}/\R}$ (damage drive minus constructive healing drive) and initial conditions $x_i(0) = 0$, four-way symmetry enforces $x_0 = x_1 = x_2 = x_3 \equiv x(\tilde{t})$, giving $\Sigma = 4x$, $\Phi_{\mathrm{cum}} = |x|$, and $z = \Phi_{\mathrm{cum}}\Sigma = 4\operatorname{sgn}(x)x^2$. The 4-ODE system thus reduces exactly to a separable scalar IVP for both potentials:
\begin{align}
\text{Kaniadakis:} \qquad \frac{dx}{d\tilde{t}} &= \left[2\cosh(z) - \frac{\sinh(z)}{z}\right] g(\tilde{t}), \label{eq:p2_kan_main} \\
\text{Tsallis:} \qquad \frac{dx}{d\tilde{t}} &= \left[\frac{(2z - 1)e^{z} + 1}{z}\right] g(\tilde{t}). \label{eq:p2_tsa_main}
\end{align}

\begin{figure}[t]
\centering
\includegraphics[width=\textwidth]{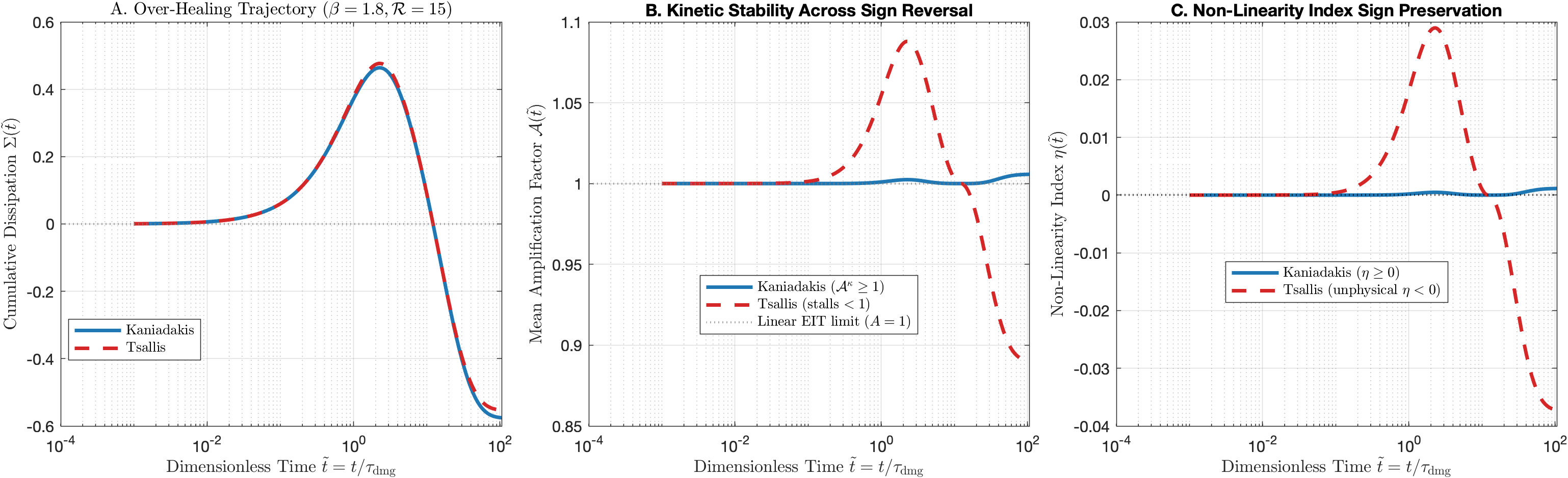}
\caption{\textbf{Path~2 (Damage--Healing Cycle) sign-reversal stability under over-healing ($\beta = 1.8$, $\mathcal{R} = 15$, $E_0 = 0.18$, $D_{f,0} = 2.5$) (Eqs.~\eqref{eq:p2_kan_main}--\eqref{eq:p2_tsa_main}).}
(\textbf{A}) Evolution of total normalized cumulative dissipation $\Sigma(\tilde{t})$ versus dimensionless time $\tilde{t} = t/\tau_{\mathrm{dmg}}$. Following an initial mechanical damage pulse ($\Sigma > 0$), slow mineral precipitation reverses the net flux and drives $\Sigma$ across zero into the constructive over-healing regime ($\Sigma < 0$).
(\textbf{B}) Mean thermodynamic amplification factor $\mathcal{A}(\tilde{t})$ across the zero crossing. Because the asymmetric Tsallis exponential $e^{\Phi\Sigma}$ decays below unity for $\Sigma < 0$, its amplification drops to $\mathcal{A}^q < 1$ (red dashed), artificially stalling healing kinetics; by contrast, the even--odd symmetry of the Kaniadakis potential guarantees $\mathcal{A}^\kappa \ge 1$ unconditionally (blue solid).
(\textbf{C}) Non-linearity index $\eta(\tilde{t})$. Whereas Tsallis entropy produces an unphysical negative non-linearity ($\eta_q < 0$) during constructive sealing, the Kaniadakis index $\eta = \sinh(z)/z - 1$ remains strictly non-negative ($\eta \ge 0$) across the entire sign reversal, demonstrating that Kaniadakis symmetry is thermodynamically mandatory for coupled damage--healing cycles.}
\label{fig:path2_stab}
\end{figure}

\begin{figure}[t]
\centering
\includegraphics[width=0.95\textwidth]{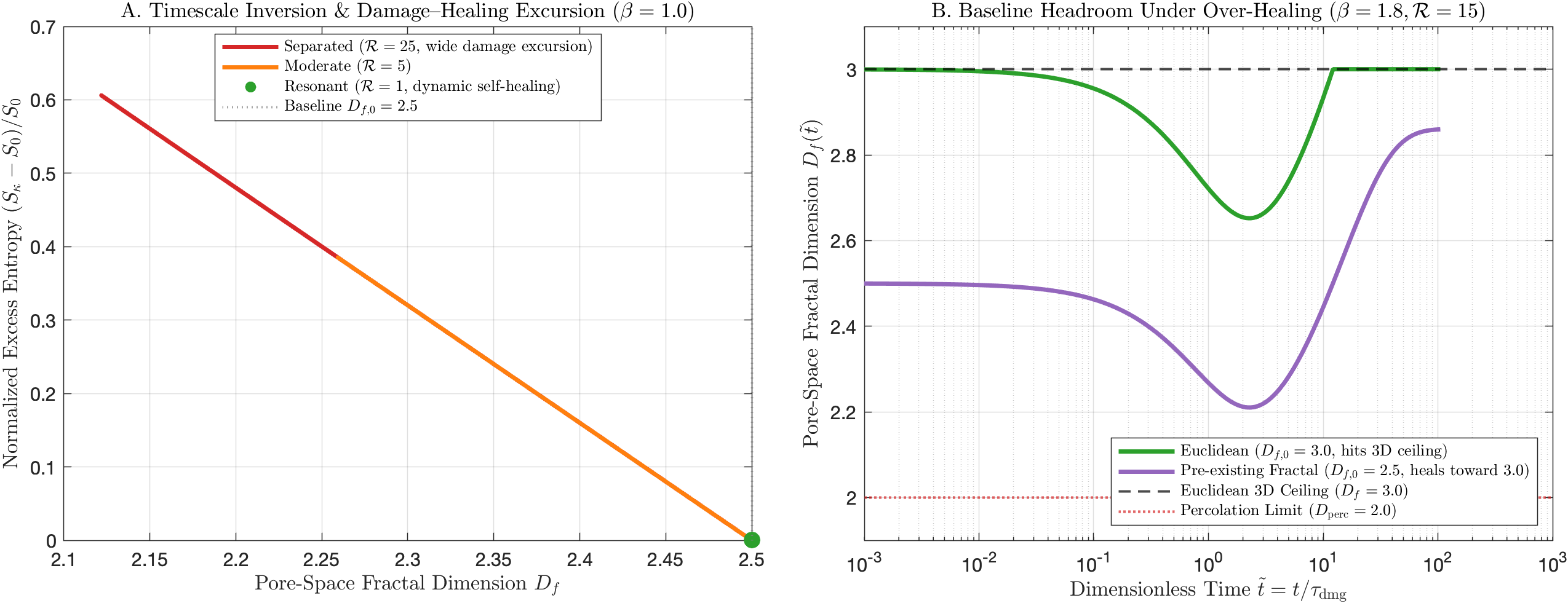}
\caption{\textbf{Path~2 timescale inversion and baseline fractal headroom ($E_0 = 0.18$, $D_{\mathrm{perc}} = 2.0$) (Eq.~\eqref{eq:p2_kan_main}).}
(\textbf{A}) Damage--healing trajectories in $(D_f, (S_\kappa - S_0)/S_0)$ space for balanced loading ($\beta = 1.0$, $D_{f,0} = 2.5$). Inverting the timescale hierarchy of Path~1, resonant timescales ($\mathcal{R} = 1$, green dot) produce dynamic self-healing that keeps the medium near equilibrium ($\Sigma \approx 0$, linear EIT), whereas separating timescales ($\mathcal{R} = 5$ orange; $\mathcal{R} = 25$ red) allows fast mechanical damage to outpace slow chemical sealing and drive progressively wider transient damage excursions (dips) toward $D_{\mathrm{perc}} = 2.0$.
(\textbf{B}) Pore-space fractal dimension $D_f(\tilde{t})$ under over-healing ($\beta = 1.8$, $\mathcal{R} = 15$). While the intact Euclidean matrix ($D_{f,0} = 3.0$, green) recovers to its initial 3D geometric dimension ($D_f \le 3.0$, black dashed), a pre-existing fractal rock ($D_{f,0} = 2.5$, purple) uses its additional upward healing headroom to exceed its initial fractal dimension by sealing natural fractures progressively toward $D_f \to 3.0$.}
\label{fig:path2_excursions}
\end{figure}

\begin{figure}[t]
\centering
\includegraphics[width=0.72\textwidth]{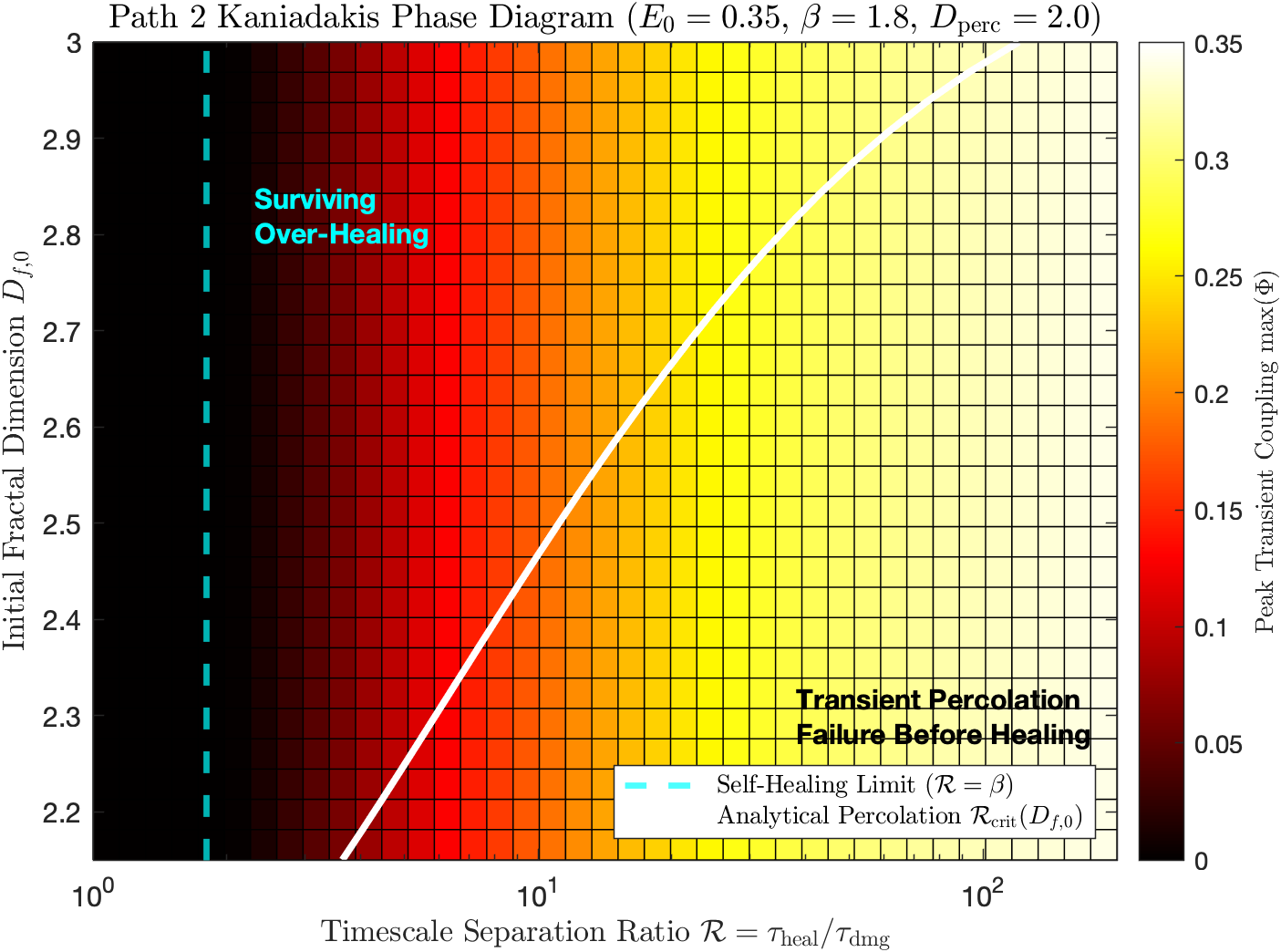}
\caption{\textbf{Path~2 Kaniadakis phase diagram in $(\mathcal{R}, D_{f,0})$ space ($E_0 = 0.35$, $\beta = 1.8$, $D_{\mathrm{perc}} = 2.0$).}
Color shading maps the peak transient topological coupling $\max(\Phi)$ attained prior to healing across two orders of magnitude in the timescale separation ratio $\mathcal{R} = \tau_{\mathrm{heal}}/\tau_{\mathrm{dmg}}$ and initial pore-space fractality $D_{f,0} \in [2.15, 3.0]$. Directly inverting the geometry of Path~1 (Fig.~\ref{fig:path1_phase}), the solid white analytical percolation boundary $I_{\max}(E_0, \beta, \mathcal{R}) = F(\Phi_{\mathrm{crit}})$ (Eqs.~\eqref{eq:p2_tpeak}--\eqref{eq:p2_F_map}) bends sharply leftward as $D_{f,0}$ decreases---compressing the maximum tolerable timescale mismatch from $\mathcal{R}_{\mathrm{crit}} = 120.5$ in an intact Euclidean matrix ($D_{f,0} = 3.0$) down to $\mathcal{R}_{\mathrm{crit}} = 11.2$ at $D_{f,0} = 2.5$ and $\mathcal{R}_{\mathrm{crit}} = 4.3$ at $D_{f,0} = 2.2$. The vertical cyan dashed line marks $\mathcal{R} = \beta = 1.8$, to the left of which constructive healing outpaces damage from $\tilde{t} = 0$. Together, the two boundaries partition the space into three regimes: (i) \textit{Instantaneous Self-Healing} ($\mathcal{R} \le \beta$), (ii) \textit{Surviving Over-Healing} ($\beta < \mathcal{R} < \mathcal{R}_{\mathrm{crit}}$), where the rock absorbs a transient damage excursion before sealing upward toward $D_f \to 3.0$, and (iii) \textit{Transient Percolation Failure} ($\mathcal{R} \ge \mathcal{R}_{\mathrm{crit}}$), where fast mechanical damage fractures the medium to $D_{\mathrm{perc}} = 2.0$ before slow mineralization can intervene.}
\label{fig:path2_phase}
\end{figure}

\paragraph{Exact Analytical Percolation and Blow-Up Boundaries.}
Separating variables in Eq.~\eqref{eq:p2_kan_main} and integrating from $x(0) = 0$ yields the exact implicit solution $F\bigl(x(\tilde{t})\bigr) = I(\tilde{t})$, where
\begin{equation}
F(x) \equiv \int_0^{x} \frac{du}{2\cosh(4u^2) - \dfrac{\sinh(4u^2)}{4u^2}}, \qquad
I(\tilde{t}) \equiv \int_0^{\tilde{t}} g(s)\,ds = E_0\bigl(1 - e^{-\tilde{t}}\bigr) - \beta E_0\bigl(1 - e^{-\tilde{t}/\R}\bigr).
\label{eq:p2_F_map}
\end{equation}
Because $F'(x) > 0$ everywhere, $x(\tilde{t}) = F^{-1}\!\bigl(I(\tilde{t})\bigr)$ tracks $I(\tilde{t})$ monotonically. For $\R \le \beta$, $g(0) \le 0$ and constructive healing outpaces damage from $\tilde{t} = 0$ (\textit{instantaneous self-healing}). For $\R > \max(1,\beta)$, damage peaks at the turnaround time $\tilde{t}_{\mathrm{peak}}$ where $g(\tilde{t}_{\mathrm{peak}}) = 0$:
\begin{equation}
\tilde{t}_{\mathrm{peak}} = \frac{\R}{\R - 1}\ln\!\left(\frac{\R}{\beta}\right), \qquad I_{\max}(E_0, \beta, \R) \equiv I(\tilde{t}_{\mathrm{peak}}),
\label{eq:p2_tpeak}
\end{equation}
so the peak damage state $x_{\max} = x(\tilde{t}_{\mathrm{peak}})$ satisfies $F(x_{\max}) = I_{\max}(E_0, \beta, \R)$. For $\beta > 1$ (over-healing), $I(\infty) = (1 - \beta)E_0 < 0$ guarantees a finite zero-crossing time $\tilde{t}_0 > \tilde{t}_{\mathrm{peak}}$ where $\Sigma$ reverses sign. Physically, $I_{\max}$ is the maximum net damage impulse delivered before healing overtakes it, while $F(\Phi_{\mathrm{crit}})$ is the rock's maximum structural capacity before percolation. Because $I_{\max}(E_0, \beta, \R)$ increases monotonically with $\R$ toward the upper bound $\lim_{\R \to \infty} I_{\max} = E_0$, transient percolation (and finite-time blow-up) can occur if and only if $E_0 > F(\Phi_{\mathrm{crit}})$ (respectively, $E_0 > F(\infty) \approx 0.5326$); for smaller damage pulses, the medium survives unconditionally for all $\R$. Equation~\eqref{eq:p2_F_map} therefore establishes two exact stability boundaries without ODE integration:
\begin{enumerate}
    \item \textit{Transient Percolation Failure Before Healing:} The rock fractures to $D_{\mathrm{perc}}$ before healing can intervene whenever $I_{\max}(E_0, \beta, \R) \ge F(\Phi_{\mathrm{crit}})$, where $F(1/3) \approx 0.3232$ ($\Dfo = 3.0$) and $F(0.200) \approx 0.1992$ ($\Dfo = 2.5$).
    \item \textit{Unified Finite-Time Blow-Up:} Taking $x_{\max} \to \infty$ recovers the exact cumulative blow-up constant of Path~1, $I_{\max}(E_0, \beta, \R) = F(\infty) = E_{0,\mathrm{crit}}^{\mathrm{cum}} \approx 0.5326$.
\end{enumerate}

\paragraph{Numerical Verification and Phase Diagram.}
Figure~\ref{fig:path2_stab} stress-tests sign-reversal stability in a pre-fractured rock ($\Dfo = 2.5$, $\Phi_{\mathrm{crit}} = 0.20$) under an over-healing cycle ($E_0 = 0.18$, $\R = 15$, $\beta = 1.8$, for which $I_{\max} = 0.1159 < F(0.200)$ guarantees survival prior to reversal). As shown in Fig.~\ref{fig:path2_stab}A, slow mineral precipitation reverses the initial damage pulse and drives $\Sigma$ cleanly across zero into the over-healing regime ($\Sigma < 0$). Across this zero crossing, Fig.~\ref{fig:path2_stab}B--C exposes the structural flaw of the asymmetric Tsallis potential: its amplification factor drops below unity ($\mathcal{A}^q < 1$, red dashed), artificially stalling healing kinetics, while its non-linearity index turns unphysically negative ($\eta_q < 0$). By contrast, the symmetric Kaniadakis potential maintains $\mathcal{A}^\kappa \ge 1$ and $\eta \ge 0$ unconditionally (blue solid), proving that odd--even Kaniadakis symmetry is thermodynamically mandatory for coupled damage--healing cycles.

Figure~\ref{fig:path2_excursions} illustrates two further consequences of competing fluxes: timescale inversion and upward healing headroom. In Fig.~\ref{fig:path2_excursions}A (balanced loading, $\beta = 1.0$), Path~2 directly inverts the timescale hierarchy of Path~1: overlapping damage and healing timescales ($\R = 1$, green dot) produce mutual cancellation (\textit{dynamic self-healing}) that pins the medium near equilibrium ($\Sigma \approx 0$, linear EIT), whereas separating timescales ($\R = 5$ orange; $\R = 25$ red) allows fast mechanical damage to outpace slow chemical sealing~\cite{xing2022self}, driving progressively wider transient damage excursions toward $\Dperc = 2.0$. (Because all four morphometers share symmetric forcing here, $S_\kappa$ traces a single-valued curve in $\Df$; in heterogeneous rocks, differential healing rates across $M_0$--$M_3$ break this symmetry and open irreversible hysteresis loops~\cite{lesueur2020permeability}.) Under over-healing ($\beta = 1.8$, Fig.~\ref{fig:path2_excursions}B), an intact Euclidean matrix ($\Dfo = 3.0$, green) clamps at the hard 3D geometric ceiling ($\Df \le 3.0$), whereas a pre-fractured rock ($\Dfo = 2.5$, purple) exploits its upward healing headroom to seal natural fractures progressively toward $\Df \to 3.0$~\cite{lesueur2022influence}.

Plotting the exact survival boundary $I_{\max}(E_0, \beta, \R_{\mathrm{crit}}) = F(\Phi_{\mathrm{crit}})$ in $(\R, \Dfo)$ space (Fig.~\ref{fig:path2_phase}) visually confirms this complete inversion of Path~1 (Fig.~\ref{fig:path1_phase}). Here, the safe regimes occupy the left side of the diagram---comprising \textit{Instantaneous Self-Healing} ($\R \le \beta = 1.8$, cyan dashed) and \textit{Surviving Over-Healing} ($\beta < \R < \R_{\mathrm{crit}}$)---while the analytical percolation boundary (solid white) bends sharply leftward as $\Dfo$ decreases. Consequently, pre-existing fractality severely restricts the allowable timescale mismatch, compressing $\R_{\mathrm{crit}}$ from $120.5$ in an intact matrix ($\Dfo = 3.0$) down to $11.2$ at $\Dfo = 2.5$ and just $4.3$ at $\Dfo = 2.2$.

\subsection{Path 3: Rapid Shear with Frictional Heating and Dehydration (Threshold-Gated Bifurcation)}

\paragraph{Physical Setup and Symmetry-Reduced 3-ODE Dynamics.}
In rapid fault shear and deep-seated landslides under high normal stress, mechanical compaction ($M_0$) and grain comminution ($M_2$) are continuously driven by a constant dimensionless shear forcing $f_{\mathrm{shear}}^2 > 0$, whereas mineral dehydration ($M_1$) and fluid-pressurization micro-fracturing ($M_3$) remain dormant until frictional heating raises temperature $T$ from its ambient baseline $T_0$ past the endothermic dehydration threshold $T_{\mathrm{crit}}$~\cite{veveakis2007thermo,VEVEAKIS20101175,paesold2016conditions,poulet2017multiphysics}. Defining dimensionless temperature $\theta \equiv (T - T_0)/(T_{\mathrm{crit}} - T_0)$, normalizing time by the frictional heating timescale $\tau_0 = \tau_{\mathrm{th}}$, and setting $\R \equiv \tau_{\mathrm{dehyd}} / \tau_{\mathrm{th}}$, pairwise symmetry between the mechanical modes ($x_0 = x_2 \equiv x_M$) and thermally gated chemical--hydraulic modes ($x_1 = x_3 \equiv x_C$) reduces the full 5-state Kaniadakis--thermal system (Appendix~\ref{app:ivp}) to a closed 3-ODE IVP for $[x_M, x_C, \theta]^{\top}$ under cumulative coupling ($\Phi_{\mathrm{cum}} = \sqrt{x_M x_C}$, $\Sigma = 2(x_M + x_C)$):
\begin{align}
\frac{dx_M}{d\tilde{t}} &= \mathcal{A}_M^\kappa(x_M, x_C)\, f_{\mathrm{shear}}^2, \label{eq:path3_red_M} \\
\frac{dx_C}{d\tilde{t}} &= \mathcal{A}_C^\kappa(x_M, x_C)\, E_{\mathrm{chem}}\, g_{\mathrm{th}}(\theta; \R), \label{eq:path3_red_C} \\
\frac{d\theta}{d\tilde{t}} &= 2\gamma_{\mathrm{th}}\frac{dx_M}{d\tilde{t}} - 2\lambda_{\mathrm{end}}\frac{dx_C}{d\tilde{t}} - \kappa_{\mathrm{diff}}\,\theta, \label{eq:path3_red_th}
\end{align}
where the energy balance~\eqref{eq:path3_red_th} tracks frictional heating ($\gamma_{\mathrm{th}} > 0$) minus endothermic dehydration cooling ($\lambda_{\mathrm{end}} > 0$) and thermal diffusion ($\kappa_{\mathrm{diff}} > 0$), and $E_{\mathrm{chem}} > 0$ is the dehydration energy scale. The thermally gated Arrhenius dehydration rate is $g_{\mathrm{th}}(\theta;\R) = \R^{-1}\exp[\mathrm{Ar}(1 - \theta^{-1})]\,\mathcal{H}(\theta - 1)$, where $\mathrm{Ar} > 0$ is the Arrhenius number and $\mathcal{H}(\theta - 1)$ is a smoothly regularized Heaviside switch (Appendix~\ref{app:ivp}) that holds $g_{\mathrm{th}} = 0$ while $\theta < 1$ ($T < T_{\mathrm{crit}}$) and activates dehydration once $\theta \ge 1$ ($T \ge T_{\mathrm{crit}}$).

\begin{figure}[t]
\centering
\includegraphics[width=\textwidth]{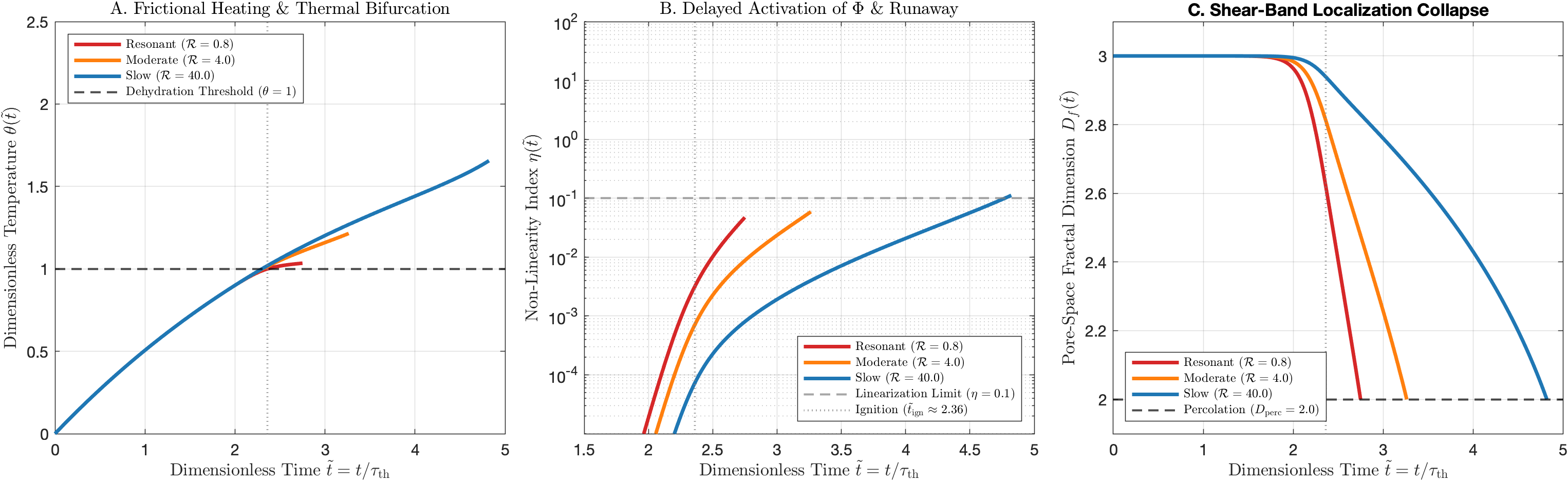}
\caption{\textbf{Path~3 (Rapid Shear with Frictional Heating and Dehydration) two-stage bifurcation ($D_{f,0} = 3.0$, $Gr_{\mathrm{eff}} = 2.29$, $D_{\mathrm{perc}} = 2.0$) (Eqs.~\eqref{eq:path3_red_M}--\eqref{eq:path3_red_th}).}
(\textbf{A}) Dimensionless shear-zone temperature $\theta(\tilde{t})$ versus dimensionless thermal time $\tilde{t} = t/\tau_{\mathrm{th}}$. Prior to crossing the dehydration threshold ($\theta = 1$, horizontal dashed line) at $\tilde{t}_{\mathrm{ign}} \approx 2.36$, all trajectories overlap identically along the linear EIT heating curve. Post-ignition, slow dehydration ($\mathcal{R} = 40.0$, blue) allows continued thermal rise, whereas fast dehydration ($\mathcal{R} = 0.8$, red) sits near the endothermic capping threshold ($\mathcal{R}_{\mathrm{endo}} \approx 0.76$), flattening the temperature curve near $\theta \approx 1$.
(\textbf{B}) Delayed activation of the non-linearity index $\eta(\tilde{t})$. Because $x_C = 0$ enforces $\Phi \equiv 0$ throughout Stage~1, the shear zone appears strictly linear ($\eta \equiv 0$) until ignition abruptly switches on topological coupling and drives rapid non-extensive growth.
(\textbf{C}) Pore-space fractal dimension $D_f(\tilde{t})$. Smaller $\mathcal{R}$ accelerates post-ignition dehydration and fluid pressurization, collapsing $D_f$ from the intact baseline ($3.0$) to shear-band percolation ($D_{\mathrm{perc}} = 2.0$, horizontal dashed line) in progressively shorter warning windows.}
\label{fig:path3_bif}
\end{figure}

\begin{figure}[t]
\centering
\includegraphics[width=0.95\textwidth]{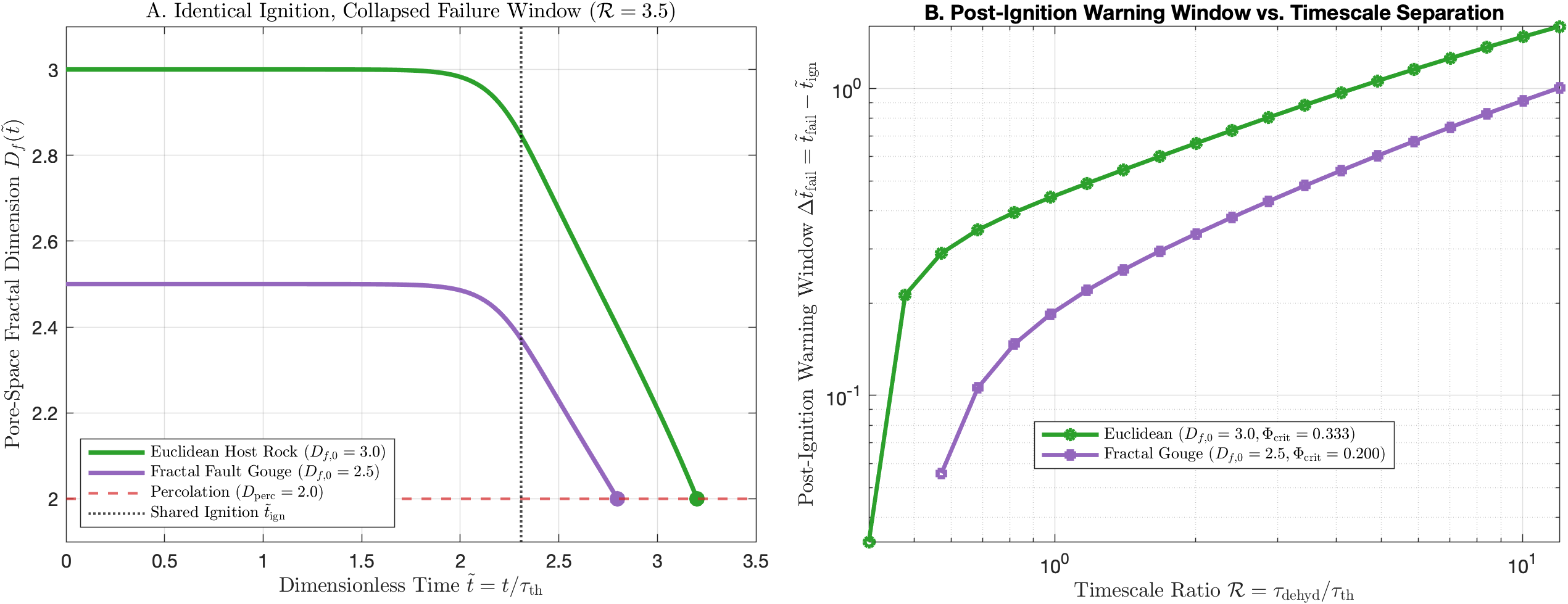}
\caption{\textbf{Path~3 post-ignition warning window for intact Euclidean host rock ($D_{f,0} = 3.0$) versus mature fractal fault gouge ($D_{f,0} = 2.5$).}
(\textbf{A}) Evolution of $D_f(\tilde{t})$ at moderate timescale separation ($\mathcal{R} = 3.5$). Because $\Phi \equiv 0$ throughout Stage~1 regardless of $D_{f,0}$, both intact host rock (green) and pre-fractured fault gouge (purple) are thermodynamically indistinguishable prior to dehydration and reach thermal ignition at the exact same time $\tilde{t}_{\mathrm{ign}}$ (vertical dotted line); post-ignition, however, the fractal gouge's $40\%$ smaller headroom ($\Phi_{\mathrm{crit}} = 0.200$ vs.\ $0.333$) triggers percolation collapse significantly earlier.
(\textbf{B}) Post-ignition warning window $\Delta\tilde{t}_{\mathrm{fail}} = \tilde{t}_{\mathrm{fail}} - \tilde{t}_{\mathrm{ign}}$ as a function of $\mathcal{R} = \tau_{\mathrm{dehyd}}/\tau_{\mathrm{th}}$. In agreement with the analytical quadratic-headroom scaling $\Delta\tilde{t}_{\mathrm{fail}} \propto \mathcal{R}(1 - D_{\mathrm{perc}}/D_{f,0})^2$ (Eq.~\eqref{eq:p3_dtfail_scaling}), pre-existing fractality systematically compresses $\Delta\tilde{t}_{\mathrm{fail}}$ across all values of $\mathcal{R}$, converting gradual precursory weakening into abrupt slip instability.}
\label{fig:path3_win}
\end{figure}

\begin{figure}[t]
\centering
\includegraphics[width=0.72\textwidth]{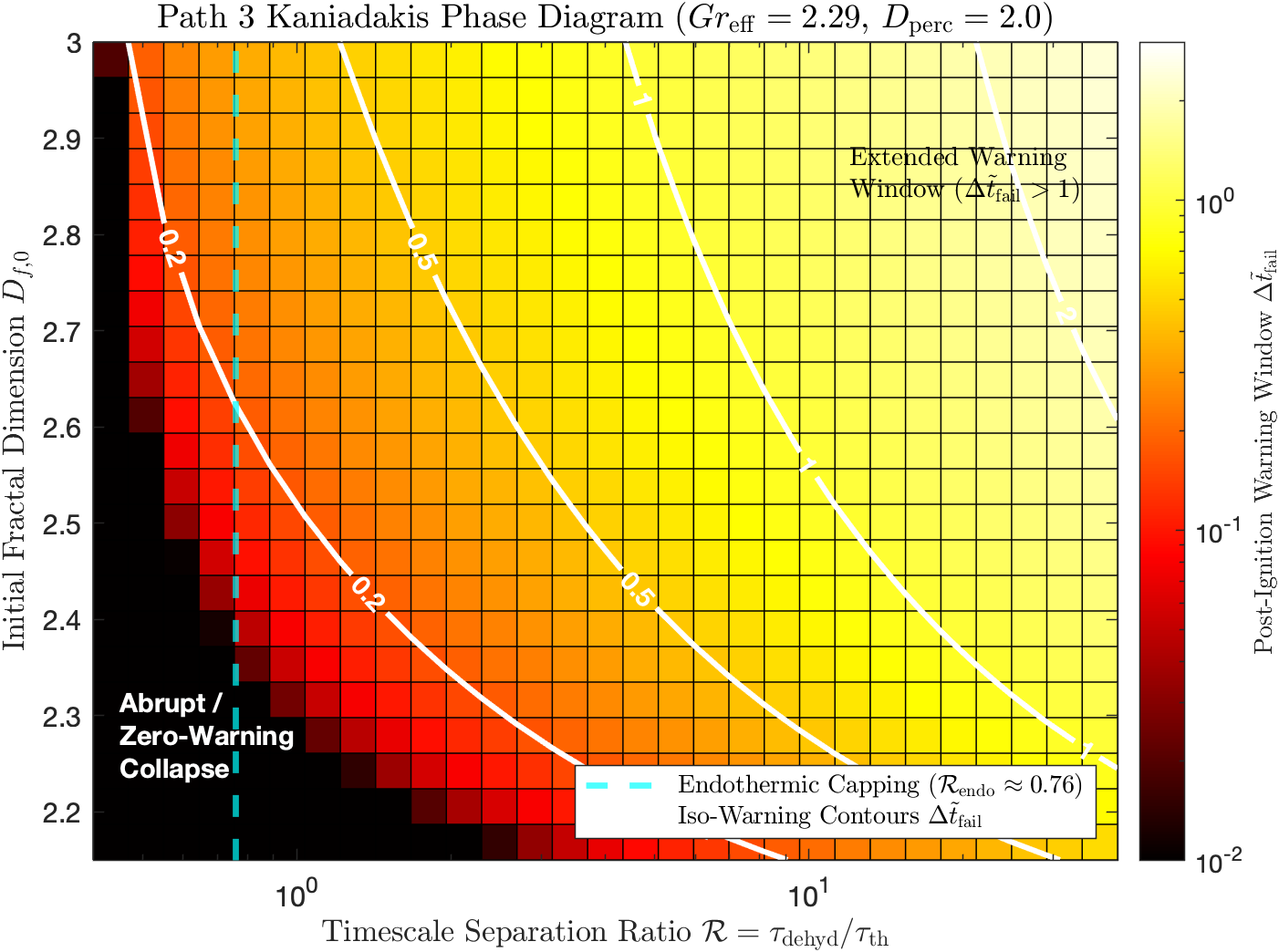}
\caption{\textbf{Path~3 Kaniadakis phase diagram in $(\mathcal{R}, D_{f,0})$ space ($Gr_{\mathrm{eff}} = 2.29$, $D_{\mathrm{perc}} = 2.0$).}
Color shading maps the post-ignition warning window $\Delta\tilde{t}_{\mathrm{fail}} = \tilde{t}_{\mathrm{fail}} - \tilde{t}_{\mathrm{ign}}$ on a logarithmic scale across two orders of magnitude in the dehydration-to-heating timescale ratio $\mathcal{R} = \tau_{\mathrm{dehyd}}/\tau_{\mathrm{th}} \in [0.4, 40]$ and initial pore-space fractality $D_{f,0} \in [2.15, 3.0]$ (Eqs.~\eqref{eq:path3_red_M}--\eqref{eq:path3_red_th}). The vertical cyan dashed line marks the analytical endothermic capping threshold $\mathcal{R}_{\mathrm{endo}} \approx 0.76$ (Eq.~\eqref{eq:p3_R_endo}), to the left of which rapid dehydration cools the shear band near $\theta \approx 1$ while collapsing heavily pre-fractured gouge with negligible or zero post-ignition warning. Solid white iso-warning contours ($\Delta\tilde{t}_{\mathrm{fail}} = 0.2, 0.5, 1.0, 2.0$) bend sharply rightward as $D_{f,0}$ decreases, reflecting the quadratic headroom scaling $\Delta\tilde{t}_{\mathrm{fail}} \propto \mathcal{R}(1 - D_{\mathrm{perc}}/D_{f,0})^2$ (Eq.~\eqref{eq:p3_dtfail_scaling}), showing that mature fractal fault gouge requires an order-of-magnitude slower dehydration rate (larger $\mathcal{R}$) than intact host rock to preserve an equivalent precursory warning window.}
\label{fig:path3_phase}
\end{figure}

\paragraph{Analytical Ignition Criterion, Endothermic Capping, and Warning-Window Scaling.}
Throughout Stage~1 ($\theta < 1$), $x_C \equiv 0$ enforces $\Phi_{\mathrm{cum}} \equiv 0$ and $\mathcal{A}_M^\kappa \equiv 1$, yielding linear mechanical dissipation $x_M(\tilde{t}) = f_{\mathrm{shear}}^2 \tilde{t}$ and an exact closed-form thermal trajectory:
\begin{equation}
\theta(\tilde{t}) = Gr_{\mathrm{eff}}\!\left(1 - e^{-\kappa_{\mathrm{diff}}\tilde{t}}\right), \qquad
Gr_{\mathrm{eff}} \equiv \frac{2\gamma_{\mathrm{th}} f_{\mathrm{shear}}^2}{\kappa_{\mathrm{diff}}},
\label{eq:p3_Gr_eff}
\end{equation}
where $Gr_{\mathrm{eff}}$ is the effective Gruntfest number measuring frictional heat generation against diffusive loss. Dehydration ignites ($\theta = 1$) \textit{if and only if} $Gr_{\mathrm{eff}} > 1$ (for $Gr_{\mathrm{eff}} \le 1$, the fault remains permanently in stable linear EIT creep). For $Gr_{\mathrm{eff}} > 1$, setting $\theta(\tilde{t}_{\mathrm{ign}}) = 1$ gives the exact ignition time and accumulated pre-ignition mechanical memory:
\begin{equation}
\tilde{t}_{\mathrm{ign}} = -\frac{1}{\kappa_{\mathrm{diff}}}\ln\!\left(1 - \frac{1}{Gr_{\mathrm{eff}}}\right), \qquad
x_M(\tilde{t}_{\mathrm{ign}}) = f_{\mathrm{shear}}^2 \tilde{t}_{\mathrm{ign}}.
\label{eq:p3_tign}
\end{equation}
For our baseline parameters ($f_{\mathrm{shear}}^2 = 0.22$, $\gamma_{\mathrm{th}} = 1.3$, $\kappa_{\mathrm{diff}} = 0.25$), $Gr_{\mathrm{eff}} = 2.288 > 1$, giving $\tilde{t}_{\mathrm{ign}} = 2.298$ (shifted slightly to $\approx 2.36$ by the smooth switch $k_{\mathrm{switch}} = 40$) and $x_M(\tilde{t}_{\mathrm{ign}}) = 0.506$.

Immediately upon crossing $\theta = 1^+$ (where $g_{\mathrm{th}} = \R^{-1}$ and $\mathcal{A}_{M,C}^\kappa \approx 1$), setting $\frac{d\theta}{d\tilde{t}}\big|_{\theta = 1^+} = 0$ in Eq.~\eqref{eq:path3_red_th} identifies the critical endothermic capping threshold:
\begin{equation}
\R_{\mathrm{endo}} = \frac{2\lambda_{\mathrm{end}} E_{\mathrm{chem}}}{2\gamma_{\mathrm{th}} f_{\mathrm{shear}}^2 - \kappa_{\mathrm{diff}}} \approx 0.761.
\label{eq:p3_R_endo}
\end{equation}
Below $\R_{\mathrm{endo}}$, dehydration absorbs latent heat fast enough to pin the shear-band temperature near $\theta \approx 1$, even as fluid pressurization continues to collapse the pore network. Finally, evaluating the percolation threshold $\Phi_{\mathrm{cum}} = \Phi_{\mathrm{crit}}$ at the leading-order post-ignition dehydration rate (Appendix~\ref{app:p3_scaling}) yields the quadratic-headroom scaling for the post-ignition warning window $\Delta\tilde{t}_{\mathrm{fail}} \equiv \tilde{t}_{\mathrm{fail}} - \tilde{t}_{\mathrm{ign}}$:
\begin{equation}
\Delta\tilde{t}_{\mathrm{fail}} \sim \frac{\R}{E_{\mathrm{chem}}\, f_{\mathrm{shear}}^2\, \tilde{t}_{\mathrm{ign}}} \left(1 - \frac{\Dperc}{\Dfo}\right)^2.
\label{eq:p3_dtfail_scaling}
\end{equation}

\paragraph{Numerical Verification and Phase Diagram.}
Figure~\ref{fig:path3_bif} captures the two-stage bifurcation for an intact matrix ($\Dfo = 3.0$, $Gr_{\mathrm{eff}} = 2.29$). Throughout Stage~1 ($\theta < 1$), all trajectories collapse onto the exact linear EIT heating curve (Fig.~\ref{fig:path3_bif}A) with $\Phi \equiv 0$ and $\eta \equiv 0$ (Fig.~\ref{fig:path3_bif}B)---mirroring the prolonged, seemingly benign creeping phase observed in deep-seated landslides and locked faults prior to their critical Gruntfest bifurcation~\cite{paesold2016conditions,segui2020stability}. The instant $\theta$ crosses unity at $\tilde{t}_{\mathrm{ign}} \approx 2.36$, $x_C$ ignites against the pre-existing mechanical reservoir $x_M(\tilde{t}_{\mathrm{ign}})$, abruptly switching on $\Phi$ and $\eta$ (Fig.~\ref{fig:path3_bif}B) and triggering a double positive feedback loop between Kaniadakis amplification ($\Ak$) and Arrhenius dehydration ($g_{\mathrm{th}}$)~\cite{veveakis2007thermo,poulet2017multiphysics}. Post-ignition, Fig.~\ref{fig:path3_bif}A and~\ref{fig:path3_bif}C reveal a key decoupling: while slow dehydration ($\R = 40.0$, blue) allows continued thermal rise and gradual weakening, fast dehydration near the endothermic capping threshold ($\R = 0.8 \approx \R_{\mathrm{endo}}$, red) flattens temperature near $\theta \approx 1$ yet collapses $\Df$ to planar percolation ($\Dperc = 2.0$) almost immediately.

Comparing intact Euclidean host rock ($\Dfo = 3.0$) against mature fractal fault gouge ($\Dfo = 2.5$) in Fig.~\ref{fig:path3_win} highlights the hazard of pre-existing fractality. Because $\Phi \equiv 0$ throughout Stage~1 regardless of $\Dfo$, both materials are thermodynamically indistinguishable during frictional heating and ignite at the exact same time $\tilde{t}_{\mathrm{ign}}$ (Fig.~\ref{fig:path3_win}A). Post-ignition, however, the fractal gouge's $40\%$ smaller headroom ($\Phi_{\mathrm{crit}} = 0.200$ vs.\ $0.333$) compresses the warning window $\Delta\tilde{t}_{\mathrm{fail}}$ by roughly $(0.200/0.333)^2 = 0.36$---a $\sim 64\%$ reduction before non-extensive acceleration compresses it further---an effect confirmed across the full range of $\R$ in Fig.~\ref{fig:path3_win}B. Finally, the $(\R, \Dfo)$ phase diagram in Fig.~\ref{fig:path3_phase} maps $\Delta\tilde{t}_{\mathrm{fail}}$ across both parameters: the solid white iso-warning contours bend sharply rightward as $\Dfo$ decreases (reflecting Eq.~\eqref{eq:p3_dtfail_scaling}), showing that mature fractal fault gouge requires an order-of-magnitude slower dehydration rate (larger $\R$) than intact host rock to preserve an equivalent warning window, while regimes left of $\R_{\mathrm{endo}} \approx 0.76$ (cyan dashed) suffer abrupt, near-zero-warning collapse.

\section{Continuum Constitutive Formulation: Morphometric Plasticity}
\label{sec:constitutive}

While Section~4 isolated the local dissipative kernel in homogeneous REV benchmarks, deploying the parameter-free Kaniadakis switch in full-field continuum mechanics requires embedding it cleanly within Thermodynamics with Internal Variables (TIV) \cite{ROSAKIS2000581}. Below, we establish the reversible thermoelastic potentials and mass-balance coupling via the De Donder--Coleman--Noll procedure (Section~\ref{sec:coleman_noll}), derive the resulting morphometric viscoplastic flow law (Section~\ref{sec:plasticity_implications}), and outline three complementary closure strategies for morphometric evolution in 3D THMC solvers (Section~\ref{sec:morph_closures}).

\subsection{Thermodynamic Potentials, Mass Balance, and Coleman--Noll State Equations}
\label{sec:coleman_noll}

Consider a porous continuum undergoing small-strain thermo-elasto-viscoplastic deformation with additive strain decomposition $\boldsymbol{\dot \varepsilon} = \boldsymbol{\dot \varepsilon}^e + \boldsymbol{\dot \varepsilon}^p$. Let $\rho$ ($\mathrm{kg\,m^{-3}}$) denote the physical bulk mass density of the porous skeleton, $\rho_s$ the intrinsic solid-grain density, and $\mathbf{m} = (m_0, m_1, m_2, m_3)$ the intrinsic Minkowski functional densities $m_i = M_i / V_{\mathrm{REV}}$ (where $m_0 \equiv \phi$ is the porosity). In three-dimensional Euclidean space, bulk mass conservation imposes the exact geometric identity
\begin{equation}
\rho = \rho_s(1 - m_0),
\label{eq:bulk_density}
\end{equation}
(noting that in nanoporous clays or shales with non-negligible adsorbed interfacial films, Hadwiger's theorem naturally extends Eq.~\eqref{eq:bulk_density} to $\rho = \rho_s(1 - m_0) + \sum_{i=1}^{3}\Gamma_i m_i$, where $\Gamma_i$ are interfacial excess mass densities). Substituting Eq.~\eqref{eq:bulk_density} into the reactive continuum mass balance, $\dot{\rho} + \rho\,\nabla\cdot\mathbf{v} = \hat{r}_c$ (where $\nabla\cdot\mathbf{v} = \dot{\varepsilon}_v^e + \dot{\varepsilon}_v^p$ is the volumetric strain rate and $\hat{r}_c$ is the chemical mass exchange rate), yields the exact mass-conserving evolution law for the 0th Minkowski density:
\begin{equation}
\dot{m}_0 = (1 - m_0)\left(\frac{\dot{\rho}_s}{\rho_s} + \dot{\varepsilon}_v^e + \dot{\varepsilon}_v^p\right) - \frac{\hat{r}_c}{\rho_s}.
\label{eq:m0_mass_balance}
\end{equation}
Mass balance thus directly constrains porosity evolution ($m_0$), whereas the higher morphometers ($m_1, m_2, m_3$) capture the arrangement, curvature, and connectivity of that void space---topological degrees of freedom to which bulk density alone is blind.

To separate reversible thermoelasticity from irreversible non-extensive dissipation without conflating state variables and path integrals, we postulate a specific Helmholtz free energy per unit mass that depends strictly on the current thermodynamic state variables:
\begin{equation}
\psi = \psi(\boldsymbol{\varepsilon}^e, T, \mathbf{m}),
\label{eq:helmholtz_psi}
\end{equation}
explicitly excluding the path-integrated cumulative dissipations $x_i = \Delta s_i / S_0$. Combining the first law of thermodynamics with the De Donder--Prigogine entropy decomposition of Section~2.4 ($\dot{s} = \dot{s}_{\mathrm{ext}} + \dot{s}_{\mathrm{irr}}$, with $\dot{s}_{\mathrm{ext}} = -\frac{1}{\rho}\nabla\cdot(\mathbf{q}/T) + r/T$ for heat flux $\mathbf{q}$ and volumetric heat source $r$) yields the local Clausius--Duhem inequality per unit volume:
\begin{equation}
\rho T \dot{s}_{\mathrm{irr}} = \left(\boldsymbol{\sigma} - \rho\frac{\partial \psi}{\partial \boldsymbol{\varepsilon}^e}\right):\dot{\boldsymbol{\varepsilon}}^e - \rho\left(s_{\mathrm{rev}} + \frac{\partial \psi}{\partial T}\right)\dot{T} + \boldsymbol{\sigma}:\dot{\boldsymbol{\varepsilon}}^p - \sum_{i=0}^{3}\rho\frac{\partial \psi}{\partial m_i}\dot{m}_i - \frac{\mathbf{q}}{T}\cdot\nabla T \ge 0.
\label{eq:cd_tiv}
\end{equation}
Applying the standard Coleman--Noll procedure---requiring Eq.~\eqref{eq:cd_tiv} to hold for arbitrary reversible variations $(\dot{\boldsymbol{\varepsilon}}^e, \dot{T})$---isolates the reversible thermoelastic state equations identically:
\begin{equation}
\boldsymbol{\sigma} = \rho\frac{\partial \psi}{\partial \boldsymbol{\varepsilon}^e}, \qquad
s_{\mathrm{rev}} = -\frac{\partial \psi}{\partial T}, \qquad
Y_i \equiv -\rho\frac{\partial \psi}{\partial m_i},
\label{eq:coleman_noll_state}
\end{equation}
where $s_{\mathrm{rev}}$ is the reversible specific entropy and $Y_i$ are the stored-energy morphometric conjugate forces (e.g., interfacial surface tension for $m_1$ and capillary curvature energy for $m_2$). What remains is the strictly dissipative residual inequality:
\begin{equation}
\rho T \dot{s}_{\mathrm{irr}} = \boldsymbol{\sigma}:\dot{\boldsymbol{\varepsilon}}^p + \sum_{i=0}^{3} Y_i \dot{m}_i - \frac{\mathbf{q}}{T}\cdot\nabla T \ge 0.
\label{eq:residual_dissip}
\end{equation}
Crucially, this De Donder--Coleman--Noll separation keeps all reversible thermoelastic potentials ($\psi, \boldsymbol{\sigma}, s_{\mathrm{rev}}$) completely classical and path-independent, while assigning the parameter-free Kaniadakis potential $S_\kappa(\Phi,\Sigma)$ and its amplification factor $\Ak(\Phi,\Sigma)$ exclusively to the irreversible dissipative sector~\eqref{eq:residual_dissip}.

\subsection{Morphometric Viscoplastic Flow Law and Emergent Non-Associativity}
\label{sec:plasticity_implications}

Separating the residual dissipation inequality~\eqref{eq:residual_dissip} into thermal conduction ($-\frac{\mathbf{q}}{T}\cdot\nabla T \ge 0$, closed via Fourier's law) and intrinsic mechanical--morphometric dissipation isolates the coupled conjugate pairs $(\boldsymbol{\sigma}, \mathbf{Y})$ and $(\dot{\boldsymbol{\varepsilon}}^p, \dot{\mathbf{m}})$:
\begin{equation}
\mathcal{D}_{\mathrm{int}} \equiv \boldsymbol{\sigma}:\dot{\boldsymbol{\varepsilon}}^p + \sum_{i=0}^{3} Y_i \dot{m}_i \ge 0.
\label{eq:intrinsic_dissipation}
\end{equation}
Following the Generalized Standard Materials (GSM) formalism, we derive both the viscoplastic flow law and the mechanical morphometric evolution rates from a single convex, non-negative dual dissipation potential in the conjugate force space $(\boldsymbol{\sigma}, \mathbf{Y})$. In the near-equilibrium linear-EIT limit ($\Phi \to 0$), we separate an iso-morphometric background channel $\Psi_{\mathrm{bg}}^*(\boldsymbol{\sigma})$---accounting for mechanisms such as steady-state critical-state granular friction or intragranular crystal plasticity that generate plastic strain without altering the scalar Minkowski functionals ($\dot{m}_i = 0$)---from the four morphometrically coupled Minkowski modes (pore compaction/cracking $M_0$, surface creation $M_1$, grain comminution $M_2$, and pore-throat percolation $M_3$):
\begin{equation}
\Psi_{\mathrm{EIT}}^*(\boldsymbol{\sigma}, \mathbf{Y}) = \Psi_{\mathrm{bg}}^*(\boldsymbol{\sigma}) + \sum_{i=0}^{3} \Psi_i^{*,\mathrm{EIT}}(\boldsymbol{\sigma}, Y_i), \qquad
\Psi_i^{*,\mathrm{EIT}}(\boldsymbol{\sigma}, Y_i) = \frac{\sigma_0}{(m+1)\,\eta_{0,i}}\left\langle \frac{f_i(\boldsymbol{\sigma}, Y_i)}{\sigma_0} \right\rangle^{m+1},
\label{eq:gsm_eit_potential}
\end{equation}
where $f_i(\boldsymbol{\sigma}, Y_i)$ is the modal yield function (depending naturally on the stored-energy thermodynamic forces $Y_i$ from Eq.~\eqref{eq:coleman_noll_state}), $\eta_{0,i}$ is the baseline linear-EIT viscosity of mode $i$, $\sigma_0$ is a reference stress, and $m \ge 1$ is the rate-sensitivity exponent. Applying the generalized normality rule to Eq.~\eqref{eq:gsm_eit_potential} yields both the near-equilibrium Perzyna viscoplastic flow law \cite{perzyna1966fundamental} and the modal morphometric evolution rates simultaneously:
\begin{equation}
\dot{\boldsymbol{\varepsilon}}^{p,\mathrm{EIT}} = \frac{\partial \Psi_{\mathrm{EIT}}^*}{\partial \boldsymbol{\sigma}} = \dot{\boldsymbol{\varepsilon}}_{\mathrm{bg}}^p + \sum_{i=0}^{3} \dot{\lambda}_i \frac{\partial f_i}{\partial \boldsymbol{\sigma}}, \qquad
\dot{m}_i^{(\mathrm{M}),\mathrm{EIT}} = \frac{\partial \Psi_{\mathrm{EIT}}^*}{\partial Y_i} = \dot{\lambda}_i \frac{\partial f_i}{\partial Y_i},
\label{eq:gsm_eit_flow}
\end{equation}
where $\dot{\boldsymbol{\varepsilon}}_{\mathrm{bg}}^p \equiv \partial \Psi_{\mathrm{bg}}^* / \partial \boldsymbol{\sigma}$ and the modal Perzyna multiplier emerges directly as $\dot{\lambda}_i \equiv \eta_{0,i}^{-1}\langle f_i(\boldsymbol{\sigma}, Y_i)/\sigma_0 \rangle^{m}$ (for a single shared yield function $f$, this reduces to $\dot{\lambda}_i = w_i \dot{\lambda}_{\mathrm{EIT}}$ with $\sum_{i=0}^{3} w_i = 1$). Evaluating the modal mechanical dissipation rate in Eq.~\eqref{eq:intrinsic_dissipation} reconciles the continuum dissipation directly with the bilinear form $F_i^{(\mathrm{M})}\dot{M}_i^{(\mathrm{M})}$ of Eq.~\eqref{eq:s_rate}:
\begin{equation}
T\rho\,\dot{s}_i^{(\mathrm{M}),\mathrm{EIT}} = \boldsymbol{\sigma}:\dot{\boldsymbol{\varepsilon}}_i^{p,\mathrm{EIT}} + Y_i \dot{m}_i^{(\mathrm{M}),\mathrm{EIT}} = \dot{\lambda}_i\!\left(\boldsymbol{\sigma}:\frac{\partial f_i}{\partial \boldsymbol{\sigma}} + Y_i \frac{\partial f_i}{\partial Y_i}\right).
\label{eq:modal_dissip_equiv}
\end{equation}

\begin{figure}[t]
\centering
\includegraphics[width=1 \textwidth]{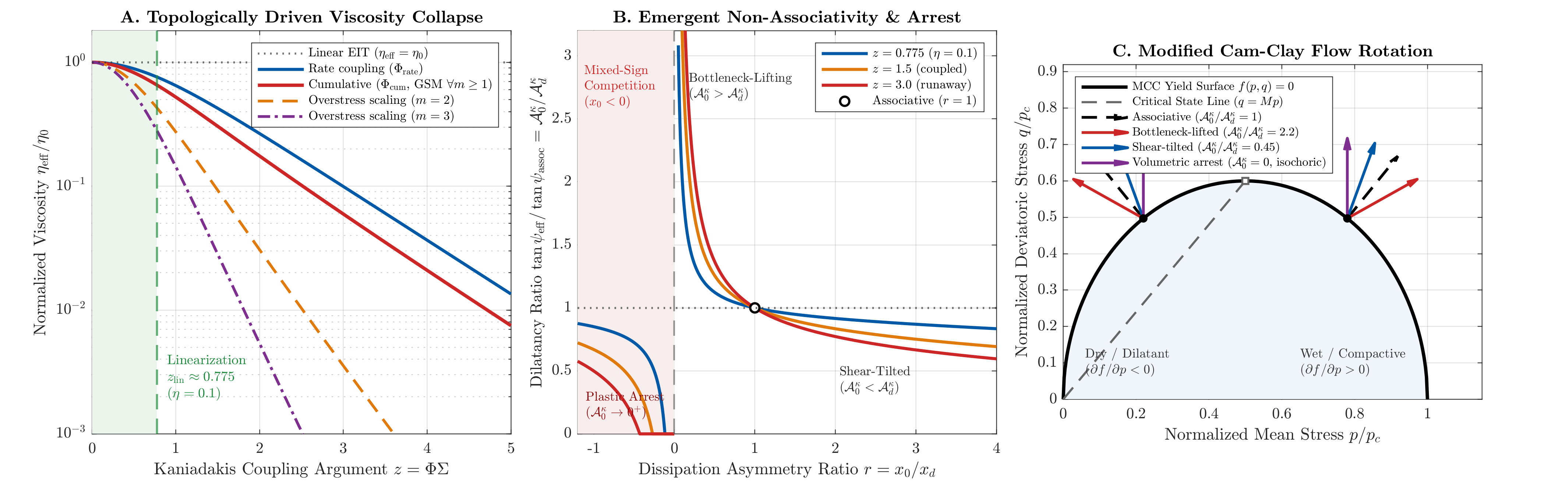}
\caption{\textbf{Continuum viscoplastic consequences of the parameter-free Kaniadakis switch (Section~\ref{sec:plasticity_implications}).}
(\textbf{A}) Topologically driven collapse of the normalized effective viscosity $\eta_{\mathrm{eff}}/\eta_0$ versus the Kaniadakis coupling argument $z = \Phi\Sigma$ (Eq.~\eqref{eq:eta_eff}). Below the universal $10\%$ linearization boundary ($z_{\mathrm{lin}} = \sqrt{0.6} \approx 0.775$, green shaded zone), both rate ($\Phi_{\mathrm{rate}}$) and cumulative ($\Phi_{\mathrm{cum}}$) closures recover classical Perzyna creep ($\eta_{\mathrm{eff}} \approx \eta_0$); above $z_{\mathrm{lin}}$, super-linear growth of $\mathcal{A}^\kappa$ drives $\eta_{\mathrm{eff}} \to 0$ (accelerated further under overstress-argument scaling for $m > 1$).
(\textbf{B}) Emergent non-associative dilatancy ratio $\tan\psi_{\mathrm{eff}}/\tan\psi_{\mathrm{assoc}} = \mathcal{A}_0^\kappa/\mathcal{A}_d^\kappa$ (Eq.~\eqref{eq:dilatancy_rotation}) as a function of the volumetric-to-deviatoric dissipation asymmetry $r = x_0/x_d$ ($x_1 = x_2 = x_3 \equiv x_d > 0$). Symmetric dissipation ($r = 1$) recovers strictly associative flow; shear-dominated states ($0 < r < 1$) trigger bottleneck-lifting amplification of the lagging volumetric mode ($\mathcal{A}_0^\kappa/\mathcal{A}_d^\kappa > 1$); compaction-dominated states ($r > 1$) tilt flow toward shear ($\mathcal{A}_0^\kappa/\mathcal{A}_d^\kappa < 1$); and mixed-sign competition ($r < 0$, shaded) drives $\mathcal{A}_0^\kappa \to 0^+$, enforcing endogenous volumetric plastic arrest.
(\textbf{C}) Geometric realization in normalized $(p/p_c, q/p_c)$ stress space for an associative Modified Cam-Clay yield envelope ($f = q^2 + M^2 p(p - p_c) = 0$, $M = 1.2$). On both the dry/dilatant and wet/compactive sides, topological asymmetry rotates the plastic flow vector away from the associative normal (black dashed), collapsing to strictly vertical isochoric shear ($\dot{\varepsilon}_v^p = 0$) under volumetric plastic arrest ($\mathcal{A}_0^\kappa = 0$, purple).}
\label{fig:morphometric_plasticity}
\end{figure}

When all four Minkowski modes activate concurrently ($\Phi > 0$), embedding the Kaniadakis amplification factors $\Ak(\Phi, \Sigma)$ from Eq.~\eqref{eq:Ak_sec2} scales each morphometrically coupled dissipation channel while leaving the iso-morphometric background channel unamplified:
\begin{equation}
\Psi_\kappa^*(\boldsymbol{\sigma}, \mathbf{Y}; \Phi, \Sigma) = \Psi_{\mathrm{bg}}^*(\boldsymbol{\sigma}) + \sum_{i=0}^{3} \Ak(\Phi, \Sigma)\,\Psi_i^{*,\mathrm{EIT}}(\boldsymbol{\sigma}, Y_i).
\label{eq:gsm_kaniadakis_potential}
\end{equation}
Differentiating Eq.~\eqref{eq:gsm_kaniadakis_potential} with respect to the conjugate forces $(\boldsymbol{\sigma}, \mathbf{Y})$ at fixed topological state $(\Phi, \Sigma)$ yields the morphometrically coupled Kaniadakis viscoplastic flow law and amplified morphometric kinetics in a single step:
\begin{equation}
\dot{\boldsymbol{\varepsilon}}^p = \frac{\partial \Psi_\kappa^*}{\partial \boldsymbol{\sigma}} = \dot{\boldsymbol{\varepsilon}}_{\mathrm{bg}}^p + \sum_{i=0}^{3} \Ak(\Phi, \Sigma)\,\dot{\lambda}_i \frac{\partial f_i}{\partial \boldsymbol{\sigma}}, \qquad
\dot{m}_i^{(\mathrm{M})} = \frac{\partial \Psi_\kappa^*}{\partial Y_i} = \Ak(\Phi, \Sigma)\,\dot{\lambda}_i \frac{\partial f_i}{\partial Y_i}.
\label{eq:perzyna_kaniadakis}
\end{equation}
Substituting Eq.~\eqref{eq:perzyna_kaniadakis} back into the modal entropy production rate (for unit volume $V_{\mathrm{REV}}$) $\dot{s}_i^{(\mathrm{M})} = (1/T)(\boldsymbol{\sigma}:\dot{\boldsymbol{\varepsilon}}_i^p + Y_i\dot{m}_i^{(\mathrm{M})})$ and normalizing by $S_0$ and $\tau_0$ recovers the exact structure of the master benchmark equation~\eqref{eq:dimless_ode}, 
\begin{equation}
\frac{dx_i^{(\mathrm{M})}}{d\tilde{t}} = \Ak(\Phi,\Sigma)\,f_{i,\mathrm{M}}^2(\tilde{t}), \text{   with      } 
 f_{i,\mathrm{M}}^2(\tilde{t}) = \frac{\tau_0}{TS_0}\dot{\lambda}_i\left(\boldsymbol{\sigma}:\frac{\partial f_i}{\partial\boldsymbol{\sigma}} + Y_i\frac{\partial f_i}{\partial Y_i}\right).
 \label{eq:nonlinear_Onsager}
\end{equation}
Recalling that $\dot{\lambda}_i \equiv \eta_{0,i}^{-1}\langle f_i(\boldsymbol{\sigma}, Y_i)/\sigma_0 \rangle^{m}$, Eq. \eqref{eq:nonlinear_Onsager} generalizes the linear Onsager conditions, collapsing identically to the quadratic Onsager forcing of Section~4 when $m = 1$. At the same time, $\dot{\boldsymbol{\varepsilon}}_{\mathrm{bg}}^p$ contributes no morphometric change and leaves $\Phi$ unaffected). Because each $\Psi_i^{*,\mathrm{EIT}}$ is convex and $\Ak \ge 1$ under uniform-sign Kaniadakis evolution, Eq.~\eqref{eq:perzyna_kaniadakis} satisfies the intrinsic dissipation inequality~\eqref{eq:intrinsic_dissipation} identically while modifying classical viscoplasticity in three concrete ways without introducing additional fitting parameters:

\begin{enumerate}
\item \textbf{Topologically Driven Viscosity Collapse and Endogenous Plastic Arrest:} Under symmetric loading ($\mathcal{A}_i^\kappa \equiv \mathcal{A}^\kappa$), Eq.~\eqref{eq:perzyna_kaniadakis} collapses to $\dot{\lambda}_{\mathrm{eff}} = \mathcal{A}^\kappa(\Phi,\Sigma)\,\dot{\lambda}_{\mathrm{EIT}}$, which is equivalent to replacing the constant viscosity $\eta_0$ with a state-dependent effective viscosity
\begin{equation}
\eta_{\mathrm{eff}}(\Phi, \Sigma) = \frac{\eta_0}{\mathcal{A}^\kappa(\Phi, \Sigma)}.
\label{eq:eta_eff}
\end{equation}
Near equilibrium ($\Phi \to 0$), $\mathcal{A}^\kappa \to 1$ recovers classical Perzyna viscoplasticity ($\eta_{\mathrm{eff}} = \eta_0$) identically. Once all four morphometers activate concurrently in a uniform-sign cascade ($\Phi > 0$), super-linear growth of $\mathcal{A}^\kappa$ drives $\eta_{\mathrm{eff}} \to 0$, providing a parameter-free topological origin for the transition from rate-dependent creep to inviscid rate-independent collapse ($f \to 0$) or dynamic runaway at finite overstress (Fig.~\ref{fig:morphometric_plasticity}A). Conversely, under mixed-sign morphometric competition (Section~\ref{sec:emergent_mech}), an opposing mode $x_k$ whose sign counters $\Sigma$ can drive $\mathcal{A}_k^\kappa \to 0$, sending $\eta_{\mathrm{eff},k} \to \infty$ and acting as an endogenous thermodynamic brake that enforces rate-independent yield consistency or complete plastic arrest (elastic locking) on that mode (Fig.~\ref{fig:morphometric_plasticity}B). (If $\Ak$ is instead embedded inside the overstress argument of the Macaulay brackets, $\dot{\lambda}_i^{\kappa} = \eta_{0,i}^{-1}\langle \Ak f_i/\sigma_0 \rangle^m$, viscosity collapse accelerates to $\eta_{\mathrm{eff}} = \eta_0 / [\mathcal{A}^\kappa]^m$ for $m > 1$ while preserving the exact linear-EIT limit; Fig.~\ref{fig:morphometric_plasticity}A.)

\item \textbf{Emergent State-Dependent Non-Associativity:} Under cumulative path memory ($\Phi = \Phi_{\mathrm{cum}}$), the $1/(4\Phi x_i)$ term in Eq.~\eqref{eq:Ak_sec2} yields distinct amplification factors across modes whenever morphometers evolve asymmetrically. Even though the underlying GSM dissipation potential~\eqref{eq:gsm_eit_potential} is strictly associative, separating volumetric plastic strain $\dot{\varepsilon}_v^p$ (governed primarily by pore volume $M_0$, amplified by $\mathcal{A}_0^\kappa$) from deviatoric plastic strain $\dot{\varepsilon}_q^p$ (governed by shear-driven surface generation, comminution, and connectivity $M_1$--$M_3$, with effective deviatoric amplification $\mathcal{A}_d^\kappa$) rotates the macroscopic flow vector in $(p, q)$ stress space, yielding an effective dilatancy ratio:
\begin{equation}
\tan\psi_{\mathrm{eff}} \equiv \frac{\dot{\varepsilon}_v^p}{\dot{\varepsilon}_q^p} = \left(\frac{\mathcal{A}_0^\kappa}{\mathcal{A}_d^\kappa}\right)\frac{\partial f / \partial p}{\partial f / \partial q}.
\label{eq:dilatancy_rotation}
\end{equation}
Non-associative plastic flow thus emerges endogenously from topological asymmetry across Minkowski functionals rather than requiring a separate empirically calibrated plastic potential $g \neq f$. Specifically, under shear-dominated loading ($0 < r = x_0/x_d < 1$), the $1/(4\Phi x_i)$ memory term triggers \textit{bottleneck-lifting} on the lagging volumetric mode ($\mathcal{A}_0^\kappa > \mathcal{A}_d^\kappa$, where $4\Phi x_0 = 4rz/(r+3)$ and $4\Phi x_d = 4z/(r+3)$), disproportionately amplifying $\dot{\varepsilon}_v^p$ and rotating the plastic flow vector away from the associative normal. As illustrated in Fig.~\ref{fig:morphometric_plasticity}B--C for an associative Modified Cam-Clay yield envelope, bottleneck-lifting ($\mathcal{A}_0^\kappa > \mathcal{A}_d^\kappa$) promotes volumetric flow, compaction dominance ($\mathcal{A}_0^\kappa < \mathcal{A}_d^\kappa$) tilts flow toward shear, and mixed-sign volumetric arrest ($\mathcal{A}_0^\kappa \to 0^+$) collapses the plastic flow vector onto strictly isochoric shear (see Worked Illustration~1).

\item \textbf{Thermodynamic Origin of Softening and Loss of Stability:} In classical elastoplasticity, strain localization requires either an empirical softening modulus ($H < 0$) or prescribed non-associativity to violate Drucker's stability postulate and trigger loss of ellipticity. Here, the entropy convexity flip $\partial^2 S_\kappa / \partial \Sigma^2 = S_0 \Phi \sinh(\Phi\Sigma)$ (Eq.~\eqref{eq:convexity_flip} and Section~\ref{sec:emergent_mech}; note that entropy concavity corresponds to free-energy convexity, and vice versa, via the $-Ts$ term in $\psi = u - Ts$) supplies that instability directly from the entropy potential: under destructive damage ($\Sigma > 0$, $\Phi > 0$), strict convexity ($\partial^2 S_\kappa / \partial \Sigma^2 > 0$) destabilizes homogeneous deformation and acts as endogenous softening, whereas under constructive healing ($\Sigma < 0$, $\Phi > 0$), the flip back to strict concavity ($\partial^2 S_\kappa / \partial \Sigma^2 < 0$) restores thermodynamic stability and corresponds to cementation-induced yield-surface expansion (see Worked Illustration~2).
\end{enumerate}

\paragraph{Worked Illustration 1: Modified Cam-Clay Flow Rotation.}
To illustrate Eq.~\eqref{eq:dilatancy_rotation} concretely, consider an associative Modified Cam-Clay (MCC) yield envelope in $(p, q)$ stress space,
\begin{equation}
f(p, q; p_c) = q^2 + M^2 p(p - p_c) = 0,
\label{eq:mcc_yield}
\end{equation}
where $M$ is the critical-state slope and $p_c$ is the preconsolidation pressure. Differentiating Eq.~\eqref{eq:mcc_yield} gives $\partial f/\partial p = M^2(2p - p_c)$ and $\partial f/\partial q = 2q$. Partitioning the plastic flow vector into its volumetric component ($\dot{\varepsilon}_v^p \propto \mathcal{A}_0^\kappa\,\partial f/\partial p$, driven by pore-volume dissipation $x_0$) and deviatoric component ($\dot{\varepsilon}_q^p \propto \mathcal{A}_d^\kappa\,\partial f/\partial q$, driven by shear-induced morphometric dissipation $x_1 = x_2 = x_3 \equiv x_d$, with asymmetry ratio $r = x_0/x_d$) transforms the MCC dilatancy law directly into
\begin{equation}
\tan\psi_{\mathrm{eff}} = \left(\frac{\mathcal{A}_0^\kappa}{\mathcal{A}_d^\kappa}\right)\frac{M^2(2p - p_c)}{2q}.
\label{eq:mcc_dilatancy}
\end{equation}
In Fig.~\ref{fig:morphometric_plasticity}C ($M = 1.2$), evaluating Eq.~\eqref{eq:mcc_dilatancy} at representative dry/dilatant ($p/p_c = 0.22$) and wet/compactive ($p/p_c = 0.78$) stress states shows how topological asymmetry rotates the unit plastic flow vector $(\dot{\varepsilon}_v^p, \dot{\varepsilon}_q^p)$ away from the associative normal ($\mathcal{A}_0^\kappa/\mathcal{A}_d^\kappa = 1$): shear-dominated bottleneck lifting ($\mathcal{A}_0^\kappa/\mathcal{A}_d^\kappa > 1$) amplifies dilation or compaction, compaction dominance ($\mathcal{A}_0^\kappa/\mathcal{A}_d^\kappa < 1$) tilts flow toward shear, and mixed-sign volumetric arrest ($\mathcal{A}_0^\kappa \to 0^+$) collapses flow onto strictly vertical isochoric shear. Notably, at the critical state ($p = p_c/2$), $\partial f/\partial p = 0$ enforces $\tan\psi_{\mathrm{eff}} = 0$ identically for all $\mathcal{A}_0^\kappa/\mathcal{A}_d^\kappa$, preserving the Critical State Line ($q = Mp$) as an invariant isochoric attractor.

\begin{figure}[t]
\centering
\includegraphics[width=\textwidth]{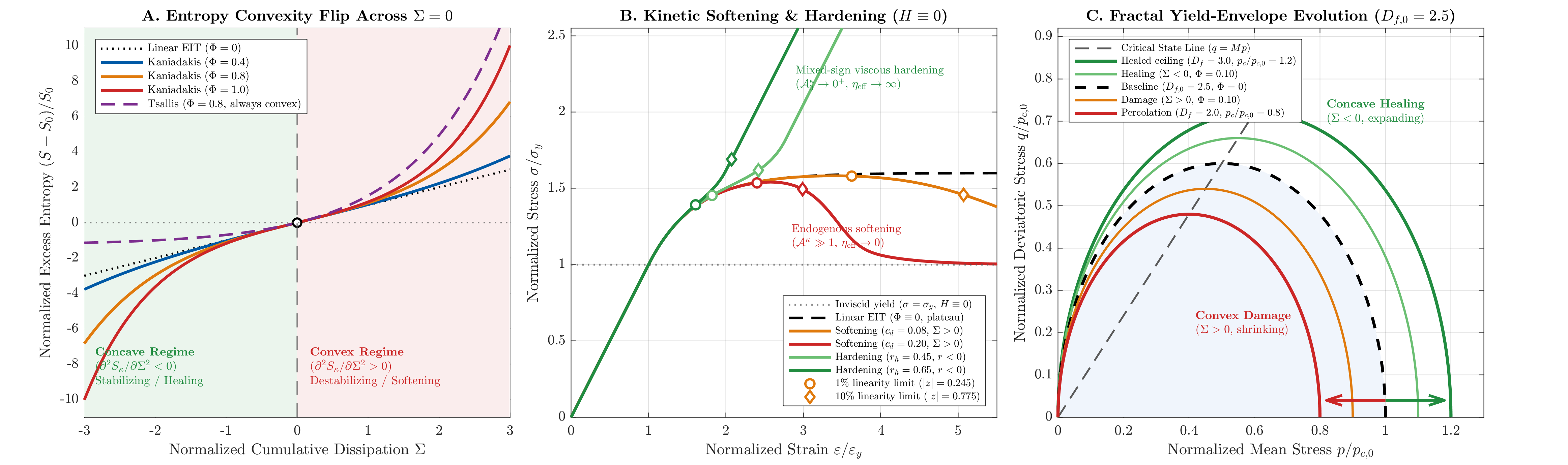}
\caption{\textbf{Entropy convexity flip, kinetic softening/hardening ($H \equiv 0$), and fractal yield-envelope evolution.}
(\textbf{A}) Normalized excess entropy $(S - S_0)/S_0$ versus cumulative dissipation $\Sigma$ for the Kaniadakis (Eq.~\eqref{eq:kaniadakis}, solid) and Tsallis (Eq.~\eqref{eq:tsallis}, dashed) potentials. Across $\Sigma = 0$ (open circle), $\partial^2 S_\kappa/\partial\Sigma^2 = S_0 \Phi \sinh(\Phi\Sigma)$ (Eq.~\eqref{eq:convexity_flip}) flips from the stabilizing concave regime ($\Sigma < 0$, green shaded) to the destabilizing convex regime ($\Sigma > 0$, red shaded), whereas Tsallis remains strictly convex everywhere.
(\textbf{B}) Stress--strain response of a 1D perfectly plastic ($H \equiv 0$, $m = 1$) Perzyna element ($\dot{\tilde{\varepsilon}} = 1$, $\tilde{\eta}_0 = 0.6$; Eq.~\eqref{eq:perzyna_1d_softening}). Relative to the stable linear-EIT overstress plateau ($\sigma/\sigma_y = 1.6$, black dashed), uniform-sign damage ($\Sigma > 0$, orange/red) collapses $\eta_{\mathrm{eff}} \to 0$ to produce endogenous softening toward $\sigma = \sigma_y$, whereas mixed-sign competition ($r < 0$, green) drives $\mathcal{A}_0^\kappa \to 0^+$ ($\eta_{\mathrm{eff}} \to \infty$) to produce endogenous viscous hardening and elastic locking. Open diamonds mark the 10\% linearity limit ($|z| = |\Phi\Sigma| = \sqrt{0.6} \approx 0.775$, $\eta = 0.1$; Eq.~\eqref{eq:critical_dissipation_lin}), after which each trajectory departs sharply from the classical linear-EIT plateau into endogenous softening or viscous hardening.
(\textbf{C}) Structural evolution of the Modified Cam-Clay yield envelope ($M = 1.2$, $\Dfo = 2.5$; Eqs.~\eqref{eq:Df_unified} and \eqref{eq:mcc_yield}) under $p_c/p_{c,0} = \Df/\Dfo$: convex damage ($\Sigma > 0$, red) shrinks the envelope inward to percolation ($\Df = 2.0$), whereas concave healing ($\Sigma < 0$, green) expands it outward to the 3D Euclidean ceiling ($\Df = 3.0$).}
\label{fig:convexity_softening}
\end{figure}

\paragraph{Worked Illustration 2: Entropy Convexity Flip, Kinetic Softening/Hardening, and Yield-Envelope Evolution.}
To separate kinetic rate effects from structural strength evolution without empirical softening or hardening moduli ($H \equiv 0$), Fig.~\ref{fig:convexity_softening} links the thermodynamic potential directly to both 1D viscoplastic kinetics and 3D yield-surface geometry. As shown in Fig.~\ref{fig:convexity_softening}A, plotting the normalized excess entropy $(S - S_0)/S_0$ across $\Sigma \in [-3, 3]$ for Kaniadakis ($\Phi \in \{0.4, 0.8, 1.0\}$; Eq.~\eqref{eq:kaniadakis}) and Tsallis ($\Phi = 0.8$; Eq.~\eqref{eq:tsallis}) confirms that the odd--even symmetry of $S_\kappa$ flips its curvature $\partial^2 S_\kappa/\partial\Sigma^2 = S_0 \Phi \sinh(\Phi\Sigma)$ cleanly across $\Sigma = 0$, transitioning from a stabilizing \textit{concave regime} ($\Sigma < 0$) to a destabilizing \textit{convex regime} ($\Sigma > 0$)---whereas Tsallis entropy remains strictly convex everywhere.

To isolate the purely kinetic response at a fixed yield surface ($H \equiv 0$, $f = \tilde{\sigma} - 1$, $m = 1$), consider a one-dimensional Perzyna viscoplastic element driven at constant dimensionless strain rate $\dot{\tilde{\varepsilon}} = 1$ ($\tilde{\sigma} = \sigma/\sigma_y$, $\tilde{\varepsilon} = \varepsilon/\varepsilon_y = \tilde{t}$):
\begin{equation}
\dot{\tilde{\sigma}} = \dot{\tilde{\varepsilon}} - \dot{\tilde{\varepsilon}}^p, \qquad
\dot{\tilde{\varepsilon}}^p = \mathcal{A}_0^\kappa\,\frac{\langle \tilde{\sigma} - 1 \rangle}{\tilde{\eta}_0}, \qquad
\dot{x}_0 = c_d\,\tilde{\sigma}\,\dot{\tilde{\varepsilon}}^p,
\label{eq:perzyna_1d_softening}
\end{equation}
where $\tilde{\eta}_0 = 0.6$ is the dimensionless baseline viscosity and $c_d \equiv \sigma_y\varepsilon_y/(4 T S_0)$ is the fixed dimensionless ratio of characteristic elastic yield energy to the near-equilibrium reference thermal energy $T S_0$ (for unit volume REV, introducing no free fitting parameters; $c_d = 0$, $\mathcal{A}_0^\kappa \equiv 1$ recovers the linear-EIT plateau $\tilde{\sigma} = 1 + \tilde{\eta}_0\dot{\tilde{\varepsilon}} = 1.6$). Integrating Eq.~\eqref{eq:perzyna_1d_softening} over $\tilde{\varepsilon} \in [0, 5.5]$ (numerical protocol and regularizations in Appendix~\ref{app:taylor}) contrasts two morphometric coupling cases (Fig.~\ref{fig:convexity_softening}B):
\begin{enumerate}
\item \textit{Uniform-sign destructive coupling (endogenous softening):} Setting $x_0 = x_1 = x_2 = x_3 \equiv x > 0$ yields $\Phi_{\mathrm{cum}} = x$, $\Sigma = 4x$, $z = 4x^2$, and $\mathcal{A}_0^\kappa = 2\cosh(z) - \sinh(z)/z$. For $c_d \in \{0.08, 0.20\}$, accumulating dissipation in the convex regime ($\Sigma > 0$) collapses $\eta_{\mathrm{eff}} \to 0$ and drives a sharp endogenous stress drop toward the inviscid yield limit $\tilde{\sigma} = 1$.
\item \textit{Mixed-sign damage--healing competition (endogenous viscous hardening):} Retaining plastic dissipation on $x_0 > 0$ ($c_d = 0.12$) while prescribing constructive healing on the remaining modes $x_1 = x_2 = x_3 \equiv x_d < 0$ via $\dot{x}_d = -r_h$ for $\tilde{\varepsilon} \ge 1$ ($r_h \in \{0.45, 0.65\}$) gives $\Phi_{\mathrm{cum}} = (|x_0|\,|x_d|^3)^{1/4}$ and $\Sigma = x_0 + 3x_d$. Evaluating Eq.~\eqref{eq:Ak_sec2} with non-negativity drives $\mathcal{A}_0^\kappa \to 0^+$ ($\eta_{\mathrm{eff}} \to \infty$), pushing the stress--strain curve above the linear-EIT plateau toward elastic locking.
\end{enumerate}
Notably, because the cumulative kinetic amplification departs from unity five times faster than the entropy potential near equilibrium ($\mathcal{A}^\kappa \approx 1 + \frac{5}{6}z^2 = 1 + 5\eta$), the stricter $1\%$ linearity threshold ($\eta = 0.01$, $|z| \approx 0.245$, open circles in Fig.~\ref{fig:convexity_softening}B) coincides closely with the mechanical onset of non-extensivity---marking peak stress ($\dot{\tilde{\sigma}} = 0$) in softening and the curvature inflection ($\ddot{\tilde{\sigma}} = 0$) in hardening---whereas the $10\%$ engineering threshold ($|z| = 0.775$, open diamonds) marks fully developed post-peak collapse or elastic locking. This endogenous transition from post-peak softening ($\Sigma > 0$) through the linear-EIT plateau ($\Phi \equiv 0$) to mixed-sign viscous hardening ($r < 0$) reproduces the exact qualitative behavior observed experimentally across confining pressures in Savonni\`eres limestone (Fig.~\ref{fig:exp_scaling_baseline}B) without introducing any empirical hardening or softening modulus ($H \equiv 0$).

Physically, this two-stage departure mirrors the classical shear/compaction thresholds of porous rocks~\cite{rudnicki1975conditions, wong2012brittle}: the $1\%$ mechanical onset ($|z| \approx 0.245$) corresponds to the critical stress for incipient shear localization in associative (non-dilatant) plasticity~\cite{rudnicki1975conditions}, or grain crushing and shear-enhanced compaction ($P^*$ under hydrostatic loading or $C^*$ under triaxial shear), whereas the $10\%$ breakdown threshold ($|z| \approx 0.775$) marks the transition into fully developed cataclastic collapse or localized shear/compaction ($C^{**}$) \cite{Baud2000,zhu2010}. Likewise, on the compactive side of the Modified Cam-Clay cap (Fig.~\ref{fig:convexity_softening}C), the preconsolidation pressure $p_c$ plays the continuum role of $P^*$, so the fractal evolution law $p_c/p_{c,0} = \Df/\Dfo$ directly governs how the $P^*$--$C^*$ compaction envelope shrinks under cataclastic damage or expands under cementation.

Finally, to illustrate the complementary structural response, we draw on classical isotropic damage mechanics---where macroscopic strength degrades with a scalar damage variable $\mathcal{D}$ as $p_c = (1 - \mathcal{D})\,p_{c,0}$---and set the signed relative fractal deficit $\delta_f = (\Dfo - \Df)/\Dfo = \operatorname{sgn}(\Sigma)\Phi$ directly as the isotropic damage variable $\mathcal{D}$. Coupling the preconsolidation pressure of the Modified Cam-Clay yield envelope (Eq.~\eqref{eq:mcc_yield}, $M = 1.2$, $\Dfo = 2.5$, $\Dperc = 2.0$) to the zero-parameter fractal evolution law (Eq.~\eqref{eq:Df_unified}) via $p_c / p_{c,0} = \Df / \Dfo = \min[3/\Dfo,\, 1 - \operatorname{sgn}(\Sigma)\Phi]$ maps the convexity flip directly onto yield-surface geometry (Fig.~\ref{fig:convexity_softening}C): destructive coupling in the convex regime ($\Sigma > 0$, $\Phi \in \{0.10, 0.20\}$) shrinks the yield envelope inward toward percolation ($\Df = 2.0$, $p_c/p_{c,0} = 0.80$), whereas constructive healing in the concave regime ($\Sigma < 0$, $\Phi \in \{0.10, 0.20\}$) expands it outward toward the 3D Euclidean ceiling ($\Df = 3.0$, $p_c/p_{c,0} = 1.20$).

\paragraph{Worked Illustration 3: Dynamic Regime Switching and the Necessity of Coordinated Healing.}
To synthesize the kinetic and structural mechanisms of Figs.~\ref{fig:morphometric_plasticity}--\ref{fig:convexity_softening} along a single continuous loading path, we couple the 1D Perzyna viscoplastic element ($\tilde{\eta}_0 = 0.6$, $c_d = 0.22$, $m = 1$) with the zero-parameter fractal yield strength $\tilde{\sigma}_y(\Df) = \Df / \Dfo$ (clamped to $\Df \in [\Dperc, 3.0]$ for a pre-fractured rock with $\Dfo = 2.5$, $\Dperc = 2.0$) and a timed hydrothermal healing pulse $r_{h,i}(\tilde{t})$:
\begin{equation}
\dot{\tilde{\sigma}} = \dot{\tilde{\varepsilon}}(\tilde{t}) - \dot{\tilde{\varepsilon}}^p, \qquad
\dot{\tilde{\varepsilon}}^p = \bar{\mathcal{A}}^\kappa\,\frac{\langle \tilde{\sigma} - \tilde{\sigma}_y(\Df) \rangle}{\tilde{\eta}_0}, \qquad
\dot{x}_i = c_d\,\tilde{\sigma}\,\dot{\tilde{\varepsilon}}^p - \mathcal{A}_i^\kappa\,r_{h,i}(\tilde{t}),
\label{eq:regime_switch_1d}
\end{equation}
where $\bar{\mathcal{A}}^\kappa = \frac{1}{4}\sum_{i=0}^{3}\mathcal{A}_i^\kappa$. Equation~\eqref{eq:regime_switch_1d} is integrated across a three-stage fracture--heal--refracture protocol (solver settings in Appendix~\ref{app:taylor}): Stage~I loading ($\dot{\tilde{\varepsilon}}=1$, $r_{h,i}=0$, $\tilde{t}\in[0,3.6]$), Stage~II strain-hold with chemical sealing ($\dot{\tilde{\varepsilon}}=0$, total healing drive $\sum_i r_{h,i} = 4 r_h$ with $r_h = 0.23$, $\tilde{t}\in[3.6,7.6]$), and Stage~III reloading ($\dot{\tilde{\varepsilon}}=1$, $r_{h,i}=0$, $\tilde{t}\in[7.6,11.8]$).

\begin{figure}[t]
\centering
\includegraphics[width=\textwidth]{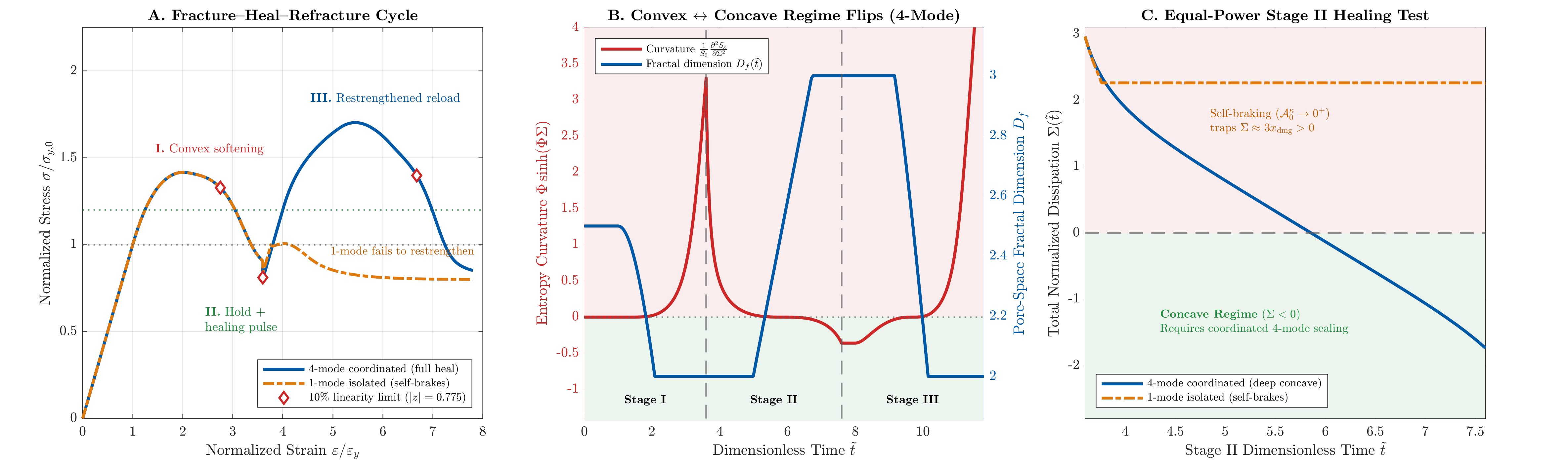}
\caption{\textbf{Dynamic convex $\leftrightarrow$ concave regime switching and the necessity of coordinated multi-mode healing.}
\textbf{(A)} Three-stage fracture--heal--refracture stress--strain cycle ($\Dfo = 2.5$, $\Dperc = 2.0$, $H \equiv 0$) comparing equal-power Stage~II healing ($4r_h$) distributed uniformly across all four Minkowski modes (solid blue) against the same power concentrated on a single mode $x_0$ (dash-dot orange). Coordinated four-mode sealing fully restores and elevates peak strength during Stage~III reloading, whereas isolated one-mode healing self-brakes and fails to restrengthen.
\textbf{(B)} Synchronized evolution of entropy curvature $\Phi\sinh(\Phi\Sigma)$ (left axis, red) and pore-space fractal dimension $\Df(\tilde{t})$ (right axis, blue) for the four-mode cycle, illustrating the reversible convex $\to$ concave $\to$ convex transition across Stages~I--III.
\textbf{(C)} Equal-power Stage~II healing trajectories: coordinated four-mode sealing drives $\Sigma(\tilde{t})$ cleanly across zero into the concave healing regime ($\Sigma < 0$), whereas isolated one-mode healing triggers Kaniadakis self-braking ($\mathcal{A}_0^\kappa \to 0^+$) that traps $\Sigma \approx 3x_{\mathrm{dmg}} > 0$.}
\label{fig:regime_switching}
\end{figure}

Under coordinated four-mode Kaniadakis sealing ($r_{h,i} = r_h$ for all $i$), a single material point switches dynamically between deep nonlinear regimes ($|z| > 0.775$) without parameter retuning (Fig.~\ref{fig:regime_switching}A--B): Stage~I drives $\Sigma > 0$ into the convex regime ($\partial^2 S_\kappa/\partial\Sigma^2 > 0$, $\Df \to 2.0$), producing sharp softening; Stage~II drives $\Sigma$ cleanly across zero into the nonlinear concave regime ($\partial^2 S_\kappa/\partial\Sigma^2 < 0$, $\Df \to 3.0$), expanding $\tilde{\sigma}_y \to 1.2$; and Stage~III reloads to a higher cemented peak stress before plastic work flips the medium back into convex softening. By contrast, concentrating the identical total Stage~II healing power onto a single isolated morphometer ($r_{h,0} = 4 r_h$, $r_{h,1..3} = 0$) fails to heal the rock (Fig.~\ref{fig:regime_switching}A,C): the instant $x_0$ crosses $0^-$ while $\Sigma > 0$, mixed-sign competition triggers Kaniadakis self-braking ($\mathcal{A}_0^\kappa \to 0^+$), arresting further sealing and trapping the medium permanently in the damaged convex state ($\Sigma \approx 3 x_{\mathrm{dmg}} > 0$). Thus, true global healing into the stabilizing concave regime cannot be driven by an isolated geometric mode (e.g., pure void-filling $M_0$); it requires coordinated sealing across all four Minkowski functionals.

\subsection{Closure Strategies for Morphometric Evolution Laws ($\dot{M}_i$)}
\label{sec:morph_closures}

Implementing the continuum formulation~\eqref{eq:bulk_density}--\eqref{eq:perzyna_kaniadakis} in full-field 3D THMC solvers requires evolution laws for the four Minkowski functionals. Because $m_0$ is already governed by mass conservation~\eqref{eq:m0_mass_balance}, closing the remaining morphological degrees of freedom ($m_1, m_2, m_3$) can be achieved through three complementary routes depending on data availability and computational architecture:

\paragraph{\textbf{Thermodynamic Onsager Closure (Analytical and Phase-Field Modeling):}} As adopted in Sections~2--4, each morphometric flux is closed directly from the generalized Clausius--Duhem inequality via $\dot{M}_i^{(\alpha)} = L_i^{(\alpha)} \Ak F_i^{(\alpha)}$ (Eq.~\eqref{eq:onsager_pos}). This route guarantees non-negative entropy production by construction, enables exact analytical stability reductions (Section~4), and couples naturally to regularized continuum phase-field or gradient-viscoplastic PDEs~\cite{guevel2020viscous,sari2020viscoplastic}.

\paragraph{\textbf{Direct 4D Tomographic and Data-Driven Kinematics:}} In laboratory settings equipped with \textit{in situ} 4D X-ray micro-CT, $M_0(t)$--$M_3(t)$ and their time derivatives $\dot{M}_i(t)$ are measured directly from sequential 3D reconstructions (with automated REV extraction requiring $\sim 2.2\text{ s}$ per sub-volume~\cite{lindqwister2025predicting,TIAN2027106278}). Combining measured $\dot{M}_i(t)$ with macroscopic conjugate forces $F_i^{(\alpha)}(t)$ allows direct evaluation of $\Phi(t)$, $\Ak(t)$, and $\Df(t)$ without assuming linear Onsager mobilities $L_i^{(\alpha)}$. Where direct imaging is unavailable, domain-informed inverse deep learning~\cite{tian2025learning} can infer evolving morphometers from macroscopic stress--strain or geophysical observables.

\paragraph{\textbf{Morphometric Equations of State (Linked to Conservation Laws):}} In existing reservoir-scale or fault-scale THMC simulators that already solve mass balance ($\rho$), energy balance ($T$), and chemical reaction progress ($\xi$) without tracking separate morphological PDEs, the higher Minkowski densities can be closed via calibrated algebraic \textit{morphometric equations of state} (e.g., from pore-scale digital-rock libraries~\cite{guevel2022morphometric,lindqwister2025chemical}):
\begin{equation}
m_i = \hat{m}_i(\rho, T, \xi), \qquad \dot{m}_i = \frac{\partial \hat{m}_i}{\partial \rho}\dot{\rho} + \frac{\partial \hat{m}_i}{\partial T}\dot{T} + \frac{\partial \hat{m}_i}{\partial \xi}\dot{\xi}, \qquad i \in \{1, 2, 3\}.
\label{eq:morph_eos}
\end{equation}
Equation~\eqref{eq:morph_eos} links all four Minkowski functionals directly to classical mass, energy, and species conservation laws, allowing the parameter-free Kaniadakis switch ($\Phi, \Ak$) to be embedded into legacy continuum codes with minimal architectural overhead.

\section{Discussion}

\subsection{A Parameter-Free Bridge Between Statistical Physics and Geomechanics}
By replacing empirically fitted non-extensivity constants ($q$ and $\kappa$) with the geometric-mean topological coupling invariant $\Phi$, the framework developed here resolves a longstanding bottleneck in applying generalized statistical mechanics to porous geomaterials. Rather than imposing non-extensivity as a static material property, $\Phi$ acts as a self-regulating physical switch: uncoupled or weakly correlated processes automatically collapse to classical additive Extended Irreversible Thermodynamics (EIT, $\Phi \to 0$, $\eta < 0.1$), while simultaneous activation across all four Minkowski functionals ($M_0$--$M_3$) drives the medium into the Hanel--Thurner $c < 1$ super-extensive universality class ($1 - c = \Phi$).

Equally critical is the thermodynamic distinction between Tsallis and Kaniadakis potentials under sign reversals. While both potentials share identical near-equilibrium and positive runaway limits, Path~2 demonstrates that constructive healing and cementation ($\Sigma < 0$) expose an inherent asymmetry in Tsallis kinetics ($\mathcal{A}_i^q < 1$, $\eta_q < 0$). Because the Kaniadakis excess entropy is strictly odd in $\Sigma$, its amplification factor $\Ak$ remains strictly positive and $\ge 1$, and its non-linearity index $\eta \ge 0$ remains strictly non-negative across zero crossings. Kaniadakis entropy is therefore not merely an alternative parameterization, but a thermodynamic requirement for coupled damage--healing cycles.

\subsection{Timescale Arbitration, Fractal Headroom, and Engineering Implications}
Taken together, the three benchmark coupling topologies demonstrate that the timescale separation ratio $\R$ is not a simple monotonic control knob; its stabilizing or destabilizing effect is dictated by the sign and gating of the underlying multiphysics interactions (Table~\ref{tab:summary}). Simultaneously, unifying intact Euclidean matrices ($\Dfo = 3$) and naturally fractured rocks ($\Dfo < 3$) through the signed fractal deficit $\delta_f = \operatorname{sgn}(\Sigma)\Phi$ (bounded by the 3D ceiling $\Df \le 3$) reveals a dual role for pre-existing fractality: it compresses downward damage headroom ($\Phi_{\mathrm{crit}} = 1 - \Dperc / \Dfo$) while opening upward healing headroom ($\Df \to 3$).

\begin{table}[t]
\centering
\footnotesize
\caption{Synthesis of timescale arbitration ($\R$) and baseline fractality ($\Dfo$) across the three fundamental THMC coupling topologies.}
\label{tab:summary}
\begin{tabularx}{\textwidth}{@{}>{\raggedright\arraybackslash}p{0.21\textwidth}>{\raggedright\arraybackslash}p{0.20\textwidth}>{\raggedright\arraybackslash}p{0.24\textwidth}>{\raggedright\arraybackslash}X@{}}
\toprule
\textbf{Coupling Topology} & \textbf{Resonant ($\R \approx 1$)} & \textbf{Separated ($\R \gg 1$)} & \textbf{Effect of Pre-Existing Fractality ($\Dfo < 3$)} \\
\midrule
\textbf{Path 1:} Co-directional (Acidized triaxial) & Super-extensive runaway ($\eta \gg 1$) & Linear EIT ($\Phi_{\mathrm{rate}}$) or delayed runaway ($\Phi_{\mathrm{cum}}$) & Nearly triples resonance window: $\R_{\mathrm{crit}}(\Dfo) = [E_0/(1 - \Dperc/\Dfo)]^2$ \\
\addlinespace
\textbf{Path 2:} Competing (Damage--healing) & Dynamic self-healing ($\Sigma \approx 0$, linear EIT) & Wide transient damage excursions \& early fracture risk & Unlocks upward healing headroom ($\Df \to 3$) under over-healing ($\beta > 1$); compresses $\R_{\mathrm{crit}}$ leftward \\
\addlinespace
\textbf{Path 3:} Threshold-gated (Frictional dehydration) & Rapid double-feedback bifurcation ($\theta \ge 1$) & Delayed post-ignition collapse to $\Dperc = 2.0$ & Identical ignition $\tilde{t}_{\mathrm{ign}}$, but compresses warning window $\Delta\tilde{t}_{\mathrm{fail}} \propto \R(1 - \Dperc/\Dfo)^2$ \\
\bottomrule
\end{tabularx}
\end{table}

These results carry direct implications for subsurface engineering and geohazard forecasting:
\begin{itemize}
    \item \textbf{Reservoir Stimulation and Reactive Flow (Path~1):} Controlling injection rates and fluid chemistry to maintain $\R > \R_{\mathrm{crit}}(\Dfo)$ keeps reactive-mechanical deformation within the predictable linear EIT regime, preventing uncontrolled wormhole--fracture runaway.
    \item \textbf{Geological $\mathrm{CO_2}$ Storage and Barrier Integrity (Path~2):} Engineering mineralization kinetics to match mechanical damage timescales ($\R \approx 1$) maximizes dynamic self-healing, whereas large timescale mismatches ($\R \gg 1$) expose caprocks and wellbore cement sheaths to wide transient damage excursions and irreversible permeability hysteresis prior to sealing~\cite{xing2022self,lesueur2020permeability}.
    \item \textbf{Seismic Fault Zones and Rapid Landslides (Path~3):} Mature, pre-fractured fault gouge ($\Dfo < 3$) can appear thermodynamically indistinguishable from intact host rock during aseismic frictional heating ($\Phi \equiv 0$, $\eta \equiv 0$), yet suffer severely compressed warning windows $\Delta\tilde{t}_{\mathrm{fail}}$ once endothermic dehydration ignites the coupled feedback loop---reinforcing why deep-seated landslides and subduction shear zones transition abruptly from slow creep to unstoppable collapse or episodic slow slip once thermal--chemical thresholds are crossed~\cite{veveakis2007thermo,segui2020stability,poulet2026chaotic}.
\end{itemize}

\subsection{Quantifying the Breakdown of Classical Linear EIT}
Benchmarking the $\Phi$-coupled Kaniadakis trajectories directly against classical additive EIT ($\Ak \equiv 1$, $\Phi \equiv 0$) reveals that linear theory fails both kinetically and structurally once multiphysics coupling activates. In Path~1 under resonant loading ($\R = 1$, $E_0 = 1.2$), linear EIT saturates stably at $\Sigma = 4.80$ and misses the finite-time runaway ($\tilde{t}_{\mathrm{run}} = 0.49$--$0.59$) entirely; under separated loading ($\R = 100$), EIT agrees with $\Phi_{\mathrm{rate}}$ to within $<0.2\%$ (confirming automatic near-equilibrium collapse), yet overpredicts the percolation time $\tilde{t}_{\mathrm{perc}}$ by $2.07\times$ ($8.03$ vs.\ $3.88$) and misses delayed runaway under cumulative memory ($\Phi_{\mathrm{cum}}$). In Path~3, linear EIT is exact prior to dehydration ignition ($\theta < 1$, $\Phi \equiv 0$), but overpredicts the post-ignition warning window $\Delta\tilde{t}_{\mathrm{fail}}$ to percolation by $7\%$--$30\%$ ($1.07\times$--$1.30\times$ across $\R \in [0.8, 40]$) and coasts stably past $\Dperc$ where the coupled system undergoes thermal--topological blow-up. Even in surviving Path~2 damage--healing cycles ($E_0 = 0.18$, $\R = 15$), where total dissipation stays within $\sim 0.1\%$ of linear EIT ($\eta_{\max} \approx 10^{-3}$), classical EIT remains structurally blind to the wide transient geometric excursion toward $\Dperc$ because it lacks an intrinsic topological invariant $\Phi$ and fractal evolution law $\Df(\tilde{t})$.

\subsection{Emergent Thermodynamic Mechanisms: Convexity Flip, Mode Synchronization, and Mixed-Sign Competition}
\label{sec:emergent_mech}
Beyond timescale arbitration and fractal headroom, the parameter-free Kaniadakis potential~\eqref{eq:kaniadakis} embeds three deeper thermodynamic mechanisms that govern both far-from-equilibrium localization and the continuum viscoplastic responses derived in Section~\ref{sec:plasticity_implications}.

First, the convex intruder of Eq.~\eqref{eq:convexity_flip} manifests in porous geomaterials as strain localization into shear or compaction bands. Notably, the odd symmetry of $\sinh(\Phi\Sigma)$ produces an automatic stability flip across $\Sigma = 0$: under destructive damage ($\Sigma > 0$, $\Phi > 0$), $S_\kappa$ is strictly convex ($\partial^2 S_\kappa / \partial \Sigma^2 > 0$), driving topologically induced viscosity collapse ($\eta_{\mathrm{eff}} \to 0$) and endogenous softening (Figs.~\ref{fig:morphometric_plasticity}A and~\ref{fig:convexity_softening}B); under constructive healing ($\Sigma < 0$, $\Phi > 0$), $S_\kappa$ flips to strict concavity ($\partial^2 S_\kappa / \partial \Sigma^2 < 0$), thermodynamically stabilizing the pore network and driving cementation-induced yield-surface expansion (Fig.~\ref{fig:convexity_softening}C); and in the uncoupled linear EIT limit ($\Phi \to 0$), $\partial^2 S_\kappa / \partial \Sigma^2 = 0$ recovers the marginally stable additive baseline.

Second, the $1/(4\Phi x_i)$ dependence in the cumulative Kaniadakis amplification factor~\eqref{eq:Ak_sec2} generates an emergent \textit{bottleneck-lifting} (mode-synchronizing) feedback whenever the four Minkowski functionals evolve asymmetrically. Whichever geometric mode carries the smallest accumulated dissipation $|x_i|$ receives the largest conjugate amplification $\Ak$, disproportionately accelerating the lagging mode until it catches up with the fast modes. This self-synchronizing mechanism explains why cumulative memory ($\Phi_{\mathrm{cum}}$) in Path~1 cannot escape delayed runaway at $\tilde{t} \sim \R$, why Path~3 collapses so abruptly once dormant dehydration modes ($x_1, x_3$) ignite against a large pre-existing mechanical reservoir ($x_0, x_2$), and how asymmetric dissipation naturally rotates the macroscopic viscoplastic flow vector into emergent non-associativity (Fig.~\ref{fig:morphometric_plasticity}B--C).

Third, whereas the three canonical benchmarks in Section~4 maintain uniform-sign dissipation across all four morphometers, heterogeneous THMC loading routinely drives individual Minkowski functionals in opposite directions simultaneously---for example, mechanical pore compaction ($M_0$) occurring alongside micro-crack surface generation ($M_1$). In such mixed-sign states, any mode $x_k$ opposing the sign of $\Sigma$ flips its memory term in Eq.~\eqref{eq:Ak_sec2} negative. Although the quadratic Onsager closure~\eqref{eq:onsager_pos} still strictly enforces $\dot{S}_{\mathrm{irr}} \ge 0$, driving $\mathcal{A}_k^\kappa \to 0^+$ imposes an endogenous thermodynamic brake that resists anti-correlated morphological evolution. As demonstrated at the material-point level in Section~\ref{sec:plasticity_implications}, this mixed-sign brake produces volumetric plastic arrest and endogenous viscous hardening (Figs.~\ref{fig:morphometric_plasticity}B--C and~\ref{fig:convexity_softening}B), and prevents isolated single-mode healing from restoring global strength---confirming that true recovery into the stabilizing concave regime requires coordinated sealing across all four Minkowski functionals (Fig.~\ref{fig:regime_switching}A,C). Extending this mixed-sign competition to spatially resolved 3D continuum simulations represents a natural next step for the framework.

\subsection{Experimental Falsifiability and Scope}
Because the four Minkowski functionals ($M_0$--$M_3$) are standard, directly computable outputs of 3D X-ray micro-computed tomography (micro-CT)---with automated workflows now capable of extracting REV-converged functionals in $\sim 2.2\text{ s}$ per 3D sub-volume~\cite{lindqwister2025predicting}---the framework is directly falsifiable in 4D \textit{in situ} THMC experiments. Tracking $M_0(t)$--$M_3(t)$ under controlled triaxial reactive flow or triaxial shear allows direct evaluation of $\Phi(t)$, $\Df(t)$, and the linearization boundary ($\eta = 0.1$) without fitting an empirical $q$ or $\kappa$, while independent box-counting measurements of $\Df(t)$ directly test the zero-parameter fractal closure $c = \Df/\Dfo$ in Eq.~\eqref{eq:Df_unified}. Moreover, where \textit{in situ} imaging is unavailable (such as deep reservoirs or active fault zones), coupling this thermodynamic framework with domain-informed inverse deep learning~\cite{tian2025learning} offers a pathway to infer evolving pore-space topology ($\Phi, \Df$) directly from macroscopic mechanical or geophysical signals.

Three modeling limitations define the immediate technical frontiers of this theory. First, the benchmark ODEs isolate homogeneous representative elementary volume (REV) dynamics; capturing finite shear-band thickness, spatially heterogeneous percolation networks, and open damage--healing hysteresis loops driven by differential morphometric healing rates requires embedding the Kaniadakis amplification factor $\Ak$ into a regularized, full-field continuum PDE solver with an internal length scale, such as a contact-thermodynamic viscous phase-field~\cite{guevel2020viscous} or coupled THM viscoplastic~\cite{sari2020viscoplastic} formulation. Second, while $\Phi_{\mathrm{cum}}$ (permanent path memory) and $\Phi_{\mathrm{rate}}$ (zero memory) bound the two dynamical extremes of topological coupling, real geomaterials undergoing long-term creep and recrystallization may exhibit intermediate fading memory, which can be incorporated naturally via a relaxation kernel on $x_i(t)$. Third, because Hadwiger's theorem applies to motion-invariant (statistically isotropic) polyconvex media, strongly anisotropic geomaterials, such as bedded shales or aligned fracture networks, naturally generalize the scalar invariant $\Phi$ through Minkowski tensors~\cite{guevel2022morphometric,lindqwister2025predicting}. Beyond these extensions, coupling Path~2's constructive healing ($\Sigma < 0$) with Path~3's thermally gated dehydration ($\theta \ge 1$) provides a direct thermodynamic route to model reversible, episodic slow-slip and fault-valve cycles~\cite{poulet2017multiphysics,poulet2026chaotic}.

\section{Conclusions}
We have established a parameter-free, thermodynamically consistent continuum framework for coupled thermo-hydro-mechanical-chemical (THMC) processes in porous media by replacing empirically fitted non-extensivity constants ($q$ and $\kappa$) with the geometric-mean topological coupling invariant $\Phi$ of the four Minkowski functionals ($M_0$--$M_3$). This multiplicative closure enforces an automatic physical switch: uncoupled or weakly correlated loading collapses identically to classical additive Extended Irreversible Thermodynamics ($\Phi \to 0$, $\eta < 0.1$), whereas simultaneous activation across all four geometric modes drives the medium into the Hanel--Thurner $c < 1$ super-extensive universality class ($1 - c = \Phi$). Mapping this entropic scaling exponent to the signed pore-space fractal deficit $\delta_f = \operatorname{sgn}(\Sigma)\Phi$ unifies intact Euclidean matrices ($\Dfo = 3$) and pre-existing fractured rocks ($\Dfo < 3$) under a single predictive evolution law bounded by the three-dimensional ceiling ($\Df \le 3$).

Analytical stability reductions and benchmark simulations across the three fundamental multiphysics coupling topologies, co-directional, competing/sign-reversing, and threshold-gated, demonstrate three core physical principles. First, because constructive healing and cementation reverse the sign of cumulative dissipation ($\Sigma < 0$), the odd--even symmetry of the Kaniadakis potential is thermodynamically mandatory to preserve $\Ak \ge 1$ and $\eta \ge 0$ across zero crossings (and flip entropy from destabilizing convexity to stabilizing concavity), whereas asymmetric Tsallis kinetics stall. Second, the dimensionless timescale separation ratio $\R$ acts as an objective dynamical arbitrator whose stabilizing or destabilizing role depends on the sign and gating of the coupling---restoring linear EIT in co-directional loading, inverting to widen transient damage excursions in competing damage--healing cycles, and governing post-ignition collapse in threshold-gated shear. Third, pre-existing pore-space fractality ($\Dfo < 3$) systematically compresses downward damage headroom ($\Phi_{\mathrm{crit}} = 1 - \Dperc/\Dfo$) while unlocking upward healing headroom ($\Df \to 3$).

Embedding this dissipative switch within continuum thermo-elasto-viscoplasticity via the De Donder--Coleman--Noll procedure preserves classical reversible state equations while yielding topologically driven viscosity collapse, emergent flow-rule non-associativity, dynamic convex--concave regime switching requiring coordinated four-mode healing, and multiple closure routes for 3D THMC solvers. Because $M_0$--$M_3$ and $\Df$ are directly measurable via 4D \textit{in situ} X-ray micro-CT, the framework offers a directly falsifiable foundation for forecasting subsurface localization, reservoir stimulation, and barrier integrity without empirical entropic fitting.

\appendix
\section{Near-Equilibrium Taylor Regularization and Numerical Integration Protocol}
\label{app:taylor}

\subsection{Small-Argument Regularization ($\Phi\Sigma \to 0$)}
Let $z = \Phi\Sigma$. To eliminate $0/0$ numerical cancellation near equilibrium ($|z| < 10^{-4}$), the non-linearity index and Kaniadakis memory numerator are evaluated using their exact leading-order Taylor series:
\begin{align}
\eta(z) &= \frac{\sinh z}{z} - 1 = \frac{z^2}{6} + \frac{z^4}{120} + \mathcal{O}(z^6), \\
z\cosh z - \sinh z &= \frac{z^3}{3} + \frac{z^5}{30} + \mathcal{O}(z^7).
\end{align}
Because $z\cosh z - \sinh z \propto \Phi^3$, the memory term $\frac{1}{4\Phi x_i}(z\cosh z - \sinh z)$ vanishes smoothly as $\mathcal{O}(\Phi^2)$ in the near-equilibrium limit. For the Path~2 scalar ODEs~\eqref{eq:p2_kan_main}--\eqref{eq:p2_tsa_main}, the bracketed amplification factors are replaced for $|z| < 10^{-4}$ by $1 + \frac{5}{6}z^2$ (Kaniadakis) and $1 + \frac{3}{2}z + \frac{5}{6}z^2$ (Tsallis), confirming $\mathcal{A}^\kappa \ge 1$ everywhere while $\mathcal{A}^q < 1$ immediately upon crossing $z < 0$.

\subsection{Stiff Solver Protocol and Terminal Event Criteria}
All benchmark ODE systems are integrated in MATLAB using the stiff solver \texttt{ode15s} ($\mathrm{RelTol}=10^{-5}$, $\mathrm{AbsTol}=10^{-8}$) to handle stiffness across orders-of-magnitude timescale separation in $\R$. To prevent $0/0$ division at $\tilde{t} = 0$, morphometers in Paths~1 and~2 are initialized at $x_i(0) = 10^{-8}$. Integration terminates cleanly upon triggering either the percolation threshold event or the numerical runaway cap:
\begin{equation}
\mathcal{E}_{\mathrm{perc}}(\tilde{t}) = \Phi_{\mathrm{crit}} - \Phi(\tilde{t}) = 0, \qquad
\mathcal{E}_{\mathrm{run}}(\tilde{t}) = 12 - |\Phi(\tilde{t})\Sigma(\tilde{t})| = 0,
\label{eq:app_events}
\end{equation}
where $\Phi_{\mathrm{crit}} = 1 - \Dperc/\Dfo$ with $\Dperc = 2.0$. All simulation scripts are provided in the accompanying \texttt{scripts/} directory.

\paragraph{1D Perzyna Viscoplastic Illustrations (Section~\ref{sec:plasticity_implications}).}
The 1D viscoplastic ODEs in Worked Illustrations~2 and~3 (Eqs.~\eqref{eq:perzyna_1d_softening} and~\eqref{eq:regime_switch_1d}) are integrated in MATLAB using \texttt{ode15s} with tighter tolerances ($\mathrm{RelTol}=10^{-6}$, $\mathrm{AbsTol}=10^{-9}$) and initial morphometric seeds $x_i(0) = 10^{-8}$ (or $[\tilde{\sigma}(0), x_0(0), x_d(0)] = [0, 10^{-8}, -10^{-8}]$ for mixed-sign competition in Worked Illustration~2). To prevent $0/0$ cancellation and floating-point overflow, the uniform-sign amplification $\mathcal{A}_0^\kappa = 2\cosh(z) - \sinh(z)/z$ is regularized by $1 + \frac{5}{6}z^2$ for $|z| < 10^{-4}$ and capped at $10^8$ for $z > 20$; for mixed-sign competition, the non-negative amplification $\mathcal{A}_0^\kappa = \max\!\bigl(0,\, \cosh(z) + [z\cosh(z) - \sinh(z)]/(4\Phi_{\mathrm{cum}}x_0)\bigr)$ is regularized by $1 + z^2/2 + z^3/(12\Phi_{\mathrm{cum}}x_0)$ for $|z| < 10^{-4}$ and set to $0$ for $|z| > 20$.

\section{General Four-Component IVPs, Resonant Blow-Up Derivation, and Reproducibility}
\label{app:ivp}

\subsection{General Four-Component and Five-Component IVP Formulations}
Although Section~4 exploits pairwise and four-way symmetry to reduce Paths~1--3 to 1-, 2-, and 3-ODE systems, the numerical scripts retain the general four-component state vector $\mathbf{x}(\tilde{t}) = [x_0, x_1, x_2, x_3]^{\top}$ governed by Eq.~\eqref{eq:dimless_ode} to accommodate arbitrary asymmetric forcing across $M_0$--$M_3$. Under active rate coupling ($\Phi = \Phi_{\mathrm{rate}}(\tilde{t}) = (\prod_{j=0}^{3} |f_j^2(\tilde{t})|)^{1/4}$), $\Ak = \cosh(\Phi\Sigma)$; under cumulative path memory ($\Phi = \Phi_{\mathrm{cum}}(\mathbf{x}) = (\prod_{j=0}^{3} |x_j|)^{1/4}$), $\Ak$ and $\mathcal{A}_i^q$ are given by Eqs.~\eqref{eq:Aq_sec2}--\eqref{eq:Ak_sec2}.

For Path~3, the full 5-ODE Kaniadakis--thermal system for $[x_0, x_1, x_2, x_3, \theta]^{\top}$ is
\begin{align}
\frac{dx_i}{d\tilde{t}} &= \Ak(\mathbf{x}, \Phi)\,f_{\mathrm{shear}}^2, \qquad i \in \{0, 2\}, \label{eq:app_p3_mech} \\
\frac{dx_j}{d\tilde{t}} &= \mathcal{A}_j^\kappa(\mathbf{x}, \Phi)\,E_{\mathrm{chem}}\,g_{\mathrm{th}}(\theta; \R), \qquad j \in \{1, 3\}, \label{eq:app_p3_chem} \\
\frac{d\theta}{d\tilde{t}} &= \gamma_{\mathrm{th}}\left(\frac{dx_0}{d\tilde{t}} + \frac{dx_2}{d\tilde{t}}\right) - \lambda_{\mathrm{end}}\left(\frac{dx_1}{d\tilde{t}} + \frac{dx_3}{d\tilde{t}}\right) - \kappa_{\mathrm{diff}}\,\theta, \label{eq:app_p3_theta}
\end{align}
with smoothly regularized threshold-gated Arrhenius dehydration rate
\begin{equation}
g_{\mathrm{th}}(\theta; \R) = \frac{1}{\R}\,\exp\!\left[\mathrm{Ar}\left(1 - \frac{1}{\max(\theta, 0.2)}\right)\right]\,\frac{1}{1 + \exp\!\bigl[-k_{\mathrm{switch}}(\theta - 1)\bigr]},
\label{eq:app_p3_gate}
\end{equation}
where $\mathrm{Ar} = 4.0$ and $k_{\mathrm{switch}} = 40.0$, initialized at $x_0(0) = x_2(0) = 10^{-10}$, $x_1(0) = x_3(0) = 0$, and $\theta(0) = 0$ (with the memory term set identically to zero whenever $4\Phi x_i < 10^{-10}$). Ignition time $\tilde{t}_{\mathrm{ign}}$ is recorded by the non-terminal upward event $\theta(\tilde{t}_{\mathrm{ign}}) - 1 = 0$.

\subsection{Derivation of the Resonant Finite-Time Blow-Up Thresholds (Path~1)}
\label{app:blowup}
At mechanical--chemical resonance ($\R = 1$), all four modes in Path~1 receive the identical forcing pulse $f_i^2(\tilde{t}) = E_0 e^{-\tilde{t}}$ ($x_0 = x_1 = x_2 = x_3 \equiv x$, $\Sigma = 4x$).

\paragraph{Active Rate Coupling ($\Phi = \Phi_{\mathrm{rate}}$).}
With $\Phi_{\mathrm{rate}}(\tilde{t}) = E_0 e^{-\tilde{t}}$, Eq.~\eqref{eq:path1_reduced_rate} reduces to $\frac{d\Sigma}{d\tilde{t}} = 4E_0 e^{-\tilde{t}}\cosh(E_0 e^{-\tilde{t}}\Sigma)$. Introducing the dimensionless Kaniadakis argument $z(\tilde{t}) \equiv E_0 e^{-\tilde{t}}\Sigma(\tilde{t})$ yields the closed non-autonomous scalar ODE:
\begin{equation}
\frac{dz}{d\tilde{t}} = -z + 4 E_0^2 e^{-2\tilde{t}} \cosh(z), \qquad z(0) = 0.
\label{eq:appC_z_ode}
\end{equation}
Because $\cosh(z) \sim \frac{1}{2}e^z$ satisfies $\int^\infty dz/\cosh(z) < \infty$, trajectories that climb sufficiently deep into the exponential regime before $e^{-2\tilde{t}}$ quenches the drive diverge in finite time ($\tilde{t}_{\mathrm{run}} < \infty$). Numerical bisection of Eq.~\eqref{eq:appC_z_ode} locates the sharp separatrix at $E_{0,\mathrm{crit}}^{\mathrm{rate}} \approx 1.0628$ (Table~\ref{tab:appC_blowup}).

\begin{table}[h]
\centering
\caption{Transition from bounded saturation to finite-time blow-up in Eq.~\eqref{eq:appC_z_ode} under active rate coupling ($\Phi = \Phi_{\mathrm{rate}}$) at resonance ($\mathcal{R} = 1$).}
\label{tab:appC_blowup}
\small
\begin{tabular}{@{}ll@{}}
\toprule
Input Energy $E_0$ & Resonant Trajectory Behavior ($\mathcal{R} = 1$) \\
\midrule
$1.00000$ & Stable; peaks at $z_{\max} = 1.5766$ ($\tilde{t} = 0.93$) \\
$1.05000$ & Stable; peaks at $z_{\max} = 2.4257$ ($\tilde{t} = 1.17$) \\
$1.06278$ & Stable; peaks at $z_{\max} = 5.3168$ ($\tilde{t} = 2.23$) \\
$1.06280$ & Finite-time blow-up at $\tilde{t}_{\mathrm{run}} = 2.29$ \\
$1.07000$ & Finite-time blow-up at $\tilde{t}_{\mathrm{run}} = 1.18$ \\
$1.20000$ & Finite-time blow-up at $\tilde{t}_{\mathrm{run}} = 0.49$ \\
\bottomrule
\end{tabular}
\end{table}

\paragraph{Cumulative Path Memory ($\Phi = \Phi_{\mathrm{cum}}$).}
At $\R = 1$, $\Phi_{\mathrm{cum}} = x$ and $z = 4x^2$, reducing Eq.~\eqref{eq:path1_reduced_cum} to the separable ODE $\frac{dx}{d\tilde{t}} = [2\cosh(4x^2) - \frac{\sinh(4x^2)}{4x^2}] E_0 e^{-\tilde{t}}$. Integrating to $x \to \infty$ over $\tilde{t} \in [0,\infty)$ yields the exact closed-form integral $E_{0,\mathrm{crit}}^{\mathrm{cum}} \approx 0.5326$ in Eq.~\eqref{eq:p1_E0_crit}.

\subsection{Derivation of the Post-Ignition Warning-Window Scaling (Path~3)}
\label{app:p3_scaling}
Under pairwise symmetry ($x_0 = x_2 \equiv x_M$ and $x_1 = x_3 \equiv x_C$), the cumulative topological coupling invariant is $\Phi_{\mathrm{cum}} = \sqrt{x_M x_C}$. Percolation failure occurs at $\tilde{t}_{\mathrm{fail}}$ when $\Phi_{\mathrm{cum}}$ reaches the fractal headroom $\Phi_{\mathrm{crit}} = 1 - \Dperc/\Dfo$ (Eq.~\eqref{eq:phi_crit}), requiring
\begin{equation}
x_C(\tilde{t}_{\mathrm{fail}}) = \frac{\Phi_{\mathrm{crit}}^2}{x_M(\tilde{t}_{\mathrm{fail}})}.
\end{equation}
Prior to dehydration ignition ($\theta < 1$), $x_C \equiv 0$ enforces linear EIT creep, so mechanical dissipation accumulates to $x_M(\tilde{t}_{\mathrm{ign}}) = f_{\mathrm{shear}}^2 \tilde{t}_{\mathrm{ign}}$ (Eq.~\eqref{eq:p3_tign}). To leading order, freezing $x_M$ at its ignition value ($x_M(\tilde{t}_{\mathrm{fail}}) \approx x_M(\tilde{t}_{\mathrm{ign}})$) gives the chemical--hydraulic dissipation needed to trigger percolation:
\begin{equation}
x_C(\tilde{t}_{\mathrm{fail}}) \approx \frac{1}{f_{\mathrm{shear}}^2 \tilde{t}_{\mathrm{ign}}}\left(1 - \frac{\Dperc}{\Dfo}\right)^2.
\end{equation}
Immediately upon crossing $\theta = 1^+$ (before nonlinear Kaniadakis amplification $\mathcal{A}_C^\kappa > 1$ and Arrhenius heating $\theta > 1$ accelerate the reaction), setting $\mathcal{A}_C^\kappa \approx 1$ and $\exp[\mathrm{Ar}(1 - \theta^{-1})] \approx 1$ in Eq.~\eqref{eq:path3_red_C} yields the leading-order post-ignition dehydration rate $\dot{x}_C \sim E_{\mathrm{chem}}/\R$. Integrating from $x_C(\tilde{t}_{\mathrm{ign}}) = 0$ over the warning window $\Delta\tilde{t}_{\mathrm{fail}} \equiv \tilde{t}_{\mathrm{fail}} - \tilde{t}_{\mathrm{ign}}$ gives $x_C(\tilde{t}_{\mathrm{fail}}) \sim (E_{\mathrm{chem}}/\R)\,\Delta\tilde{t}_{\mathrm{fail}}$, which rearranges directly to Eq.~\eqref{eq:p3_dtfail_scaling}:
\begin{equation}
\Delta\tilde{t}_{\mathrm{fail}} \sim \frac{\R}{E_{\mathrm{chem}}\, f_{\mathrm{shear}}^2\, \tilde{t}_{\mathrm{ign}}}\left(1 - \frac{\Dperc}{\Dfo}\right)^2.
\end{equation}
Because this leading-order estimate neglects subsequent growth of $x_M$, Arrhenius acceleration ($\theta > 1$), and Kaniadakis bottleneck-lifting ($\mathcal{A}_C^\kappa > 1$), it acts as an upper-bound scaling that captures the exact $\R(1 - \Dperc/\Dfo)^2$ dependence while non-extensive feedback compresses the actual numerical $\Delta\tilde{t}_{\mathrm{fail}}$ further.

\subsection{Master Reproducibility Parameter Table}
Table~\ref{tab:app_params} summarizes the exact parameter values, coupling closures, initial conditions, and integration horizons required to reproduce every benchmark figure in Section~4.

\begin{table}[t]
\centering
\footnotesize
\caption{Complete parameter specification for reproducing the Section~4 benchmark IVPs and phase diagrams using MATLAB \texttt{ode15s} ($\mathrm{RelTol}=10^{-5}$, $\mathrm{AbsTol}=10^{-8}$, $\Dperc = 2.0$).}
\label{tab:app_params}
\begin{tabularx}{\textwidth}{@{}>{\raggedright\arraybackslash}p{0.18\textwidth}>{\raggedright\arraybackslash}p{0.15\textwidth}>{\raggedright\arraybackslash}p{0.09\textwidth}>{\raggedright\arraybackslash}X>{\raggedright\arraybackslash}p{0.11\textwidth}>{\raggedright\arraybackslash}p{0.12\textwidth}@{}}
\toprule
\textbf{Benchmark / Figure} & \textbf{IVP Equations} & \textbf{Closure} & \textbf{Key Parameters} & \textbf{Baselines ($\Dfo$)} & \textbf{Horizon $\tilde{t}_{\max}$} \\
\midrule
\textbf{Path 1} (Fig.~\ref{fig:path1_traj}) & \eqref{eq:p1_forcing}--\eqref{eq:path1_reduced_cum} & $\Phi_{\mathrm{rate}}$, $\Phi_{\mathrm{cum}}$ & $E_0 = 1.2$, $\R \in \{1, 15, 100\}$, $x_i(0)=10^{-8}$ & $3.0,\, 2.5$ & $\max(20, 6\R)$ \\
\textbf{Path 1} (Fig.~\ref{fig:path1_phase}) & \eqref{eq:p1_forcing}, \eqref{eq:path1_reduced_rate}, \eqref{eq:R_crit} & $\Phi_{\mathrm{rate}}$ & $E_0 = 1.2$, $\R \in [1, 200]$, $x_i(0)=10^{-8}$ & $[2.15, 3.0]$ & $\max(20, 6\R)$ \\
\addlinespace
\textbf{Path 2} (Fig.~\ref{fig:path2_stab}) & \eqref{eq:p2_forcing}--\eqref{eq:p2_tsa_main} & $\Phi_{\mathrm{cum}}$ & $E_0 = 0.18$, $\beta = 1.8$, $\R = 15$, $x(0)=10^{-8}$ & $2.5$ & $8\R = 120$ \\
\textbf{Path 2} (Fig.~\ref{fig:path2_excursions}) & \eqref{eq:p2_forcing}, \eqref{eq:p2_kan_main} & $\Phi_{\mathrm{cum}}$ & $E_0 = 0.18$, $\beta=1.0, \R \in \{1,5,25\}$ (A); $\beta=1.8, \R=15$ (B) & $3.0,\, 2.5$ & $8\R$ \\
\textbf{Path 2} (Fig.~\ref{fig:path2_phase}) & \eqref{eq:p2_tpeak}--\eqref{eq:p2_F_map} & $\Phi_{\mathrm{cum}}$ & $E_0 = 0.35$, $\beta = 1.8$, $\R \in [1, 200]$ (exact quadrature) & $[2.15, 3.0]$ & Analytic \\
\addlinespace
\textbf{Path 3} (Fig.~\ref{fig:path3_bif}) & \eqref{eq:path3_red_M}--\eqref{eq:path3_red_th}, \eqref{eq:app_p3_gate} & $\Phi_{\mathrm{cum}}$ & $f_{\mathrm{shear}}^2=0.22$, $E_{\mathrm{chem}}=0.35$, $\gamma_{\mathrm{th}}=1.3$, $\lambda_{\mathrm{end}}=0.35$, $\kappa_{\mathrm{diff}}=0.25$, $\mathrm{Ar}=4.0$, $\R \in \{0.8, 4, 40\}$ & $3.0$ & $14.0$ \\
\textbf{Path 3} (Fig.~\ref{fig:path3_win}) & \eqref{eq:path3_red_M}--\eqref{eq:path3_red_th}, \eqref{eq:app_p3_gate} & $\Phi_{\mathrm{cum}}$ & Same; $\R = 3.5$ (Panel A), $\R \in [0.4, 12]$ (Panel B) & $3.0,\, 2.5$ & $15.0,\, 25.0$ \\
\textbf{Path 3} (Fig.~\ref{fig:path3_phase}) & \eqref{eq:path3_red_M}--\eqref{eq:path3_red_th}, \eqref{eq:app_p3_gate} & $\Phi_{\mathrm{cum}}$ & Same; $\R \in [0.4, 40]$, $\R_{\mathrm{endo}} \approx 0.76$ & $[2.15, 3.0]$ & $20.0$ \\
\bottomrule
\end{tabularx}
\end{table}

\section*{Acknowledgements}
The support from the U.S. National Science Foundation (NSF Projects CMMI-2042325 and 2332069) is acknowledged.

\section*{Data and Code Availability}
All MATLAB scripts required to reproduce the numerical benchmarks, analytical quadrature checks, and Figures~1--13---including the master driver (\texttt{main.m}), figure-generation routines (\texttt{scripts/}), and \texttt{README.md}---are openly archived on Zenodo (DOI: \texttt{10.5281/zenodo.25772403}). A preprint of the manuscript is available on arXiv. Experimental stress--strain curves and micro-CT reference profiles cited in the text originate from the published literature referenced therein.

\section*{Author's Declaration on the Use of Generative AI}
During the preparation of this work, the author used Gemini Neon for editorial polishing, language formatting, cross-checking the analytical derivations in Sections~2 and~3, and verifying the numerical reproducibility of the examples shown in the figures. After catching and rectifying several bugs across the numerical calculation and plotting pipelines, the MATLAB scripts in the supplementary archive now run cleanly without errors, and Figures~1 and~2 have graduated from the author's pixelized Illustrator attempt into fully programmable vector graphics in MATLAB. Any surviving flaws in the methodology, physics, or prose remain strictly artisanal, handcrafted originals of the author's own making; full responsibility for the published article rests with the author.

\bibliographystyle{unsrtnat}
\bibliography{references}

\end{document}